\documentclass[11pt,a4paper]{article}
\usepackage[T1]{fontenc}
\usepackage[utf8]{inputenc}
\usepackage{lmodern}
\usepackage[varqu,scaled=0.95]{zi4}
\usepackage[margin=2.5cm]{geometry}
\usepackage{microtype,longtable,booktabs,array,calc,fvextra,graphicx,amsmath,amssymb,newunicodechar,textcomp}
\usepackage{caption,xurl,float}
\providecommand{\ul}[1]{#1}
\usepackage[hidelinks]{hyperref}
\newunicodechar{─}{\makebox[\fontcharwd\font`\-][c]{\rule[0.55ex]{\fontcharwd\font`\-}{0.4pt}}}
\newunicodechar{·}{\textperiodcentered{}}
\newunicodechar{−}{\ensuremath{-}}
\newunicodechar{≤}{\ensuremath{\leq}}
\newunicodechar{•}{\textbullet{}}
\newunicodechar{→}{\ensuremath{\rightarrow}}
\newunicodechar{↔}{\ensuremath{\leftrightarrow}}
\newunicodechar{×}{\ensuremath{\times}}
\providecommand{\tightlist}{\setlength{\itemsep}{0pt}\setlength{\parskip}{0pt}}

\makeatletter\def\fps@figure{htbp}\makeatother
\let\origunderscore\_
\renewcommand{\_}{\origunderscore\allowbreak}

\begin{document}
\title{Prometheon: LLM-Driven Application Generation under Logic-Based Methodological Governance with Verifiable Artifact Chains}
\author{Mirko Čubrilo\\[2pt]
\small University of Zagreb, Croatia; University North, Croatia\\
\small \texttt{mirko.cubrilo@mtnet.hr}\quad ORCID 0009-0009-9398-2253}
\date{}
\maketitle
\begin{abstract}
Large language models (LLMs) generate executable code from
natural-language descriptions, but conversational generation does not,
by itself, guarantee a persistent, explicitly typed and
contract-governed chain of intermediate artifacts between the request
and the code. This paper presents Prometheon, a methodology for
LLM-driven application generation in which each LLM invocation is a
bounded, typed frame on an interrupt stack: it consumes explicit input
artifacts and produces a typed output artifact. A prescribed sequence of
frames (analysis, synthesis, module design, critique, code generation)
yields a persisted artifact chain whose integrity is recorded by SHA-256
manifests. Deterministic validators and an execution proof decide
acceptance, and failures are recovered within a bounded budget. The
methodology itself is governed by Work Items, documents that state a
requirement, its products and the evidence that it holds, and this
methodological knowledge is an object of logical representation and
reasoning. In ErgoAI, the Work Item corpus is an F-logic knowledge base
validated by rules; HiLog and reification let a meta level check the
rule base itself; and defeasible rules, whose priorities hold only on
the authority of complete Work Items, adjudicate the conflicting kinds
of evidence about each archived run. The contribution lies in the
methodological function and the integration of these established
formalisms, not in the formalisms.

The evaluation comprises 660 archived runs: seven pipeline series
(thirteen tests, five repetitions, GPT-4.1-mini, Claude Haiku 4.5 and
Claude Sonnet 4.5, frozen pipelines), a single-shot baseline with the
same models, and a ten-run ablation. Every pipeline run conforms to the
prescribed frame structure, while the content varies: the structural
criteria accept 92--100\% of the pipeline runs, functional oracles
34--76\% of those that can be checked, and the functional verdicts of a
test differ between repetitions in 32 of 63 test-series cells. The
baseline passes 75--95\% of its functional checks at a fifth to a
seventh of the cost. Structural determinism, artifact integrity, a valid
execution proof and functional correctness are therefore distinct
properties, and each is reported on its own evidence. Retrospective
defeasible adjudication decides 659 of the 660 runs, overturning 132
structural acceptances and rescuing 99 structural rejections; one run
stays undecided, because two applicable rules conflict without a
priority, which is a gap in the encoded precedence and not an undefined
truth value. A pre-execution governance gate is implemented and verified
by tests and by replay over archived plans; generation with the gate
active has not yet been evaluated. Defects that the evaluation exposed
in the pipeline, its governance layer and its own measurement were
corrected under thirteen Work Items. The reported results can be checked
against archived evidence; the generation itself cannot be reproduced
exactly, because the models are not deterministic and one of them has
since been retired from its provider's API.

\end{abstract}
\noindent\textbf{Keywords:} LLM-driven development, structural determinism, interrupt-driven execution, artifact chains, anti-vibe methodology, code generation evaluation, knowledge representation, F-logic, HiLog, defeasible reasoning, methodological governance

\section{Introduction}\label{introduction}

LLMs that generate functional code from natural-language descriptions
have changed software development tooling. Copilot-style assistants,
IDE-integrated agents and agentic coding tools produce useful code
across a broad range of tasks. In the dominant way of working, which we
call ``vibe coding'' {[}16{]} (an informal term for prompt-driven,
non-deterministic LLM-assisted development), the developer describes
what is wanted and the model produces code. Between the two, the working
method itself guarantees no persistent record of typed intermediate
artifacts, no formal relation between requirements and design decisions,
and no structural guarantee that equivalent inputs yield equivalent
outputs. For work that must be audited, reproduced or governed, these
gaps matter.

Figure 1 shows the evolution of software development paradigms.

\begin{figure}\label{flt:1}
\centering
\includegraphics[width=\linewidth,height=0.75\textheight,keepaspectratio]{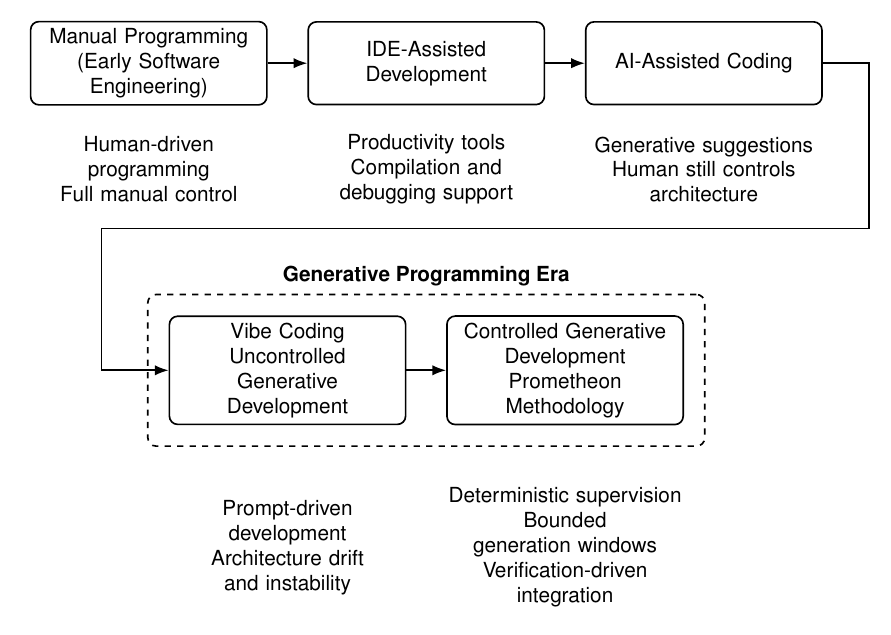}
\caption{Figure 1: The evolution of software development paradigms, from
manual programming through IDE-assisted development and AI-assisted
coding to vibe coding, and the Prometheon methodology as controlled
generative development.}
\end{figure}

Prometheon\footnote{The name \emph{Prometheon} evokes Prometheus, the
  mythological figure who brought fire to humanity, enabling technology
  and creation. The association encodes the central design intent: as
  Prometheus placed fire in human hands, Prometheon places generative
  LLM output under deterministic structural control. The suffix
  distinguishes the methodology from its mythological source --- not the
  fire itself, but the system that governs it.} takes determinism as a
design constraint. It structures LLM-driven development as an execution
model in which every generation step is a bounded, typed action on an
interrupt stack. Each step consumes explicit input artifacts, produces a
typed output artifact, and must satisfy a contract before the next step
runs. Development of the methodology is governed by \textbf{Work Items
(WIs)}. A WI is a document that states what must hold, how it is
achieved and the evidence that it holds (Section 3.5). The WIs were
written by the author in structured sessions with LLMs, as described in
Section 5.5.

\textbf{Two stages of the methodology.} This paper reports Prometheon at
two stages of its development, and the evolution between them. At the
first stage, the methodology was governed by 84 WI-METHOD documents and
was evaluated with a single run of each test under structural pass
criteria; we call this the \emph{first evaluation}. The second stage is
the \emph{extended evaluation}: repeated runs with three models,
functional oracles, a single-shot baseline with its cost, a
seeded-defect evaluation of the critic and a controlled bootstrap
re-validation. Between the two stages, the Work Items were formalized in
ErgoAI and the corpus grew to 105 documents. Eight of the new Work Items
continued development already under way (WI-METHOD-0085 to 0092).
Thirteen arose from the extended evaluation itself, which exposed
defects in the pipeline, in its governance layer and in its own
measurement (WI-METHOD-0093 to 0105, Section 6.6). We report this
evolution, and not only its end state, because it shows the central
mechanism of the methodology at work: a defect observed in persisted
evidence is stated as a Work Item, implemented with tests and a negative
control, validated in the knowledge base and closed with its evidence.
How the methodology corrected itself teaches more about it than a
description of its final state could, much as a mathematical theory
presented only as definitions, theorems and proofs, in which the proofs
come to seem more important than the theorems themselves, leaves out the
evolution of the ideas and methods from which the whole theory grew.

\textbf{Methodological knowledge as an object of reasoning.} Between the
two stages, the Work Items were formalized as a knowledge base in ErgoAI
(Sections 3.5.3 and 4). Each Work Item is an F-logic object with its
status, evidence, products, dependencies and action contracts; rules,
some of them in HiLog, validate the corpus; a meta level with reified
tests checks the rule base itself; and defeasible rules decide which
kind of evidence about a run prevails, each priority holding only on the
authority of a Work Item that is complete in the corpus. What is
represented and reasoned about is therefore not only knowledge about the
generated software, but knowledge about the methodology by which it is
generated, evaluated and accepted. The formalisms are established; the
contribution of this paper is their methodological function and their
integration over one knowledge base.

\subsection{Contributions}\label{contributions}

\begin{enumerate}
\def\labelenumi{\arabic{enumi}.}
\tightlist
\item\label{lstart:1}
  \textbf{A methodology of LLM-driven application generation.} Each LLM
  invocation is a bounded frame on an interrupt stack, with typed inputs
  and a typed output, and a contract violation ends the run with a typed
  status. Structural validators check the module design against the
  declared architecture (WI-METHOD-0089, 0093) and the generated files
  against the design (WI-METHOD-0088). An execution proof records
  whether the application runs (WI-METHOD-0084, 0095, 0099), a typed
  recovery contract re-dispatches the responsible frame within a fixed
  budget (WI-METHOD-0086, 0090, 0094), and a runtime critic reviews each
  module design as an advisory check (Sections 3 and 5).
\item
  \textbf{Structural determinism with content variability.} A
  determinism contract fixes the kinds, the order and the type contracts
  of the artifacts of a run, and the re-dispatches and terminations it
  allows, and leaves their content free (Section 1.2); the conformance
  of the archived runs to the contract and the variability of their
  content are measured over repeated runs (Section 6.3).
\item
  \textbf{Verifiable artifact chains, with their limits.} Every
  intermediate artifact is persisted in a chain whose manifests record
  its SHA-256 digest (Section 5.4). A digest lets anyone check that
  archived bytes match the recorded reference digest; that they are the
  artifact a particular run produced rests, in addition, on the recorded
  provenance of the chain. Neither shows that the content is right;
  where parts of a chain cannot be published, the paper states which
  links remain independently checkable (Section 5.4.4).
\item
  \textbf{Logical representation and governance of methodological
  knowledge.} The Work Item corpus is an F-logic knowledge base in
  ErgoAI, validated by first-order and HiLog rules, with a meta level
  that checks through reified tests that every rule in use is defined
  and tested in both directions; one definition of a complete Work Item
  grants authority throughout (Sections 3.5.3, 4.1--4.3). The
  formalization exposed defects that reading the documents had not
  (Section 4.6), and none of the 58 checked queries returns an undefined
  answer (Section 4.2).
\item
  \textbf{Retrospective defeasible reasoning over evidence.} Defeasible
  rules, with priorities authorized by complete Work Items, adjudicate
  the conflicting structural, execution, functional and critic evidence
  of each of the 660 archived runs, and name the rule and the Work Item
  behind each overturned conclusion. One run stays undecided and exposes
  a gap in the encoded precedence (Sections 4.5 and 6.4).
\item
  \textbf{Implemented and replay-tested governance mechanisms.} A
  pre-execution gate checks the planned frames of a run and the error
  classes it can raise against the corpus before the first LLM call. It
  is verified by tests with negative controls and by replay over the
  archived plans, and the deterministic completion of each delivery's
  requirements by replay over the archived deliveries (Sections 6.6 and
  7.5). Generation with the gate active has not been evaluated, and
  consultation of the reasoner during a run is designed, not implemented
  (Sections 4.4, 7.5 and 7.6).
\item
  \textbf{Empirical results over an extended corpus.} 660 archived runs:
  thirteen tests, three models and five repetitions on frozen pipelines,
  a single-shot baseline with its cost and an ablation, under structural
  and functional criteria, with correction for multiple comparisons
  (Section 6). They are complemented by a seeded-defect evaluation of
  the critic (Section 6.9), a controlled bootstrap re-validation in
  which the pipeline generated its own Anthropic provider (Section 5.6),
  and the evolution of the methodology through the thirteen Work Items
  that arose from the evaluation, those that change the pipeline
  measured on the defects they target (Section 6.6).
\label{lend:1}\end{enumerate}

\subsection{Central Thesis: Structural
Determinism}\label{central-thesis-structural-determinism}

The central claim is that LLM collaboration in software development can
be made traceable and governable while keeping the generative power that
makes LLMs useful. Two common positions stand against it.

The first holds that LLM non-determinism precludes guarantees. At the
level of token generation this is true, and Prometheon does not dispute
it. Variation in individual invocations does not, however, prevent an
execution model from producing artifact chains of fixed structure. A
distributed system reaches consensus despite unreliable nodes in the
same way.

The second holds that structure limits quality. The evaluation addresses
this empirically, comparing the pipeline with a single-shot baseline
that uses the same models (Section 6).

\textbf{What ``anti-vibe'' means.} The term marks the difference between
delegating intent to a model with no stated requirements, constraints or
verification criteria (describe, generate, accept), and treating LLM
collaboration as an engineering activity with a record. Within a frame,
the model keeps full generative freedom: it chooses algorithms, names,
structures and patterns. It cannot change the type of the artifact it
produces, skip a phase, or act without the context of the preceding
artifacts. The methodology does not aim to remove the developer. It
formalizes the structure within which the developer's intent becomes
executable artifacts, and the WI system is the record of that intent at
a level the pipeline can reason about.

\textbf{The determinism contract.} Prometheon claims \emph{structural}
determinism, and the term refers to the prescribed structure of a run,
not to the identity of realised runs. Every run is driven through the
same prescribed sequence of typed frames, each artifact must satisfy the
type contract of its kind, and the contract states the only departures
it allows: a module design re-dispatched after a failing critique, a
code generation re-dispatched by recovery within a fixed budget, and
termination with a typed status. A realised run conforms to the contract
when its trace is the prescribed sequence, extended only by these
re-dispatches or cut short by a typed termination. Conformance is
therefore weaker than identity: two conforming runs may differ in their
re-dispatches, a conforming run may end before it delivers a program,
and conformance says nothing about whether the program behaves as
required. Prometheon does not claim \emph{content} determinism either,
and two runs generally produce different code. Structural determinism
has three engineering consequences:

\begin{itemize}
\tightlist
\item\label{lstart:2}
  the pipeline can be tested against its own outputs;
\item
  the development record is auditable, because every artifact has a
  known type, provenance and predecessor;
\item
  failures are localizable to a frame and an artifact kind.
\label{lend:2}\end{itemize}

Section 6.3 measures both sides over the archived runs: the conformance
of every realised trace to its contract, and the content variation that
the contract leaves open.

\subsection{What This Paper Claims and What It Does
Not}\label{what-this-paper-claims-and-what-it-does-not}

The claims of this paper are of different kinds, and their scope
differs.

\begin{itemize}
\tightlist
\item\label{lstart:3}
  \textbf{Structural determinism} is a designed property of the process,
  and its realisation is measured: each of the 465 archived pipeline and
  ablation runs conforms to the prescribed frame sequence and its
  contract (Section 1.2), and the structural verdict varies little
  between repetitions (Section 6.3). It is a property of the process,
  not of its product, and the conformance of the archived runs is an
  observation, not a proof about future ones.
\item
  \textbf{Content variability} is measured, not removed. The generated
  code differs between runs, and the functional verdicts of a test
  differ between repetitions (Section 6.3).
\item
  \textbf{Functional correctness} of the generated programs is assessed
  by oracles that check their behaviour against the operationalized
  requirements they exercise, not by the structure of the process; a
  pass does not establish correctness beyond the coverage of the oracle.
  On the tasks of this suite a single call to the same model passed more
  functional checks than the pipeline (Section 6.7), and the paper does
  not claim that the pipeline generates better programs.
\item
  \textbf{Methodological governance} is implemented and tested. The Work
  Item corpus is a knowledge base, validated between runs by rules that
  are themselves tested, and a change of the corpus changes by
  derivation which priorities hold and which plans are admitted
  (Sections 3.5.3 and 4).
\item
  \textbf{Logical reasoning over archived evidence} adjudicates the 660
  runs of the evaluation (659 decided, one undecided, Section 4.5). A
  verdict states what the evidence supports under an encoded precedence;
  it is a methodological verdict, not a verification of the program. The
  verdicts were derived retrospectively, from the archived evidence of
  completed runs; the rules acted on no run while it executed (Section
  6.4).
\item
  \textbf{Runtime governance} is claimed as far as it has been verified.
  The pre-execution gate is implemented and verified by tests and by
  replay over archived plans; no generation series ran with the gate
  active, and its effect on generation is an open question (Section
  7.5).
\item
  \textbf{Reproducibility} is considered at three levels: the
  verifiability of the reported results against the archived evidence,
  the repeatability of their analysis, and the reproduction of the
  generation, which is not claimed (Section 7.4.2). What is available
  for the first two levels is stated in Data and Code Availability.
\label{lend:3}\end{itemize}

The experimental corpus consists of the 660 runs of Section 6. Other
recorded executions (development runs, bootstrap executions, regression
logs, critic evaluations, adversarial probes and excluded runs) are
reported where they are used and are never counted among them.

\subsection{Paper Organization}\label{paper-organization}

\begin{itemize}
\tightlist
\item\label{lstart:4}
  Section 2 reviews related work, including the verification of
  LLM-generated code, and positions Prometheon against contemporary
  tools.
\item
  Section 3 presents the methodology, the execution model and the Work
  Item system with its ErgoAI formalization.
\item
  Section 4 presents the logical foundations of methodological
  governance: the formalisms used, how they interact, and the status of
  each governance mechanism.
\item
  Section 5 describes the implementation, the development process and
  the bootstrap re-validation.
\item
  Section 6 presents the evaluation.
\item
  Section 7 discusses the critic, governance through the reasoner,
  corpus evolution and limitations.
\item
  Section 8 concludes.
\label{lend:4}\end{itemize}

\section{Background and Related Work}\label{background-and-related-work}

\subsection{LLM-Driven Code
Generation}\label{llm-driven-code-generation}

Code generation from LLMs has been evaluated extensively on benchmarks
such as HumanEval {[}4{]}, MBPP {[}2{]}, and SWE-bench {[}15{]}. These
benchmarks measure functional correctness of generated code against test
suites, establishing that state-of-the-art LLMs achieve high pass rates
on well-defined algorithmic problems. However, benchmark evaluation
differs fundamentally from end-to-end application generation: benchmarks
test isolated functions, while application generation requires coherent
multi-file architectures, persistence layers, and integration across
modules.

Agentic code generation systems such as OpenHands {[}37{]} and SWE-agent
{[}41{]} extend single-step generation to multi-step processes that can
interact with development tools, execute tests, and iterate on failures.
These systems demonstrate that LLMs can operate effectively in
longer-horizon development tasks. However, they remain fundamentally
generative: the control flow, tool use decisions, and intermediate
reasoning are produced by the LLM rather than governed by an explicit
formal model.

\subsection{Determinism and Verifiability in Software
Generation}\label{determinism-and-verifiability-in-software-generation}

The distinction between generative and deterministic approaches to
LLM-driven development has received limited formal treatment at the
architectural level. The most closely related body of work addresses
reproducibility and structured output in LLM-based systems from
complementary angles. Reproducibility in LLM-based code generation is
mostly treated as a statistical property of the model. HumanEval {[}4{]}
and MBPP {[}2{]} score a model on several samples per problem, and the
pass@k metric of {[}4{]}, the probability that at least one of k samples
passes the tests, aggregates over stochastic variation rather than
eliminating it. Ouyang et al.~{[}27{]} measured that variation directly:
repeated requests with the same prompt gave programs that differ in test
outcomes, syntax and structure, and temperature 0 reduced the variation
without removing it. SWE-bench {[}15{]} extends evaluation to
repository-level tasks and reports the share of issues a model resolves;
how a result was reached is not part of the measure. None of these works
address the traceability of intermediate reasoning steps or the
structural consistency of multi-file artifact chains across runs.
Structured generation approaches constrain LLM output format to improve
downstream reliability. Techniques such as grammar-constrained decoding
{[}13{]} enforce output structure at the token level. These approaches
operate within a single LLM call and cannot provide the inter-frame
artifact chain guarantees that Prometheon requires: they constrain what
a single invocation produces, not whether successive invocations produce
structurally consistent chains. Prompt engineering research {[}38{]},
{[}42{]} demonstrates that structured prompting techniques ---
chain-of-thought, tree-of-thought, and related decomposition strategies
--- substantially improve LLM reasoning quality on complex tasks. Where
prompt engineering improves the quality of individual LLM invocations,
Prometheon imposes a formal execution model on the sequence of
invocations. The interrupt-driven artifact chain is a governance
structure, not a prompting technique. The two are orthogonal:
Prometheon's frame prompts can themselves incorporate chain-of-thought
or other structured prompting strategies without affecting the
pipeline's structural determinism guarantees. Prometheon differs from
all of these approaches by treating determinism at the architectural
level: the execution model itself is deterministic, while LLM
invocations are bounded and isolated within that model. To our
knowledge, no prior work formalizes LLM-driven application generation as
an interrupt-driven execution model with typed artifact chains and
runtime verification.

\subsection{Interrupt-Driven Execution
Models}\label{interrupt-driven-execution-models}

The interrupt-driven execution model in Prometheon draws conceptual
inspiration from operating systems theory {[}33{]}, where interrupt
stacks provide a formal mechanism for managing nested execution
contexts. In Prometheon, each generation phase pushes a typed frame onto
the interrupt stack, executes the corresponding LLM action, validates
the output artifact, and pops the frame. This structure enforces
sequential consistency across generation phases without requiring
LLM-level coordination.

\subsection{Comparison with Contemporary
Tools}\label{comparison-with-contemporary-tools}

Three categories of contemporary tools address overlapping concerns to
Prometheon: AI-integrated development environments, spec-driven
development toolkits, and agentic coding frameworks. We examine the most
representative tools in each category and identify the key
differentiating dimensions.

\subsubsection{Cursor --- AI-First IDE}\label{cursor-ai-first-ide}

Cursor is an AI-powered code editor built as a fork of Visual Studio
Code, with deep LLM integration across code completion, multi-file
editing, and agentic task execution. By June 2025 its maker, Anysphere,
had passed \$500M in annual recurring revenue and was valued at \$9.9B
{[}34{]}. Cursor 2.0 (October 2025) runs several agents in parallel and
introduced Composer, a coding model that Cursor trained with
reinforcement learning in sandboxed development environments {[}7{]},
{[}8{]}. Karpathy describes the range of Cursor\textquotesingle s modes,
from tab completion through edits of a selection or a file to an agent
that works across the whole repository, as an ``autonomy slider''
{[}17{]}.

The fundamental paradigm of Cursor is developer-in-the-loop interaction:
the developer issues natural language instructions or accepts/rejects AI
suggestions within a familiar IDE environment. The LLM has access to the
full codebase context and can make coordinated multi-file edits. This is
powerful and practical, but it is fundamentally different from
Prometheon in two respects.

First, Cursor operates at the IDE level, not the methodology level. It
assists with individual coding tasks but does not impose a formal
structure on the development process as a whole. There is no artifact
chain, no typed frame contract, no governance WI that defines what a
development step must produce and what it must consume. The
developer\textquotesingle s intent is implicit in the conversation
history, not explicit in a verifiable artifact.

Second, Cursor\textquotesingle s agentic mode is explicitly
non-deterministic by design. The "autonomy slider" metaphor captures
this well: at high autonomy, the developer delegates judgment to the
LLM. This is not a criticism --- it is the expected behaviour of a
system designed for developer productivity rather than formal
verifiability. Prometheon and Cursor occupy different points on the
productivity-verifiability tradeoff space.

\subsubsection{GitHub Spec Kit --- Spec-Driven
Development}\label{github-spec-kit-spec-driven-development}

GitHub Spec Kit, released in September 2025 as an open-source toolkit
{[}14{]}, represents the closest philosophical alignment with Prometheon
among contemporary tools. Its central claim {[}9{]} --- "we treat coding
agents like search engines when we should be treating them more like
literal-minded pair programmers" --- directly addresses the same failure
mode that motivates Prometheon. Spec Kit structures LLM development
through four phases: Specify (generate a detailed spec from a high-level
prompt), Plan (declare architecture, stack, and constraints), Tasks
(break work into small reviewable units), and Implement (agent executes
tasks against the spec).

The shared insight between Spec Kit and Prometheon is significant: both
recognize that LLM quality is not the primary bottleneck in AI-driven
development --- context quality and process structure are. Both use
specification artifacts as the primary interface between developer
intent and LLM execution. Both position the developer as a steering
agent rather than a code writer.

The differences are equally significant. Spec Kit is a toolkit for
steering existing coding agents (GitHub Copilot, Claude Code, Gemini
CLI, Cursor) within their native IDE environments. It provides
templates, CLI scaffolding, and structured prompts, but it does not
define a formal execution model. The specification is a living document
that guides the agent; it is not a typed artifact in a verifiable chain.
The developer advances through phases by judgment, not by formal
artifact contract validation. Spec Kit\textquotesingle s own authors
call it "our experiment" in moving from code to intent as the source of
truth {[}9{]}.

Prometheon differs in three structural ways. First, every phase boundary
is formally verified: the dispatch cycle checks artifact kind before the
next frame executes. A mismatched artifact terminates the pipeline with
a typed error, not a silent failure. Second, the artifact chain is fully
persisted and auditable: analysis\_summary, synthesis\_model,
module\_design, and code\_fragment are all stored with schema version
and provenance. Third, the governance layer (WI system) is a first-class
component: development methodology itself is governed by the same
determinism and traceability principles as the generated applications.

\subsubsection{Agentic Coding
Frameworks}\label{agentic-coding-frameworks}

The agentic systems of Section 2.1, such as OpenHands and SWE-agent,
work over many steps with development tools. The key characteristic of
agentic frameworks is that the LLM itself determines the control flow:
which tool to call, when to stop, how to interpret intermediate results.

Prometheon inverts this relationship. The interrupt runtime determines
the control flow; the LLM executes bounded actions within that flow.
This is not a limitation --- it is a deliberate architectural choice
that preserves the formal properties of the system. An LLM that controls
its own execution can produce surprising and creative solutions, but it
cannot provide the structural guarantees that
Prometheon\textquotesingle s determinism contract requires.

\subsubsection{Positioning Summary}\label{positioning-summary}

The three tool categories occupy distinct positions on two key
dimensions: process formality (the degree to which the development
process is formally specified and enforced) and execution autonomy (the
degree to which the LLM controls its own execution). Cursor is
low-formality, high-autonomy. Agentic frameworks are low-formality, very
high-autonomy. Spec Kit is medium-formality, medium-autonomy. Prometheon
is high-formality, low-autonomy --- the LLM has full generative freedom
within each frame but no control over the frame sequence or artifact
contracts.

This positioning is not a claim of superiority. High-formality,
low-autonomy systems pay a cost in setup complexity and are less
suitable for rapid prototyping and exploratory development. The claim is
that high-formality systems are appropriate --- and perhaps necessary
--- for contexts requiring auditability, formal governance, and
reproducible development processes. Prometheon is designed for exactly
those contexts.

\subsection{Verification of LLM-Generated
Code}\label{verification-of-llm-generated-code}

Dolcetti and Iotti {[}10{]} review the relation between LLMs and code
verification from two directions: LLMs as verification tools, and the
verification of code that LLMs produce. The second direction includes
integration with static analyzers and formal verifiers, and the safety
assessment of generated code. Three lines of that work bear directly on
this paper.

\textbf{Weak tests overstate correctness.} EvalPlus {[}24{]} extended
the tests of standard code-generation benchmarks and showed that pass
rates fall substantially once the tests are strengthened. Generated
programs that pass weak checks often do not implement the required
behaviour. The structural pass criteria of the first evaluation (Section
6.1) are exposed to the same effect. The extended evaluation therefore
reports, alongside them, functional verdicts from oracles that exercise
the behaviour each statement defines, including the security tests
(Section 6.3). The effect is the one EvalPlus describes: the structural
criteria accept 92--100\% of the pipeline runs, the functional oracles
34--76\% of the runs they can check, and for TEST-8 the gap is 28 of 30
runs against 2 (Section 6.2.6).

\textbf{Security of generated code.} Pearce et al.~{[}29{]} found that a
substantial share of code suggested by an AI assistant in
security-relevant scenarios was vulnerable. TEST-11 (AES-256 file
encryption) and TEST-12 (JWT authentication with refresh-token rotation
and revocation) are such scenarios. The extended evaluation checks them
functionally: an encryption and decryption round trip, and token issue,
rotation, reuse rejection and revocation. It does not stop at whether a
module of the right name exists.

\textbf{Consistency between code, specification and documentation.}
Clover {[}31{]} accepts generated code only when code, formal
annotations and docstring are mutually consistent, as checked by a
verifier. Prometheon addresses a related gap at a coarser grain. Its
artifact chain records the specification-like artifacts (analysis,
synthesis model, module design), and validators check the design against
the declared architecture and the files against the design. The
bootstrap re-validation (Section 5.6) shows where this stops: acceptance
criteria reached the module design only as asserted compliance, and the
generated code violated them. Machine-checkable compliance is the
subject of Section 7.5.

Prometheon is therefore not a verifier of program correctness. Its
contribution is a governed process in which each intermediate artifact
is typed, persisted and checked by deterministic validators, and in
which the verdicts of the critic and the validators are themselves
evidence. Coupling the artifact chain with formal verification of the
generated code, in the manner of Clover, is a natural extension.

\subsection{Logic-Based Representation of Methodological
Knowledge}\label{logic-based-representation-of-methodological-knowledge}

The logical layer of Prometheon is built from established formalisms and
an existing reasoning system. This section names them, and the uses of
logic in software development closest to Prometheon's; Section 4
describes Prometheon's own use.

\textbf{Formalisms.} F-logic accounts for object identity, complex
objects, inheritance and methods within logic, with a model-theoretic
semantics and a sound and complete resolution-based proof theory
{[}19{]}, {[}20{]}; its nonmonotonic inheritance of class-level values
was later given a model-theoretic semantics of its own {[}40{]}. HiLog
extends predicate calculus with a higher-order syntax while its
semantics remains first order {[}5{]}, {[}18{]}, and reification turns
statements into terms about which other statements can be made {[}39{]}.
The well-founded semantics defines the meaning of a logic program with
default negation as its well-founded partial model, in which an atom may
be true, false or undefined {[}35{]}. Defeasible reasoning, in which a
conclusion holds unless a stronger or conflicting conclusion defeats it,
has a long tradition in nonmonotonic logic {[}25{]}, {[}30{]}. Wan et
al.~{[}36{]} gave it a general form for logic programs: labelled rules
whose defeat is decided by an argumentation theory, with a semantics
based on well-founded models, in a framework that subsumes the
generalized courteous logic programs (GCLP) and extends them to HiLog
and F-logic.

\textbf{Reasoning systems.} XSB evaluates logic programs under the
well-founded semantics by tabled resolution {[}6{]}, {[}32{]}. Flora-2
integrated F-logic, HiLog and Transaction Logic, with scoped default
negation and nonmonotonic inheritance {[}18{]}. ErgoAI is its successor;
it is compiled into XSB, and it was designed to exploit the well-founded
semantics across F-logic with nonmonotonic inheritance, HiLog syntax and
defeasible rules {[}21{]}, {[}22{]}. Prometheon uses ErgoAI as
distributed and adds no reasoning mechanism of its own.

\textbf{Logic about software and about tasks.} Logic is widely used to
represent knowledge about programs. QL, for example, is an
object-oriented query language that compiles to Datalog and runs on a
relational database; its authors used it to implement static analyses
that scale to millions of lines of code {[}3{]}. Logic is also coupled
with LLMs for the content of a task: in Logic-LM, an LLM translates a
natural-language problem into a symbolic formulation, a deterministic
solver performs the inference, and the solver's error messages are used
to revise the formulation {[}28{]}. The verifiers of generated code
discussed in Section 2.5 reason about a program and its specification.
In each of these uses, the object of the logic is the software or the
task.

\textbf{Logic about the methodology.} Osterweil argued that the
processes by which software is developed are themselves software
{[}26{]}. Prometheon makes its development methodology an object of
logic. The norms of its methodology (the Work Items, their verification
evidence, the precedence among kinds of evidence about a run, and the
contracts of a planned run) are facts and rules of one knowledge base,
and one definition of a complete Work Item validates the corpus, grants
authority to the rules that adjudicate the runs, and is a condition of
the pre-execution gate (Section 4.1). The literature on process
modelling and on normative reasoning was not surveyed systematically for
this paper, and no claim of priority is made. The contribution claimed
is the integration of the formalisms above in this methodological
function, and the results reported in Sections 3.5.3, 4 and 6.4.

\section{The Prometheon Methodology}\label{the-prometheon-methodology}

\subsection{Design Principles}\label{design-principles}

Prometheon is organized around four foundational principles:

\begin{itemize}
\item\label{lstart:5}
  \textbf{Determinism as a first principle:} equivalent inputs must
  produce structurally equivalent artifact chains, independent of LLM
  non-determinism.
\item
  \textbf{Artifact chain integrity:} every generation step must produce
  a typed, validated artifact before the next step can execute.
\item
  \textbf{Bounded LLM invocations}: each LLM call operates on a fixed
  input artifact set and is expected to produce exactly one typed output
  artifact.
\item
  \textbf{Separation of structural correctness and semantic quality}:
  pipeline validity (artifact chain integrity) and semantic quality
  (whether the generated code correctly implements the stated
  requirements) are assessed separately, and the first does not imply
  the second.
\label{lend:5}\end{itemize}

Figure 2 shows the anti-vibe development model.

\begin{figure}\label{flt:2}
\centering
\includegraphics[width=\linewidth,height=0.75\textheight,keepaspectratio]{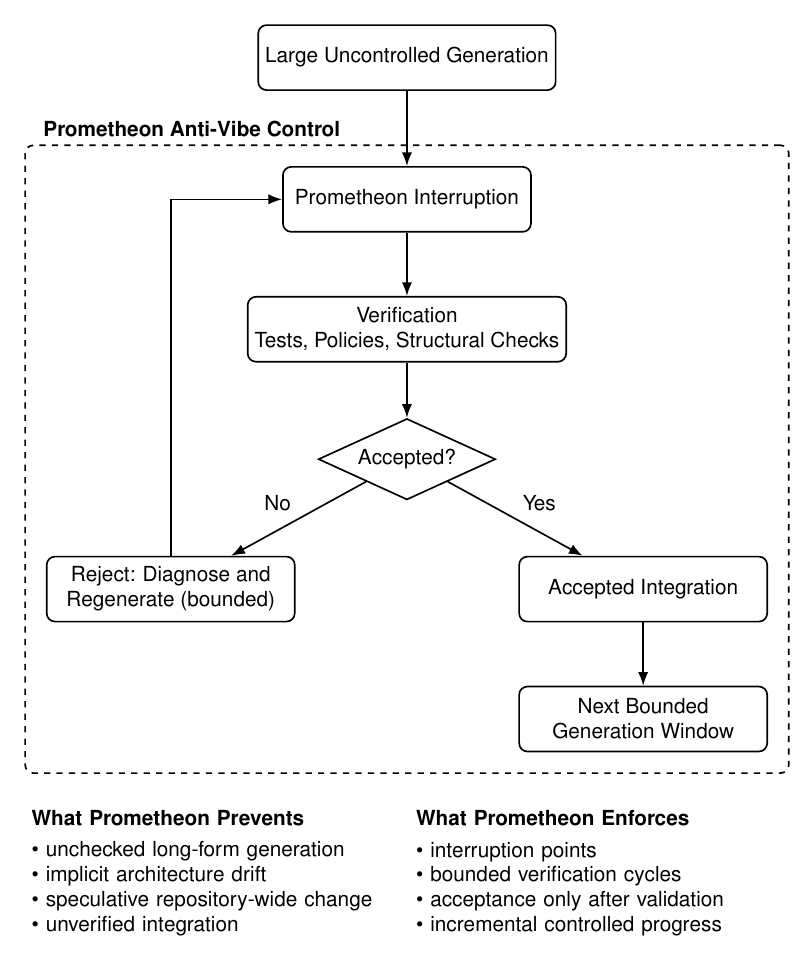}
\caption{Figure 2: The anti-vibe development model: LLM generation is
interrupted, verified, and either accepted into the next bounded
generation window or rejected, diagnosed and regenerated within a
bounded budget.}
\end{figure}

Figure 3 shows the three pillars of the Prometheon methodology.

\begin{figure}\label{flt:3}
\centering
\includegraphics[width=\linewidth,height=0.75\textheight,keepaspectratio]{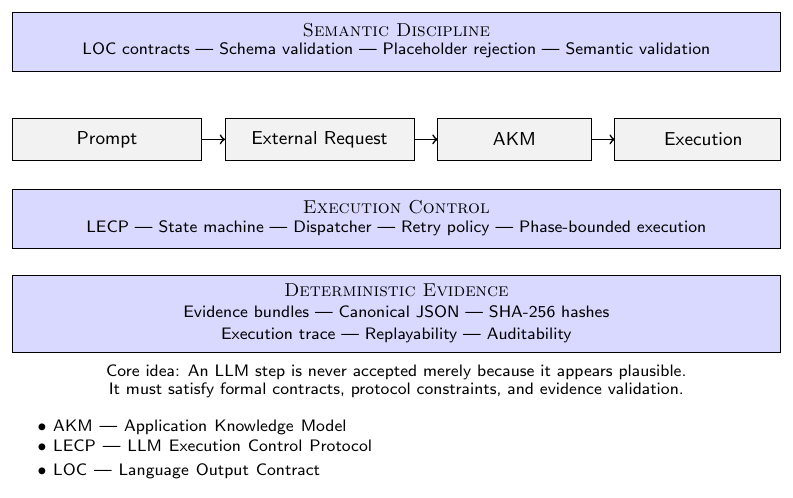}
\caption{Figure 3: The three pillars of the Prometheon methodology:
semantic discipline, execution control and deterministic evidence.}
\end{figure}

\subsection{Execution Model}\label{execution-model}

The Prometheon execution model consists of two phases: a deliberation
phase and an interrupt runtime phase.

\subsubsection{Deliberation Phase}\label{deliberation-phase}

The deliberation phase accepts an external request (a natural language
statement) and produces a governance-anchored work plan through two LLM
roles: a builder and a critic. The builder generates a compact
execution-oriented summary of the likely application architecture,
persistence approach, and implementation milestones. The critic reviews
the builder direction and identifies implementation risks, missing
constraints, and required corrections. A researcher component retrieves
relevant methodology context. The phase produces a work\_plan.json
artifact that serves as the canonical input to the interrupt runtime.

\subsubsection{Interrupt Runtime Phase}\label{interrupt-runtime-phase}

The interrupt runtime executes a prescribed sequence of typed frame
actions on the interrupt stack:

\begin{itemize}
\item\label{lstart:6}
  \textbf{analyze\_work\_plan:} consumes work\_plan.json, produces
  analysis\_summary.json --- a structured reasoning summary with
  objective, constraints, assumptions, acceptance criteria, and next
  steps.
\item
  \textbf{derive\_synthesis\_model:} consumes work\_plan.json, produces
  synthesis\_model.json --- application overview, architecture style,
  entities, flows, and constraints.
\item
  \textbf{generate\_module\_design:} consumes synthesis\_model.json,
  produces module\_design.json --- module list with paths, purposes,
  exports, and dependencies.
\item
  \textbf{critique\_module\_design:} consumes module\_design.json,
  analysis\_summary.json and synthesis\_model.json, produces
  critique.json --- a severity, the issues found and a recommendation,
  judged against the acceptance criteria of the analysis (Section 7.3).
  A severity of \texttt{fail} regenerates the module design with the
  recommendation as feedback, and the new design is critiqued once more.
\item
  \textbf{generate\_code\_fragment:} consumes module\_design.json,
  produces code\_fragment.json --- a list of (path, content) pairs
  constituting the complete application source.
\label{lend:6}\end{itemize}

The analysis summary is read only by the critique frame. The
code-generation frame sees the statement only as the synthesis model and
the module design carry it.

Each frame action is dispatched to a configured provider via a command
provider contract. The provider receives a structured JSON payload
containing the frame\textquotesingle s input artifacts and
expected\_output\_kind, invokes the LLM, and returns an artifact JSON
with a kind field that must match the expected\_output\_kind. A mismatch
terminates the execution with a FRAME\_FAILED dispatch status.

The artifact chain is shown in Figure 4 as the runtime implements it,
from the typed frames to the deterministic validation after
materialization. Figure 5 places this chain in the full runtime:
deliberation, the interrupt runtime, execution, decision policy, runtime
consistency and the audit manifest, with the artifacts persisted at each
stage.

\begin{figure}\label{flt:4}
\centering
\includegraphics[width=\linewidth,height=0.75\textheight,keepaspectratio]{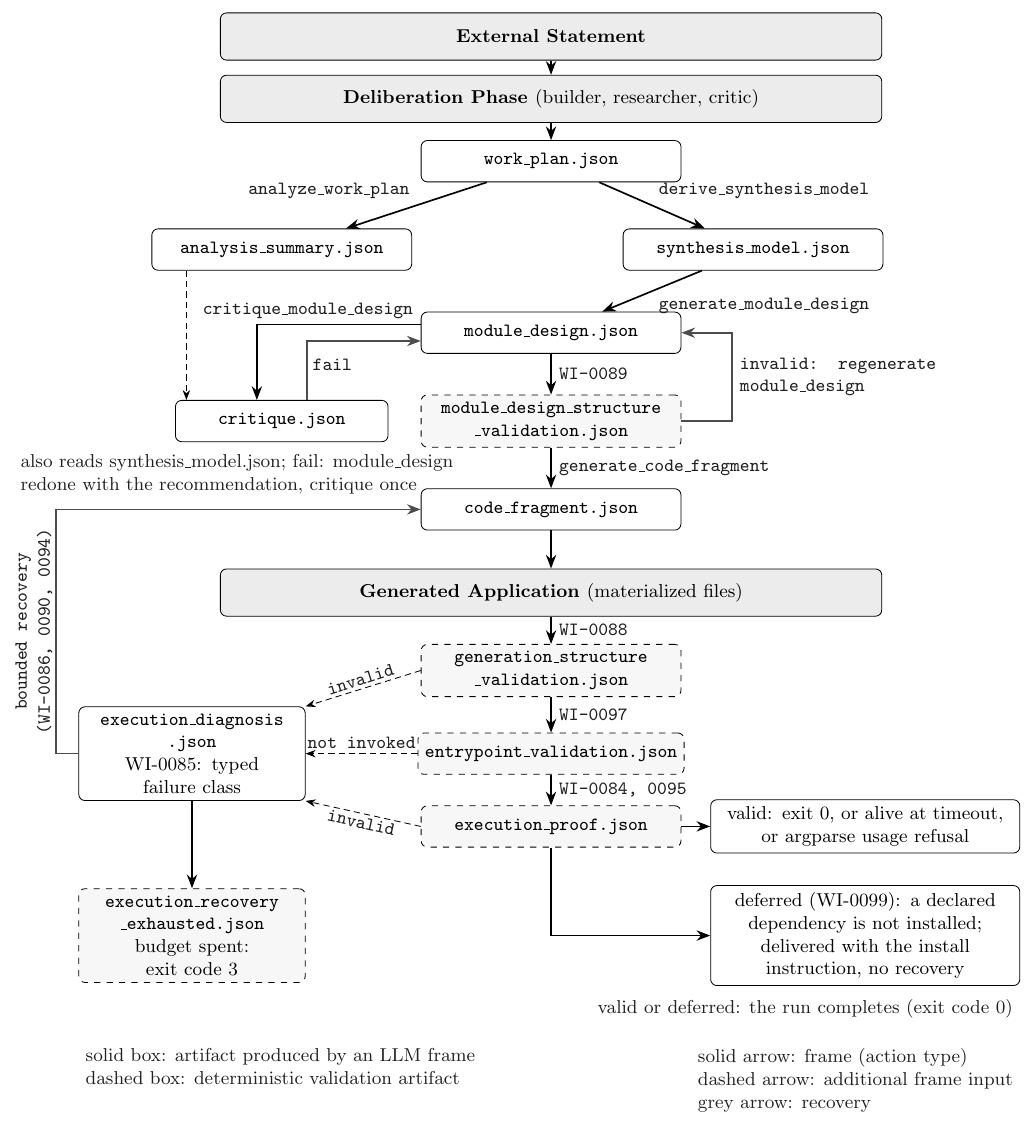}
\caption{Figure 4: The Prometheon artifact chain, drawn from the
implementation. The frames and their typed artifacts are followed by
deterministic validation after materialization, in the order in which
the runtime applies it: structure (WI-METHOD-0088), entry-point
invocation (WI-METHOD-0097) and the execution proof (WI-METHOD-0084,
0095). The proof is valid (exit code 0, or alive at the timeout or
refusing for lack of arguments), deferred (a declared dependency is not
installed, WI-METHOD-0099), or invalid. Every failure is diagnosed
(WI-METHOD-0085) and recovered by re-dispatching the code generation
frame within a bounded budget (WI-METHOD-0086, 0090, 0094); when the
budget is spent, the run ends with exit code 3.}
\end{figure}

\begin{figure}\label{flt:5}
\centering
\makebox[\linewidth][c]{\includegraphics{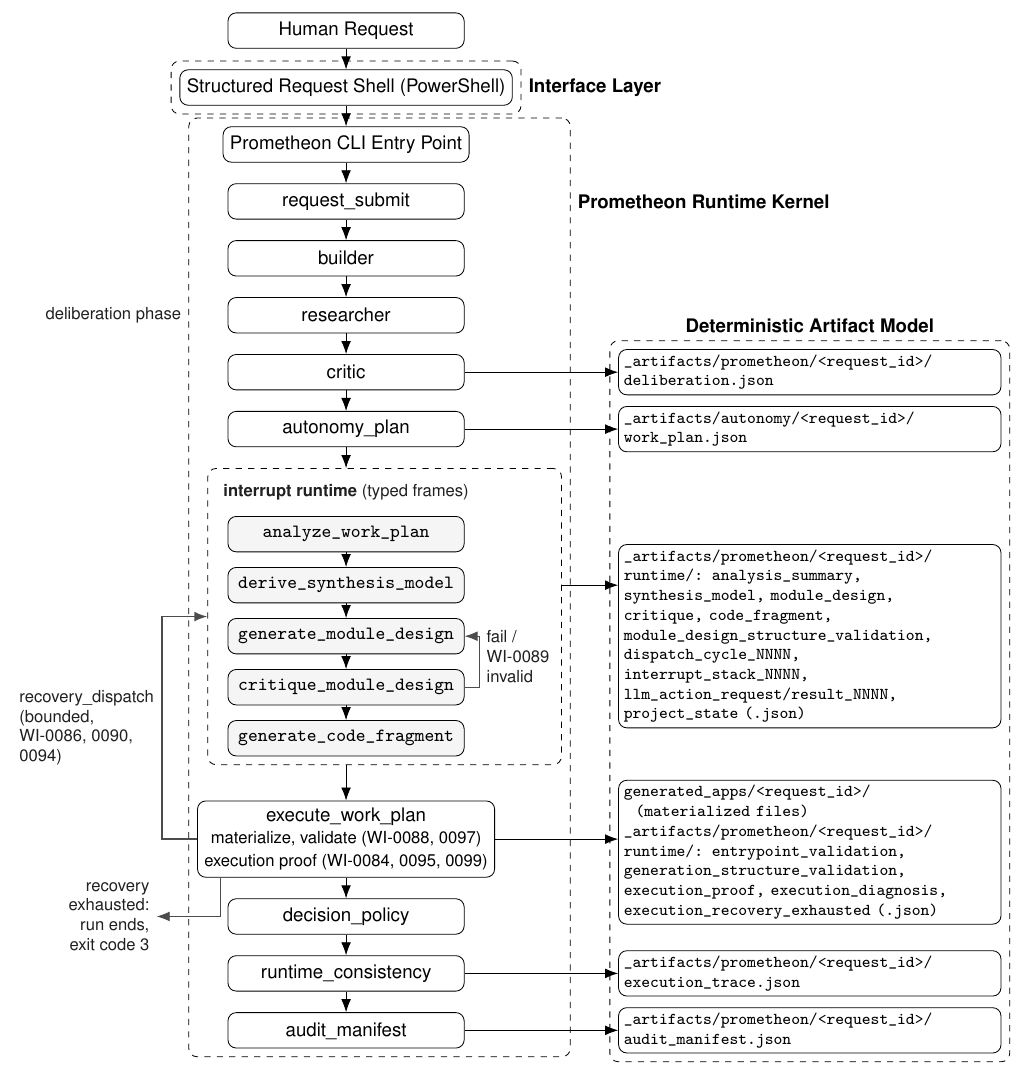}}
\caption{Figure 5: The Prometheon runtime architecture: from the request
through deliberation and the interrupt runtime (typed frames) to
execution, decision policy, runtime consistency and the audit manifest,
with the persisted artifacts of each stage, recovery re-dispatch and the
exit on exhausted recovery.}
\end{figure}

The principle behind the dispatch is summarized in Figure 6. The control
system hands the LLM a bounded development transaction, the task with
its context and constraints, verifies the structured response, and
accepts it, retries within a bound, or fails it with a typed status. The
LLM receives wide context but narrow authority: it produces the content
of one artifact within a bounded frame, and the runtime decides what
follows.

\begin{figure}\label{flt:6}
\centering
\includegraphics[width=\linewidth,height=0.75\textheight,keepaspectratio]{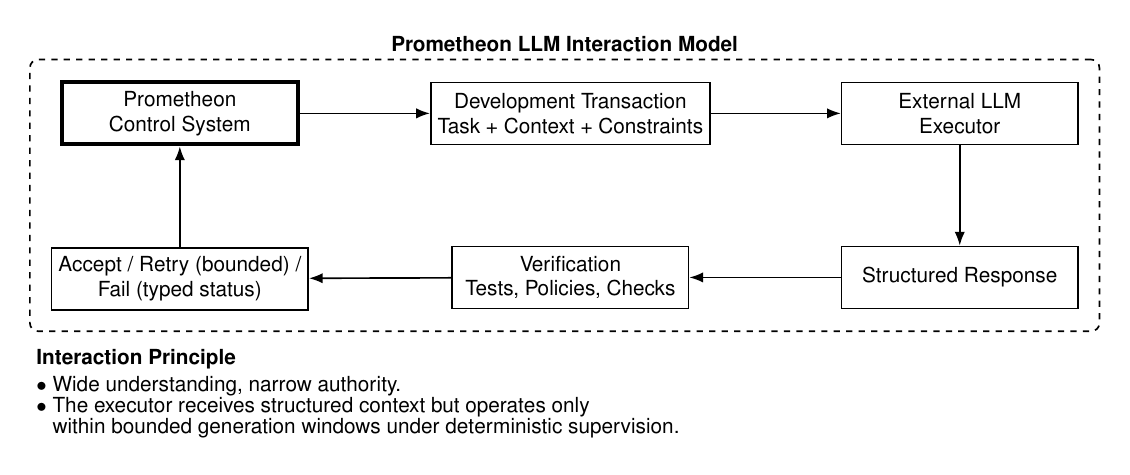}
\caption{Figure 6: The Prometheon LLM interaction model: the control
system dispatches a bounded development transaction to an external LLM
executor and accepts, retries within a bound, or fails the structured
response with a typed status.}
\end{figure}

\subsection{Provider Architecture}\label{provider-architecture}

Prometheon separates the execution model from the LLM provider through a
command provider contract. Any process that reads a JSON request from
stdin and writes a JSON artifact to stdout can serve as a provider. This
enables two distinct evaluation modes, one without an LLM and one with
it, served by three providers:

\begin{itemize}
\item\label{lstart:7}
  \textbf{Reference provider:} a deterministic stub that returns typed
  artifacts without LLM invocation. Used to validate pipeline structural
  correctness independent of semantic quality.
\item
  \textbf{OpenAI provider:} a production provider that invokes
  GPT-4.1-mini for each frame action. Used to evaluate end-to-end
  semantic quality.
\item
  \textbf{Anthropic provider:} a production provider that serves Claude
  Haiku 4.5 and Claude Sonnet 4.5 with the same prompts (Section 5.2).
  It was generated by the pipeline itself in the bootstrap re-validation
  (Section 5.6).
\label{lend:7}\end{itemize}

This separation is architecturally significant: the reference provider
validates that the interrupt stack, dispatch cycle, artifact contract
checking, and materialization pipeline function correctly. The
production providers then show what the same pipeline produces when it
is connected to an LLM, which Section 6 measures.

\subsection{Multi-Role Scheduler}\label{multi-role-scheduler}

Within the interrupt runtime, a multi-role scheduler maps each frame
action type to a configured LLM role. A planner role handles
analyze\_work\_plan and derive\_synthesis\_model, a builder role
generate\_module\_design and generate\_code\_fragment, and a critic role
critique\_module\_design. A fourth role, a verifier, is defined, but no
frame of the runtime evaluated here is assigned to it. Every runtime
action uses temperature 0.0 to maximize determinism, while the
deliberation phase uses temperature 0.2 to allow variation in planning
summaries.

\subsection{Work Item System}\label{work-item-system}

Development of Prometheon is governed by Work Items (WIs). A Work Item
is a Markdown document that states what must hold, how it is achieved,
and the evidence that it holds. The WIs were written by the author in
the development sessions with LLMs described in Section 5.5. The author
defined each WI's objective and constraints and approved its closure;
the LLM drafted text and code within that frame. A WI is closed only
with a \emph{verify pointer}, which records the implementation commit,
the tests or command that establish the result, and, where applicable,
an artifact path with its SHA-256 digest. The principle is that what
cannot be shown does not exist.

\subsubsection{Work Item Structure}\label{work-item-structure}

The corpus is organized in three tracks:

\begin{itemize}
\tightlist
\item\label{lstart:8}
  \textbf{WI-METHOD:} runtime models, artifact contracts and execution
  rules; 84 documents at the first evaluation, 105 after the extended
  evaluation (Section 1).
\item
  \textbf{WI-TOOLS:} command-line and provider infrastructure.
\item
  \textbf{WI-REFAPP:} reference applications.
\label{lend:8}\end{itemize}

Each WI also has a \emph{role}, which captures its semantic function:
execution\_model, artifact\_contract, verification, documentation,
governance, integration, evaluation or specification (Section 3.5.3
gives the counts). The canonical structure has the following fields:

\begin{itemize}
\tightlist
\item\label{lstart:9}
  WI-ID;
\item
  track and role;
\item
  status (PLANNED, IN\_PROGRESS, DONE);
\item
  title and objective;
\item
  produces and consumes (or depends on);
\item
  constraints;
\item
  verify.
\label{lend:9}\end{itemize}

\subsubsection{State of the Corpus and
Consistency}\label{state-of-the-corpus-and-consistency}

The corpus grew incrementally, and its documents vary in structural
completeness. The counts below cover all 84 WI-METHOD documents up to
WI-METHOD-0084 (WI-METHOD-0001 to 0084) and were obtained by a script
over the documents as committed at that point:

\begin{itemize}
\tightlist
\item\label{lstart:10}
  34 had an explicit track field (a \texttt{Track:} line or a Track
  heading);
\item
  24 had a section listing their outputs or deliverables, and 11 a
  section listing their inputs;
\item
  51 had a Verify or Verify Pointer section;
\item
  none had a role field.
\label{lend:10}\end{itemize}

The role of every document, and the products and inputs of the remaining
documents, had to be inferred from their content.

Formalizing the corpus (Section 3.5.3) made these gaps measurable and
closed several of them. Every document now has an explicit role.
Products are declared for every WI on which another WI depends. The
status and verification facts used by the governance rules are extracted
from each document. The audit carried out during the extended evaluation
found 13 documents whose status line had not been updated when the work
was closed, and 12 whose verify pointer had never been recorded. Each
was checked against the git history and against its tests. One WI
(WI-METHOD-0053) has no recorded evidence, and three of the tests
touched by its implementation commit now fail; the validation reports it
as incomplete.

\subsubsection{The WI Corpus as a Knowledge
Base}\label{the-wi-corpus-as-a-knowledge-base}

The WI-METHOD corpus has been formalized as an F-logic knowledge base in
ErgoAI 3.0 {[}5{]}, {[}19{]}--{[}21{]} and is validated by rules over
that knowledge base. The formalization was carried out on the 84
documents of the first evaluation. It has been kept current since, and
at the time of writing covers all 105 documents. This subsection
describes the knowledge base of the corpus: what is represented, where
its facts come from, what the validation reports on the current corpus,
and what role the validation has in the methodology. The languages, the
rules, the meta level that checks the rules, and the second knowledge
base, built on the first, that decides the verdicts of the evaluation
are the subject of Section 4.

\textbf{Knowledge base and the origin of its facts.} The TBox declares
\texttt{WorkItem} with the subclass \texttt{MethodologyWI} and typed
signatures (Listing 1). The ABox (\texttt{prometheon\_wi\_full.ergo})
has one instance per document, with three kinds of facts, each with a
stated origin:

\begin{itemize}
\tightlist
\item\label{lstart:11}
  \textbf{Roles} come from LLM-assisted extraction followed by a manual
  semantic review of every assignment. The review was necessary:
  extraction had classified roles from titles and assigned 54 of 84 WIs
  to \texttt{execution\_model}; after reading each document's objective,
  22 were reclassified and \texttt{execution\_model} fell to 32.
\item
  \textbf{Products and dependencies} come from the documents and, where
  a document names no file, from the files added or changed by the WI's
  own commits. Specification WIs, whose commits change only their own
  document, produce that document.
\item
  \textbf{Status and verification evidence} are not entered by hand. A
  script reads each document's status line and records
  \texttt{has\_verify} only if the document contains verification
  evidence: a verify pointer, an implementation commit, or a recorded
  verification log with its SHA-256 digest. A pointer section that is
  empty or still ``pending'' does not count.
\label{lend:11}\end{itemize}

\medskip
\begin{Verbatim}[breaklines,breakanywhere,fontsize=\small]
// TBox
WorkItem[].
MethodologyWI :: WorkItem.
WorkItem[| role       => \symbol  |].
WorkItem[| status     => \symbol  |].
WorkItem[| has_verify => \boolean |].
#include prometheon_wi_status.ergo.      // status and has_verify, extracted from the documents

// ABox (excerpt)
wi_method_0090 : MethodologyWI[ role -> execution_model ].
wi_method_0090 : MethodologyWI[ produces -> src_contextpackager_prometheon_execution_recovery_py ].
wi_method_0090 : MethodologyWI[ depends_on -> wi_method_0086 ].
wi_method_0090 : MethodologyWI[ depends_on -> wi_method_0088 ].
wi_method_0090 : MethodologyWI[ depends_on -> wi_method_0089 ].

// prometheon_wi_status.ergo (generated, excerpt)
wi_method_0053 : MethodologyWI[ status -> done, has_verify -> \false ].
wi_method_0090 : MethodologyWI[ status -> done, has_verify -> \true ].
\end{Verbatim}

\emph{Listing 1. TBox and an excerpt of the ABox. Status and
verification facts are generated from the WI documents.}

\medskip

\textbf{What the validation checks.} The governance rules (Section 4.2,
Listing 3) define when a Work Item is complete (\texttt{wi\_complete}:
status done and verification evidence recorded), when a dependency is a
gap (it points to a Work Item that declares no product), the transitive
dependency closure and its depth, the roles present and their counts,
and when a completed Work Item is an orphan (neither dependency nor
product). Three invariants are stated as data and checked by one rule:
every Work Item is complete with evidence, its dependencies declare
products, and it is linked to the corpus, with the two general protocols
declared as legitimate roots. A meta level checks that every rule in use
is defined and tested in both directions (Section 4.2, Listing 4).

\textbf{Results.} On the current corpus (Listing 2):

\begin{itemize}
\tightlist
\item\label{lstart:12}
  104 of the 105 instances satisfy \texttt{wi\_complete}; the invariant
  \texttt{complete\_with\_evidence} reports one violation. The
  exception, WI-METHOD-0053, has no recorded verification evidence, and
  three of the five tests touched by its implementation commit fail
  today. This regression arose after the WI was closed, and the
  validation reports it.
\item
  No WI depends on another that declares no product, and no completed WI
  outside the two declared roots is unlinked. The roots are
  WI-METHOD-0003 and WI-METHOD-0004, the two general protocols: Q7 lists
  them as orphans, and the validation file exempts them from
  \texttt{linked\_to\_corpus}.
\item
  The meta level finds every one of the 12 derived predicates in use
  defined; in the rule tests, every rule is tested both ways.
\item
  The largest number of transitive ancestors of a WI is 30
  (WI-METHOD-0102 and WI-METHOD-0105, counted as distinct WIs; finding 6
  of Section 4.6).
\item
  The full validation completes in 1.4 seconds (ErgoAI 3.0, Windows
  x64).
\label{lend:12}\end{itemize}

\medskip
\begin{Verbatim}[breaklines,breakanywhere,fontsize=\small]
  ErgoAI 3.0  |  105 WI-METHOD instances
--- Q1: wi_complete (DONE + has_verify) ---
  Total wi_complete: 104/105
--- Q6: deep_chain (transitive deps >= 10) ---
  depth=30  wi_method_0105
  depth=30  wi_method_0102
  depth=29  wi_method_0100
  depth=28  wi_method_0098   ...
--- Q7: orphan WIs (no deps, no produces) ---
  orphan: wi_method_0003
  orphan: wi_method_0004
--- Q8: chain_gap (dependency on a WI without declared product) ---
  WIs depended on without declared product: 0
--- Q9: invariants (violates(Invariant, WI)) ---
  complete_with_evidence (wi_complete): 1 violation(s)
  dependencies_productive (deps_declare_products): 0 violation(s)
  linked_to_corpus (linked): 0 violation(s)
  violation: complete_with_evidence wi_method_0053
--- Q10: meta level (rule introspection) ---
  derived predicates in use: 12, without a defining rule: 0
Times (in seconds): elapsed = 1.363; pure CPU = 1.328
\end{Verbatim}

\emph{Listing 2. Excerpt of the output of the full validation (complete
in Listing A.6).}

\medskip

\textbf{Consistency and completeness of the corpus.} The two properties
are treated differently. Consistency is an obligation, and the knowledge
base checks it in the forms in which it can be stated over the corpus:
every dependency points to a Work Item that declares a product, every
Work Item outside the two declared exemptions has a dependency or a
product, every rule in use is defined and tested in both directions,
every planned frame matches an action contract declared by a complete
Work Item, and every error class the runtime can raise is recovered by
one (Sections 4.3 and 7.5). Conflicting evidence about a run is decided
by priorities whose authority comes from the corpus (Sections 4.2 and
6.4). The dependency graph (136 edges) decomposes into 13 independent
components: eight connected subsets, the largest with 42 Work Items, and
five Work Items without dependencies in either direction, among them the
two exempt roots. Two Work Items close their component transitively
(WI-METHOD-0053 and WI-METHOD-0065), and a check of consistency can be
confined to the component a change touches (computed from the dependency
facts of the knowledge base). What the knowledge base does not check is
the content of the norms written in prose (Section 4.7). Completeness,
by contrast, is not a property the corpus can reach. The set of norms is
extended whenever evidence exposes a defect that no Work Item covers,
which is how the thirteen Work Items of the extended evaluation arose
(Section 6.6). The knowledge base can show only that the corpus is
complete relative to what it declares, as in the check of recovery
coverage; extending it from runtime evidence is the subject of Section
7.6.

\textbf{Role in the methodology.} The formalization is first a
governance layer between runs. It validates the evolution of the corpus,
and its result is part of the evidence with which a WI is closed. The
thirteen WIs added during the extended evaluation (WI-METHOD-0093 to
WI-METHOD-0105) were entered into the knowledge base and validated in
this way before closure. Since WI-METHOD-0103, the pipeline also checks
each run against the same knowledge base before it starts: the frames
planned for the run are checked against the action contracts declared by
Work Items, and the error classes the run can raise against the Work
Items that recover them (Sections 4.3 and 7.5). This gate entered the
pipeline after the evaluation runs, and none of the series of Section 6
ran with it. The reasoner is not consulted for each frame during a run,
nor for the content of artifacts. Section 5.6 shows why content matters:
natural-language module designs asserted compliance with acceptance
criteria that the generated code did not meet, and compliance that is
checked by a reasoner cannot be asserted in that way.

\section{Logical Foundations of Methodological
Governance}\label{logical-foundations-of-methodological-governance}

Logic is used in software engineering mostly to represent knowledge
about software: its specifications, models, programs and their
properties. In Prometheon, the knowledge base of Section 3.5.3
represents something else as well. Its objects are the norms of the
methodology by which software is generated, evaluated and accepted: the
Work Items, their status and evidence, the rules that check them, the
precedence among kinds of evidence about a run, and the contracts that a
planned run has to satisfy. This section explains how that knowledge is
represented and reasoned about, why each formalism was chosen, how the
mechanisms are connected, and what has been established about them. It
collects the logic that the methodology (Section 3.5.3), the evaluation
(Section 6.4) and the discussion of runtime governance (Section 7.5)
rely on, and Appendix A gives the files.

Claims about the logical layer are made at different strengths, and this
section keeps them apart. A property of a language or of its semantics
is a known result of the literature, and it is not a property of
Prometheon. The knowledge base inherits such a property only to the
extent that its programs fall within the scope of the result. Results of
the literature are of three kinds, properties of a language or its
semantics, properties of a class of programs, and properties of an
evaluation method under stated conditions, and none is transferred to
another kind. A property of the implementation is taken from its
documentation or its source, and the behaviour of Prometheon's knowledge
bases from checks of them. A mechanism may be designed, implemented,
tested or replayed over archived artifacts, or evaluated in generation
series. Section 4.4 labels each claim with one or more of these
statuses: \textbf{{[}F{]}} formal property of the language or semantics,
\textbf{{[}D{]}} designed, \textbf{{[}I{]}} implemented,
\textbf{{[}R{]}} implemented and verified by tests or by replay over
archived artifacts, \textbf{{[}E{]}} empirically evaluated in generation
series, \textbf{{[}O{]}} open. The labels are not a scale, and a claim
can carry several of them. Four uses of logic are distinguished
throughout. The methodological knowledge is represented and governed
between runs. The verdicts of archived runs are adjudicated
retrospectively. A runtime mechanism, the pre-execution gate, is
implemented and verified by replay. Generation under active logical
governance at run time has not been evaluated.

\subsection{Methodological Knowledge as an Object of
Representation}\label{methodological-knowledge-as-an-object-of-representation}

A Work Item is a norm of the methodology: it states a requirement, the
artifacts it produces and depends on, and how its fulfilment is verified
(Section 3.5.1). Written as a document, a norm can be read and followed.
Represented as an object of a knowledge base, with typed attributes and
relations, it can also be queried, checked and related to other norms by
rules. Prometheon represents four kinds of statements about its
methodology in this way, all in one knowledge base:

\begin{itemize}
\tightlist
\item\label{lstart:13}
  \textbf{Statements about Work Items.} Each Work Item is an instance
  with its role, status, verification evidence, products, dependencies,
  action contracts and the error classes it recovers. Rules state what
  the corpus must satisfy, for example that a completed Work Item
  carries verification evidence and that every dependency points to a
  Work Item that declares a product (Section 3.5.3).
\item
  \textbf{Statements about the rules.} That every predicate in use is
  defined, and that every rule is tested both where it should hold and
  where it should fail, are statements about the rule base, and the
  knowledge base checks them like any other property.
\item
  \textbf{Statements about evidence and its precedence.} Each archived
  run carries several kinds of evidence about the same question, whether
  the delivered program behaves as required. Which kind prevails when
  they disagree is a methodological decision. It is stated as a set of
  defeasible rules with priorities, and a priority holds only on the
  authority of a Work Item that is complete in the corpus.
\item
  \textbf{Statements about the plan of a run.} The frames planned for a
  run must match the action contracts declared by complete Work Items,
  and every error class the run can raise must be recovered by one.
\label{lend:13}\end{itemize}

The four kinds share predicates. The definition of a complete Work Item,
\texttt{wi\_complete}, validates the corpus, grants authority to the
priorities among verdict rules, and is the authority condition of the
gate. A change of the corpus therefore changes, by derivation and not by
a separate update, which priorities hold and which plans are admitted. A
requirement for the acceptance of a run is in this way traced to the
state of the methodology that imposes it. This is the central idea of
the logical layer: the methodology is itself the object of the same
explicit, checkable reasoning that judges its products. The novelty
claimed is not in the formalisms, which are established, but in this use
of them and in the results reported in Sections 3.5.3, 4.6 and 6.4.

\subsection{The Formalisms and Their Formal
Properties}\label{the-formalisms-and-their-formal-properties}

The knowledge base is written in ErgoAI 3.0, the successor of Flora-2
{[}18{]}, {[}21{]}, whose language combines F-logic {[}19{]}, {[}20{]},
HiLog {[}5{]}, reification {[}39{]}, defeasible rules under
argumentation theories {[}36{]}, and default negation under the
well-founded semantics {[}35{]}. ErgoAI compiles a knowledge base into a
program of XSB, which evaluates queries under the well-founded semantics
by tabled resolution {[}6{]}, {[}32{]}. Each formalism was chosen for a
problem of the domain, and each is used for that problem only.

\textbf{Frames and class membership (F-logic).} A Work Item is an object
with typed attributes (role, status, verification evidence) and typed
relations (\texttt{produces}, \texttt{depends\_on}). It maps directly to
F-logic class membership and object methods, without an encoding through
property restrictions as in OWL and description-logic reasoners. F-logic
gives frames, class membership and the subclass relation a
model-theoretic semantics {[}19{]}, {[}20{]} \textbf{{[}F{]}}. The
knowledge base uses class membership, subclassing
(\texttt{MethodologyWI\ ::\ WorkItem}) and attribute values; the
signatures of Listing 1 declare types, and no result reported here
depends on type checking. No value is inherited from a class to its
members, although the default semantics of an ErgoAI module provides
nonmonotonic inheritance of class-level values {[}22{]}, {[}40{]}; this
matters for the two-valuedness argument below.

\textbf{Rules with default negation, under the well-founded semantics.}
Governance rules quantify over the corpus as a whole, for example
``every completed Work Item carries verification evidence'', and use
default negation (\texttt{\textbackslash{}naf}, ``not derivable''): a
dependency is a gap if the Work Item it points to declares no product
(Listing 3). Recursion computes the transitive dependency closure, and
aggregates compute counts. These rules are written in the same language
as the facts, and the XSB engine evaluates the recursive closures with
tabling, fast enough to run the full validation after every change of
the corpus. The well-founded semantics defines the meaning of a normal
logic program, whose rules may contain default negation, as its
well-founded partial model {[}35{]}, which is three-valued in general:
an atom can be true, false or undefined, the last for example when it
depends on itself through default negation, as in
\texttt{p\ :-\ \textbackslash{}naf\ p} {[}22{]} \textbf{{[}F{]}}. The
governance answers are useful only if they are two-valued, so that ``no
violation'' means that no violation is derivable and not that the
question is undefined. Whether they are is established below by a check,
not inferred from the semantics.

\medskip
\begin{Verbatim}[breaklines,breakanywhere,fontsize=\small]
wi_complete(?WI) :-
    ?WI : WorkItem[status -> done],
    ?WI : WorkItem[has_verify -> \true].

chain_gap(?WI, ?Dep) :-
    ?WI : WorkItem[depends_on -> ?Dep],
    \naf ?Dep : WorkItem[produces -> ?_].

transitive_dep(?WI, ?Ancestor) :- ?WI : WorkItem[depends_on -> ?Ancestor].
transitive_dep(?WI, ?Ancestor) :- ?WI : WorkItem[depends_on -> ?Mid],
                                  transitive_dep(?Mid, ?Ancestor).

deep_chain(?WI, ?Depth) :-
    ?WI : WorkItem[status -> done],
    ?Depth = countdistinct{?A | transitive_dep(?WI, ?A), ?A : WorkItem[]},
    ?Depth >= 10.

// HiLog: a predicate name parameterized by a term
wi_with_role(?Role)(?WI) :- ?WI : WorkItem[role -> ?Role].

// HiLog: invariants are data; the predicate is applied as ?P(?X)
invariant(complete_with_evidence,  MethodologyWI, wi_complete).
invariant(dependencies_productive, MethodologyWI, deps_declare_products).
invariant(linked_to_corpus,        MethodologyWI, linked).
exempt(linked_to_corpus, wi_method_0003).        // general protocols: legitimate roots
exempt(linked_to_corpus, wi_method_0004).

violates(?Inv, ?X) :-
    invariant(?Inv, ?Class, ?P), ?X : ?Class,
    \naf ?P(?X), \naf exempt(?Inv, ?X).
\end{Verbatim}

\emph{Listing 3. Governance rules: first-order rules over F-logic
frames, with tabled recursion and an aggregate (upper part), and the two
uses of HiLog (lower part).}

\medskip

Thirteen rule clauses (\texttt{prometheon\_governance\_rules.ergo})
define the completeness invariant \texttt{wi\_complete};
\texttt{chain\_gap}, a dependency on a Work Item that declares no
product; the transitive dependency closure and dependency depth; role
presence and role counts; \texttt{orphan\_wi}, a completed Work Item
with neither dependency nor product; and the generic check of
invariants.

\textbf{Higher-order syntax (HiLog).} Some governance statements are
about predicates rather than about Work Items: ``every registered
invariant holds for every member of its class'', ``every rule in use is
defined and tested''. HiLog allows a variable in the position of a
predicate and treats formulas as terms, with a higher-order syntax and a
first-order semantics {[}5{]} \textbf{{[}F{]}}. These statements are
therefore rules of the same knowledge base rather than scripts outside
it. An earlier version of the rule set was written in HiLog syntax, but
none of its rules used a higher-order feature, and three were copies of
one pattern, one rule per role. The present rule set uses HiLog only
where it does work that first-order rules cannot do without repetition
(WI-METHOD-0100):

\begin{itemize}
\tightlist
\item\label{lstart:14}
  \textbf{Parameterized predicates.} \texttt{wi\_with\_role(?Role)} is a
  predicate \emph{name} built from a term;
  \texttt{wi\_with\_role(verification)(?WI)} is the view of verification
  Work Items. One rule replaces one rule per role, and a new role needs
  no new rule.
\item
  \textbf{Invariants as data.} An invariant is a fact that names the
  class it ranges over and the predicate that must hold for every
  member. One rule, \texttt{violates}, applies the predicate as
  \texttt{?P(?X)} to every member. A new invariant is one fact, not a
  new query, and the validation reports every invariant in the same
  form. Declared exceptions, such as the two general protocols that are
  legitimate roots of the corpus, are facts as well.
\label{lend:14}\end{itemize}

\textbf{Reification, and a meta level.} A governance rule that never
fires is indistinguishable from a corpus without violations. The rules
are therefore tested on a small fixture with seeded violations. The
expected answers form a table of reified goals,
\texttt{expect(Name,\ \$\{Goal\},\ Expected)}, in which a goal is stored
as a term by the reification operator \texttt{\$\{...\}} of ErgoAI
{[}22{]}, whose semantics in F-logic is given in {[}39{]}. One generic
rule checks every row: a goal expected to hold is called, and a goal
expected to fail is called under default negation (41 rows; Listing 4).
On top of the rules, a meta-level module
(\texttt{prometheon\_meta.ergo}) states two properties of the rule base
itself, and the reasoner checks them like any other property:

\begin{itemize}
\tightlist
\item\label{lstart:15}
  \textbf{M1, every derived predicate in use has a defining rule.} The
  predicates used by validation queries and invariants are registered
  with their arity, including the parameterized family
  \texttt{wi\_with\_role(?\_)}, and rule introspection
  (\texttt{clause\{\}}) confirms that a defining rule is loaded. This is
  exactly the defect described as finding 4 in Section 4.6. A query had
  referred to a rule that was not loaded, so it reported no gaps until
  the rules themselves were tested. When the definition of
  \texttt{chain\_gap} is removed, M1 reports \texttt{chain\_gap/2}, and
  the test of M1 fails. The program name of this check,
  \texttt{undefined\_in\_use}, means ``used without a definition''; it
  has nothing to do with the truth value \emph{undefined} of the
  well-founded semantics.
\item
  \textbf{M2, every rule is tested both ways.} HiLog unification of each
  reified goal with the pattern \texttt{\$\{?P(?\_)\}} (or
  \texttt{\$\{?P(?\_,?\_)\}}) recovers the predicate under test,
  including parameterized names such as
  \texttt{wi\_with\_role(governance)}. M2 then requires, for each rule
  in use, at least one row that expects it to hold and one that expects
  it to fail. A rule that is tested only where it fires could still fire
  everywhere. When the only failing expectation of \texttt{deep\_chain}
  is removed, M2 reports it.
\label{lend:15}\end{itemize}

Both negative controls, and a third for the authority of the verdict
rules described below, are part of the regular test suite of the
implementation.

\medskip
\begin{Verbatim}[breaklines,breakanywhere,fontsize=\small]
// the test table (excerpt): reified goals and the expected outcome
expect(chain_gap_detects_seeded_gap,       ${chain_gap(t_a, t_root)},            \true).
expect(chain_gap_ignores_declared_product, ${chain_gap(t_b, t_a)},               \false).
expect(view_other_role,                    ${wi_with_role(governance)(t_a)},     \false).
expect(violates_exempt_root,               ${violates(linked_to_corpus, t_root)}, \false).
expect(violates_undeclared_orphan,         ${violates(linked_to_corpus, t_e)},    \true).
expect(meta_all_predicates_defined,        ${undefined_in_use(?_, ?_)},          \false).
expect(meta_every_rule_tested_both_ways,   ${untested(?_, ?_, ?_)},              \false).

passes(?Name) :- expect(?Name, ?G, \true),  ?G.
passes(?Name) :- expect(?Name, ?G, \false), \naf ?G.

// prometheon_meta.ergo (excerpt)
in_use(chain_gap, chain_gap, 2).     in_use(wi_with_role, wi_with_role(?_), 1).
defined(?P, 1) :- clause{?P(?_), ?_}.
defined(?P, 2) :- clause{?P(?_, ?_), ?_}.
defined_key(?K, ?N)      :- in_use(?K, ?P, ?N), defined(?P, ?N).
undefined_in_use(?K, ?N) :- in_use(?K, ?_, ?N), \naf defined_key(?K, ?N).        // M1
goal_predicate(?G, ?P, 1) :- ?G = ${?P(?_)}.
goal_predicate(?G, ?P, 2) :- ?G = ${?P(?_, ?_)}.
tested(?K, ?N, ?Pol) :- in_use(?K, ?P, ?N), expect(?_, ?G, ?Pol), goal_predicate(?G, ?P, ?N).
untested(?K, ?N, holds) :- in_use(?K, ?_, ?N), \naf tested(?K, ?N, \true).        // M2
untested(?K, ?N, fails) :- in_use(?K, ?_, ?N), \naf tested(?K, ?N, \false).
\end{Verbatim}

\emph{Listing 4. Rule tests as a table of reified goals, and the meta
level: definition (M1) and two-way test coverage (M2) of every rule in
use. Default negation is applied to ground keys only.}

\medskip

\textbf{Defeasible rules under an argumentation theory.} The second
knowledge base, built on the first, concerns the evaluation
(WI-METHOD-0098, 0100). Each run carries several kinds of evidence about
the same question, whether the delivered program behaves as required:
the structural criterion of the suite, the execution proof, the
functional check and the critic's severity. They often disagree (Section
6.4). A precedence among them is a methodological decision with
exceptions, which classical rules cannot state without enumerating every
combination: a valid execution proof establishes by default that the
program behaves, unless deterministic evidence shows that it does not.
The atom \texttt{behaves(R)} names the conclusion of this precedence:
that the evidence of run R, weighed in this way, supports accepting its
program as behaving as required. It is a methodological verdict, not a
verification of the program's behaviour, and it is only as strong as the
evidence it rests on. ErgoAI states such a precedence as defeasible
rules under an argumentation theory {[}36{]}, {[}25{]}. A labelled rule
is defeasible, and a rule without a label is strict {[}22{]}. A
defeasible rule holds unless it is defeated: refuted by an applicable
opposing rule that overrides it, or rebutted by an applicable opposing
rule when neither of the two is refuted. Two applicable rules with
opposing conclusions and no priority between them therefore defeat each
other, and neither conclusion is derived: neither the positive
conclusion nor its explicit negation holds. Under the definitions of Wan
et al., this mutual defeat is a property of their family of courteous
argumentation theories, which subsumes the generalized courteous logic
programs (GCLP) {[}36{]} \textbf{{[}F{]}}; it is not a property of
defeasible reasoning in general. ErgoAI's default argumentation theory,
\texttt{\textbackslash{}gcl} (Generalized Courteous Logic), which the
verdict knowledge base uses, is a concrete theory: its source in the
installed version 3.0 describes it as derived from GCLP with modified
defeat and rebuttal and with support for cancellation, and defeats a
rule by an opposing candidate that refutes or rebuts it and is not
itself compromised. The manual describes the resulting behaviour: with
no priority between two such rules, both conclusions are false {[}22{]}.
The precedence is stated in this way (Listing 5). Each rule has a label
and names the Work Item that introduced it. A priority between two
labels is a fact, and it takes effect
(\texttt{\textbackslash{}overrides}) only if the Work Item behind the
prevailing rule is complete, with recorded evidence, in the corpus. The
verdict module loads the corpus for this purpose, so the same
\texttt{wi\_complete} that validates the corpus also grants authority to
the rules that judge the evaluation. When WI-METHOD-0097 is marked
incomplete in a test, the priority of its rule lapses: a seeded silent
program is no longer rejected, its verdict stays undecided, and the
priority is reported as unauthorized. The evidence that triggers each
defeater is again a table, applied through a predicate variable. The
facts of each run are extracted from its archived result files by a
script; none is entered by hand.

Two negations occur in these rules, and they are not interchangeable.
\texttt{\textbackslash{}neg\ behaves(R)} is explicit negation: a
positive claim that the program does not behave as required, which must
itself be derived from a rule and its evidence.
\texttt{\textbackslash{}naf\ behaves(R)} is default negation:
\texttt{behaves(R)} is not derivable. The rule for an undecided verdict
(Listing A.7) uses both: a run is undecided when neither
\texttt{behaves(R)} nor \texttt{\textbackslash{}neg\ behaves(R)} is
derivable. Section 4.5 shows that this case occurs, and why it is not a
contradiction.

\medskip
\begin{Verbatim}[breaklines,breakanywhere,fontsize=\small]
:- use_argumentation_theory.

// defaults: the structural acceptance criteria
@{structural_accept}  behaves(?R)      :- structural_pass(?R).
@{proof_valid}        behaves(?R)      :- proof_valid(?R).
@{structural_reject}  \neg behaves(?R) :- structural_fail(?R).

// defeaters: deterministic and behavioural evidence
@{silent_entry}       \neg behaves(?R) :- uninvoked_entry(?R).
@{fails_at_start}     \neg behaves(?R) :- functional_not_runnable(?R).
@{behaviour_fail}     \neg behaves(?R) :- functional_fail(?R).
@{behaviour_pass}     behaves(?R)      :- functional_pass(?R).

// the critic's judgement against deterministic evidence
@{critic_ok}          artifacts_sound(?R)      :- critique(?R, ok).
@{defect_evidence}    \neg artifacts_sound(?R) :- functional_fail(?R).        // and two more

// provenance and priorities are data
rule_source(silent_entry, wi_method_0097).     rule_source(behaviour_fail, wi_method_0098).
priority(silent_entry,   structural_accept).   priority(silent_entry,   proof_valid).
priority(behaviour_fail, structural_accept).   priority(defect_evidence, critic_ok).   // ...

// a priority holds on the authority of a Work Item complete in the corpus
#include "prometheon_verdict_authority.ergo"         // loads the WI corpus; authorized(?WI) :- wi_complete(?WI).
\overrides(?A, ?B)  :- priority(?A, ?B), authorized_rule(?A).
authorized_rule(?L) :- rule_source(?L, ?WI), authorized(?WI).

// HiLog: which evidence triggered the defeater
defeater_evidence(silent_entry,   uninvoked_entry).
defeater_evidence(behaviour_fail, functional_fail).
defeater(?R, ?D) :- defeater_evidence(?D, ?E), ?E(?R).

overturned(?R, ?D)  :- (structural_pass(?R) ; proof_valid(?R)), \neg behaves(?R), defeater(?R, ?D).
rescued(?R)         :- structural_fail(?R), functional_pass(?R), behaves(?R).
critic_defeated(?R) :- critique(?R, ok), \neg artifacts_sound(?R).
\end{Verbatim}

\medskip
\begin{Verbatim}[breaklines,breakanywhere,fontsize=\small]
OVERTURNED|gpt_official_x5/rep01/TEST-2|silent_entry|wi_method_0097
OVERTURNED|gpt_official_x5/rep03/TEST-8|behaviour_fail|wi_method_0098
RESCUED|baseline_gpt_x5/rep01/TEST-8|-|-
CRITIC_DEFEATED|sonnet_official_x5/rep03/TEST-8|-|-
\end{Verbatim}

\emph{Listing 5. Defeasible verdict precedence with priorities as data
and their authority taken from the WI corpus
(\texttt{prometheon\_verdicts.ergo}, excerpt), and four lines of its
output over the evaluation runs (the verdict log, Appendix A.7). The
complete counts are in Table 7.}

\medskip

Over the 660 archived runs of the evaluation, the reasoner overturns 132
structural acceptances, rescues 99 structural rejections, defeats the
critic's \texttt{ok} in 141 runs and leaves one run undecided (Section
4.5); no priority lacks authority. For the 595 runs of the first
analysis, the computation took about 4 s, and a test in the regular
suite recomputes every verdict independently from the same evidence and
requires agreement. The verdicts of all 660 runs were later derived
again from byte-identical copies of the knowledge base, and for the 595
earlier runs they are unchanged (Section 6.4). Making the priorities
conditional on the corpus did not change a single verdict: on the 465
runs available when the change was made, the output is identical, line
by line, to that of the unconditional rules. The difference is that the
authority of each priority is now derived, not asserted. The precedence
itself was written by the author and approved with the Work Item; the
reasoner applies it, and does not learn or revise it. The defeaters
introduced by WI-METHOD-0097 and 0098 prevail over the structural
criterion and over the execution proof as calibrated by WI-METHOD-0095.
Each priority was approved when its Work Item was closed, and each holds
only while that Work Item remains complete. The rules of Listing 5 are a
first instance, with the priorities set by hand, of the mechanism that
Section 7.6 describes as future work, in which priorities among Work
Items would be proposed from runtime evidence and approved between runs.

\textbf{Are the answers two-valued?} The well-founded semantics admits
undefined answers, and the reports of the knowledge bases are useful
only if their answers are true or false. Three observations, each with
its own scope, bear on this.

First, the historical logs cannot answer the question. The reporting
queries print every answer of a goal in a failure-driven loop, and such
a loop prints an answer that is undefined exactly like a true one,
without a mark; a probe in the same ErgoAI version confirms this.
ErgoAI's \texttt{count} aggregate, in this version, counts undefined
members as members; this was shown on control programs, and
\texttt{countdistinct} and the other aggregates were not tested. The
absence of an undefined marker in the logs therefore establishes
nothing. The verdict log, which contains exactly one line for each of
the 660 runs, is consistent with two-valued verdicts, but the argument
from it depends on assumptions about the printing loop that were probed
only outside the argumentation theory, and it is not used as evidence
here.

Second, a direct check asked the reporting predicates as top-level
queries, where ErgoAI marks an undefined answer as such. The queries
were asked with all arguments unbound, of byte-identical copies of the
knowledge bases: the verdict knowledge base that produced the 660
verdicts, and the corpus, rule-test and gate knowledge bases at the
recorded repository state (ErgoAI 3.0). The domain of the answers is
therefore whatever each knowledge base derives, not a sample chosen for
the check. The 58 query checks, over 49 distinct predicates, returned
4,804 answers in total, none of them undefined, while two control
programs with undefined answers were detected in the same kind of
session. The number 4,804 counts returned answers, summed over the 58
checks; it is not the number of possible instances of these predicates,
and false instances are not returned. That no undefined answer was
returned is an empirical result \textbf{{[}R{]}}.

Third, from this result follows a statement about every instance of the
checked queries, not only about the returned ones: in the loaded
versions of the knowledge bases, every instance of these 58 queries is
true or false. This step rests on an assumption about the engine, and
the sources of that assumption differ in kind. SLG resolution, the
tabled evaluation method of XSB, is sound and search-space complete with
respect to the well-founded partial model for all non-floundering
queries, and it terminates for programs with the bounded-term-size
property {[}6{]} \textbf{{[}F{]}}; soundness, completeness and
termination are distinct properties of an evaluation method, each stated
under its own condition. XSB implements SLG resolution {[}32{]}, and its
manual states that queries are evaluated under the well-founded
semantics through it; this is a statement about the implementation,
taken from its documentation, and the theorem about the method does not
establish it by itself. A knowledge base in ErgoAI, however, is compiled
into an XSB program that lies outside the class of normal programs to
which the theorem applies: it contains aggregates, Prolog negation over
built-in tests, and default negation over goals with unbound variables,
which ErgoAI interprets existentially and evaluates with delay {[}21{]},
{[}22{]}. Lying outside that class does not make these programs
incomplete; it means only that the theorem cannot be applied to them as
a proof. That the top-level evaluation of a terminating query returns
every instance that is not false is therefore assumed for these
programs, not proven for them; all 58 queries terminated without error.

Every count that this paper reports from the knowledge bases aggregates
a goal that was checked in this way, with two exceptions: two frame
sub-goals inside \texttt{countdistinct} in the governance rules
(\texttt{?A\ :\ WorkItem{[}{]}} in \texttt{deep\_chain}, and
\texttt{?WI\ :\ MethodologyWI{[}role\ -\textgreater{}\ ?Role{]}} in
\texttt{role\_count}). They are two-valued by an argument from the rules
rather than by the check. No rule in any loaded file has a
class-membership, subclass or frame atom in its head, so these atoms are
given by facts and by ErgoAI's built-in closure axioms. Those axioms are
not free of default negation, and the argument cannot rest on that. In
the installed ErgoAI 3.0, class membership and subclassing are closed by
positive axioms, whose only negations are Prolog tests of fixed built-in
classes, and the existence of an object (\texttt{?A{[}{]}}) is given by
the facts that mention it. Attribute values are different. Under the
default semantics of a module (nonmonotonic inheritance, the default
both in the installed version and in the manual of version 3.1
{[}22{]}), which the loaded files do not change, an attribute value of
an object can also be inherited from a class, nonmonotonically {[}22{]},
{[}40{]}, and the inheritance axiom contains default negation: frame
atoms depend on default negation transitively. Every inherited value,
however, also requires as a positive premise a class-level value
(\texttt{C{[}\textbar{}\ m\ -\textgreater{}\ v\ \textbar{}{]}}), stated
for the class or itself inherited from a superclass, which again
requires one. The loaded files state no class-level value as a fact
(their three class-level frames are type signatures,
\texttt{=\textgreater{}}, a different kind of atom), and none of their
rules has one in its head. The only other rules that conclude a
class-level value are the inheritance axioms, and each of them requires
another class-level value as a positive premise: in this program a
class-level value can be derived only from another one, and none is
given to start from. The class-level value atoms therefore form an
unfounded set in the sense of Van Gelder, Ross and Schlipf {[}35,
Definition 3.1{]}: every rule instance whose head is such an atom has a
positive subgoal in the same set. A set that is unfounded in this sense
with respect to the empty interpretation is contained in the greatest
unfounded set, and the operator whose least fixpoint is the well-founded
semantics makes its atoms false at its first step {[}35, Definitions
3.2--3.6{]}, as in the proof of their Theorem 3.7; ErgoAI's description
of the semantics agrees {[}21{]}. This formal result concerns the
instantiated rules of a general logic program; that the class-level
value atoms of this program satisfy its definition is the argument just
given, and it rests on the axioms as analysed. Every inherited value is
false with them, and the two sub-goals are true exactly for the stated
facts and false otherwise. The argument uses the closure axioms of the
installed ErgoAI 3.0 and the loaded files. It assumes, beyond the
completeness assumption above, that frame and membership goals in
compiled rule bodies are answered through these axioms, as the manual
describes {[}22{]}, so that these axioms are the rules to which the
definition is applied; the loader that connects the two was not traced.
The argument covers these two sub-goals in these knowledge bases, under
these two premises; it is neither an executed check nor a statement
about frame atoms in ErgoAI in general.

What is not established is that the whole well-founded model of each
knowledge base is two-valued \textbf{{[}O{]}}: the check covers 58
queries and the loaded versions, not every predicate, nor other versions
of the knowledge bases, nor the corpus states that are not archived as
files (the corpus before WI-METHOD-0103 against which the gate was
replayed, and the 465 initial stacks of the replay individually).

\subsection{How the Mechanisms
Interact}\label{how-the-mechanisms-interact}

The mechanisms of Section 4.2 form four layers over one knowledge base
(Figure 7). They differ in what they govern and in when they operate.

\begin{itemize}
\tightlist
\item\label{lstart:16}
  \textbf{Corpus layer (between runs).} The Work Item corpus as F-logic
  facts, extracted from the documents (Section 3.5.3), and the
  governance rules over it, first order with HiLog where it saves
  repetition (Listing 3). The full validation runs whenever the corpus
  changes, and its result is part of the evidence with which a Work Item
  is closed.
\item
  \textbf{Meta layer (between runs).} Reified test goals and rule
  introspection check the rule base itself: M1 and M2, with negative
  controls (Listing 4).
\item
  \textbf{Adjudication layer (after runs, over archived artifacts).}
  Facts extracted from the archived results of each run, and labelled
  defeasible rules whose priorities hold on the authority of complete
  Work Items (Listing 5). This layer judges what the runs produced; it
  does not take part in producing it.
\item
  \textbf{Gate layer (before a run).} Facts that describe the initial
  plan of a run, exported by the runtime before the first LLM call,
  checked against the corpus by four properties (Listing A.11):

  \begin{itemize}
  \tightlist
  \item
    \textbf{G1, contract.} Every planned action is declared by a Work
    Item with the same input and output kinds. WI-METHOD-0080 declares
    \texttt{analyze\_work\_plan}, \texttt{derive\_synthesis\_model},
    \texttt{generate\_module\_design} and
    \texttt{generate\_code\_fragment}; until the extended evaluation the
    declaration existed only in its prose, and it is now a fact of the
    knowledge base.
  \item
    \textbf{G2, data flow.} Every input of a frame is the work plan or
    the output of an earlier frame.
  \item
    \textbf{G3, authority.} A Work Item that declares the action is
    complete in the corpus (\texttt{wi\_complete}).
  \item
    \textbf{G4, recovery coverage.} Every error class the run can raise
    is handled by a complete Work Item (\texttt{handles\_error} facts).
    The classes are exported from the code, and a test fails when the
    runtime records a class that is not exported.
  \end{itemize}
\label{lend:16}\end{itemize}

The layers are connected through shared predicates, not through copies
of data. \texttt{wi\_complete} is defined once, in the corpus layer. The
adjudication layer uses it as the authority of its priorities, and the
gate uses it as G3. The meta layer ranges over the rules of the corpus
layer. A Work Item that loses its verification evidence is therefore
reported by the validation, its priorities lapse in the adjudication,
and the frames it governs are stopped by the gate, all from one fact.

\begin{figure}[p]\label{flt:7}
\centering
\makebox[\linewidth][c]{\includegraphics{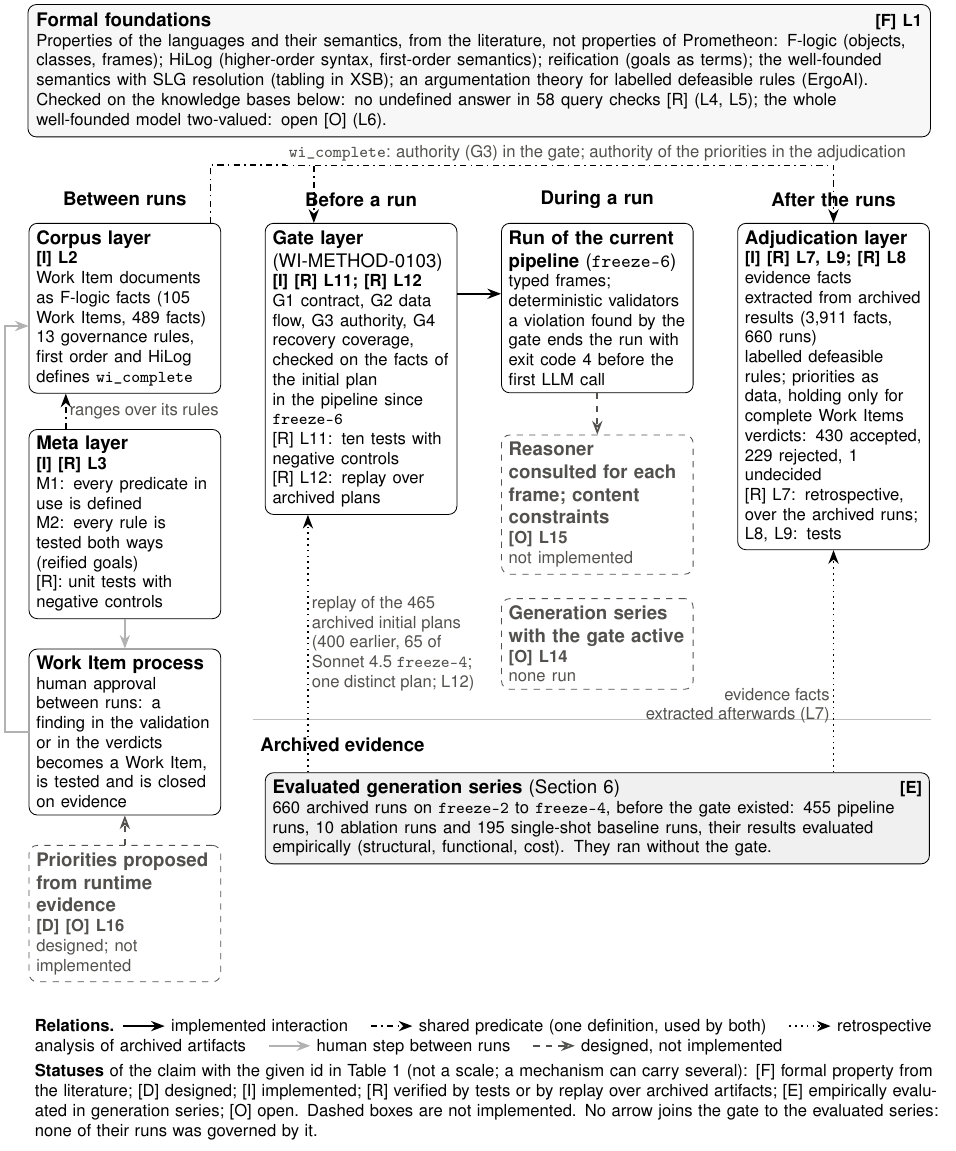}}
\caption{Figure 7: The four layers of the logical governance of
Prometheon, and when each operates. The corpus and meta layers govern
the Work Item corpus between runs; the gate checks the plan of a run
before its first LLM call (in the pipeline since \texttt{freeze-6}); the
adjudication layer decides the verdicts over the archived evidence of
completed runs. One definition, \texttt{wi\_complete}, gives the gate
its authority check (G3) and the adjudication the authority of its
priorities. Each mechanism carries the status of its claim in Table 1,
and the arrows keep implemented interaction, a shared predicate,
retrospective analysis of archived artifacts, human steps between runs
and designed relations apart. The evaluated series of Section 6 ran
before the gate existed: the gate was verified on their archived plans
by replay, and no series ran under it. Table 1 gives the precise
classification.}
\end{figure}

\textbf{Extent of the formalization.} The formalization covers the whole
record, not a sample of it. Every Work Item document of the corpus is an
instance of the knowledge base, with 489 facts on roles, products,
dependencies, action contracts and recovery coverage. Every one of the
660 evaluation runs is a set of evidence facts, 3,911 in all, and every
one is adjudicated by the verdict rules; the 595 runs of the first
analysis contribute the same 3,496 facts as before, and the 65 runs of
the Claude Sonnet 4.5 series at \texttt{freeze-4} contribute 415,
counted with the same procedure as Table A.1. The rules themselves are
tested: each in both directions, and the meta level and the authority of
the priorities each with a negative control. The rule base is small: 22
rules over the corpus (13 governance rules and 9 at the meta level), 21
over the verdicts, one for the authority of their priorities and 14 in
the pre-execution gate, 58 rules in about 150 lines. It is small because
one rule ranges over the whole corpus, or over every run, and because
HiLog replaces families of rules and queries by one rule over data:
\texttt{wi\_with\_role(?Role)(?WI)} defines the Work Items of every role
at once. Reification makes the tests data: their goals are stored as
terms (\texttt{\$\{...\}}), which the meta level examines. Appendix A
lists the files, with what is written by hand and what is generated.

\subsection{Status of the Governance
Mechanisms}\label{status-of-the-governance-mechanisms}

Table 1 states, for each claim about the logical layer, its status and
the kind of evidence behind it. A status belongs to the claim as worded,
with its scope, and not to a component as a whole.

\begin{table}[htbp]\label{flt:8}
\noindent Table 1: Claims about the logical layer, their status and evidence.
\par\smallskip
\small
\begin{tabular}{@{}
  >{\raggedright\arraybackslash}p{(\linewidth - 8\tabcolsep) * \real{0.0566}}
  >{\raggedright\arraybackslash}p{(\linewidth - 8\tabcolsep) * \real{0.5472}}
  >{\raggedright\arraybackslash}p{(\linewidth - 8\tabcolsep) * \real{0.0943}}
  >{\raggedright\arraybackslash}p{(\linewidth - 8\tabcolsep) * \real{0.1698}}
  >{\raggedright\arraybackslash}p{(\linewidth - 8\tabcolsep) * \real{0.1321}}@{}}
\toprule\noalign{}
\begin{minipage}[b]{\linewidth}\raggedright
\#
\end{minipage} & \begin{minipage}[b]{\linewidth}\raggedright
Claim (scope)
\end{minipage} & \begin{minipage}[b]{\linewidth}\raggedright
Status
\end{minipage} & \begin{minipage}[b]{\linewidth}\raggedright
Kind of verification
\end{minipage} & \begin{minipage}[b]{\linewidth}\raggedright
Evidence
\end{minipage} \\
\midrule\noalign{}
L1 & Well-founded semantics: a partial model, three-valued in general;
SLG: sound and complete for it on non-floundering queries; F-logic:
model-theoretic semantics; HiLog: higher-order syntax, first-order
semantics; courteous theories: unordered conflicting rules defeat each
other & {[}F{]} & literature & {[}5{]}, {[}6{]}, {[}18{]}, {[}19{]},
{[}20{]}, {[}35{]}, {[}36{]} \\
L2 & The 105 Work Items are instances with extracted status and evidence
facts, validated by 13 governance rules; 104 are complete, and the
exception is reported & {[}I{]} & validation over the corpus & Section
3.5.3, Listing 2, A.6 \\
L3 & Every rule is tested in both directions, M1 and M2 hold, and each
detects its seeded defect & {[}I{]} {[}R{]} & unit tests on a fixture,
negative controls & Listing 4, A.5 \\
L4 & The 58 query checks over 49 predicates of the four knowledge bases
return no undefined answer, in the loaded versions & {[}R{]} & direct
query check, with positive controls & Section 4.2 \\
L5 & Under the completeness assumption, every instance of these 58
queries is true or false in the loaded versions; so are the two frame
sub-goals inside aggregates, by an argument with one more premise &
{[}R{]} & queries: from L4; sub-goals: argument from ErgoAI 3.0 axioms &
Section 4.2 \\
L6 & The whole well-founded model of each knowledge base is two-valued &
{[}O{]} & none & Section 4.2 \\
L7 & All 660 archived runs are adjudicated by defeasible rules: 430
accepted, 229 rejected, 1 undecided (132 overturned, 99 rescued, 141
critic judgements defeated); every priority authorized & {[}I{]} {[}R{]}
& retrospective adjudication of archived runs & Table 7, A.7 \\
L8 & The exported verdicts agree with an independent computation from
the same evidence (595 runs of the first analysis) & {[}R{]} &
regression test of the suite & Section 6.4 \\
L9 & A priority holds only while the Work Item behind it is complete,
and lapses when it is not & {[}I{]} {[}R{]} & unit test, negative
control & Section 4.2, A.7 \\
L10 & Every declared failure class of the recovery taxonomy is covered,
relative to the declared list & {[}I{]} & demonstration knowledge base &
Section 4.6 (finding 3), A.9 \\
L11 & The pre-execution gate checks G1-G4 before the first LLM call and
stops a violating run (pipeline since \texttt{freeze-6}) & {[}I{]}
{[}R{]} & ten tests, with negative controls for every property & Section
7.5, A.8 \\
L12 & The gate passes the reconstructed initial plans of the 465
archived pipeline and ablation runs, and stops each against the corpus
before WI-METHOD-0103 & {[}R{]} & replay over archived plans & Sections
6.6, 7.5 \\
L13 & The requirements of a delivery are completed deterministically
(WI-METHOD-0104; code, not a logical mechanism) & {[}I{]} {[}R{]} &
replay over 452 archived deliveries & Section 6.6 \\
L14 & Generation series run with the gate active, and their results &
{[}O{]} & none: no series ran on \texttt{freeze-6} & Section 7.5 \\
L15 & Consultation of the reasoner for each frame during a run, and
content constraints on artifacts & {[}O{]} & none & Sections 4.7, 7.5 \\
L16 & Priorities among Work Items proposed from runtime evidence and
approved between runs & {[}D{]} {[}O{]} & none & Section 7.6 \\
\bottomrule\noalign{}
\end{tabular}
\end{table}

No claim about the logical layer carries {[}E{]}. The generation series
of Section 6 were evaluated, and their archived results were adjudicated
afterwards by the rules of Section 4.2 (L7); the adjudication is not
itself evaluated against an independent judgement of the runs. It is
explicit methodological decision-making under an encoded evidence
policy: its consistency is verified, since every verdict is derived and
traced to a rule and a Work Item, but whether the policy yields
functionally correct verdicts is not validated. For the tests without a
functional oracle, an accepted verdict rests on structural evidence and,
in the pipeline, on the execution proof; in the baseline, which has no
execution proof, on structural evidence alone. The pre-execution gate
entered the pipeline after the evaluation runs and was verified by
replay (L11, L12), not by generation under the gate (L14). Within
{[}R{]}, the kinds of verification differ and are not interchangeable:
unit tests on fixtures show that a rule does what it states; the replay
shows what the gate decides on archived plans; the direct query check
shows the absence of undefined answers for the queries asked.

\subsection{An Undecided Verdict}\label{an-undecided-verdict}

One of the 660 runs is decided neither way: repetition 4 of TEST-5 in
the Claude Sonnet 4.5 series at \texttt{freeze-4} (Table 7). Its verdict
is reported as derived, and no rule or priority was added afterwards to
resolve it.

\textbf{Input facts.} The run has a structural failure, a valid
execution proof, a critique, and a functional record stating that no
oracle can drive the program (\texttt{functional\_not\_drivable}). The
program requires a command-line argument; the structural run gives none,
the program stops with a usage message and exit code 2, and the
structural criterion rejects it. The execution proof recognizes the same
usage message as evidence of a live program (WI-METHOD-0099) and is
valid. Among the 660 runs, this is the only one with both a structural
failure and a valid proof.

\textbf{Applicable rules.} Two rules apply: \texttt{structural\_reject}
concludes \texttt{\textbackslash{}neg\ behaves(R)} and
\texttt{proof\_valid} concludes \texttt{behaves(R)}. Of the eight
approved priorities (Listing A.7), seven concern \texttt{behaves}: they
place the three defeaters above the structural acceptance and above the
proof, and the functional pass above the structural rejection. None
relates \texttt{proof\_valid} to \texttt{structural\_reject}. No
functional evidence decides the case, and no rule of the verdict
knowledge base uses \texttt{functional\_not\_drivable}.

\textbf{Reasoning status.} Under the argumentation theory, the two
conflicting rules without a priority defeat each other, and neither
conclusion is derived. The direct check of Section 4.2 confirms this:
the run is an answer of \texttt{verdict(?R,\ ?V)} with the value
\texttt{undecided}, it is an answer of neither \texttt{behaves(?R)} nor
\texttt{\textbackslash{}neg\ behaves(?R)}, and none of these answers is
undefined. Five notions are kept apart:

\begin{itemize}
\tightlist
\item\label{lstart:17}
  \emph{Logical truth:} \texttt{verdict(R,\ undecided)} and
  \texttt{run(R)} are true.
\item
  \emph{Logical falsity:} \texttt{behaves(R)} and
  \texttt{\textbackslash{}neg\ behaves(R)} are both false in the
  well-founded model of the knowledge base under its argumentation
  theory.
\item
  \emph{Undefinedness in the well-founded semantics:} none; no answer
  about this run is undefined.
\item
  \emph{Evidence sufficient for a methodological verdict:} not
  available; two applicable rules conflict, and the approved precedence
  does not order them.
\item
  \emph{Final evaluation status:} \texttt{undecided}, counted as neither
  accepted nor rejected.
\label{lend:17}\end{itemize}

That both \texttt{behaves(R)} and
\texttt{\textbackslash{}neg\ behaves(R)} are false is not a
contradiction. A contradiction would be that both are true. Explicit
negation states a claim of its own, that the program does not behave as
required, and its falsity means that this claim is not established, not
that the program behaves. The two false atoms say that neither claim
follows from the encoded evidence and precedence. Nor is the case an
undefined truth value: the semantics assigns every relevant atom a
definite value, and the verdict is defined, with the value
\texttt{undecided}. Semantic definedness of the answers and completeness
of the methodological adjudication are different properties. The first
holds for the checked queries (Section 4.2); the second does not hold,
and this run shows where.

\textbf{Effect and open obligation.} The verdict is counted as undecided
in Table 7, and the totals of accepted (430) and rejected (229) runs
exclude it. What the case reveals is a gap in the approved precedence:
it does not say which prevails when the structural criterion rejects a
program whose execution proof is valid by usage liveness. Closing the
gap is a methodological decision, to be made, if at all, as a Work Item
with its own evidence, and it would not change the historical verdict
reported here. Why the conflict arose in this run is established by its
facts. Whether it will arise more often as usage liveness is applied to
more programs is a hypothesis that this evaluation does not test.

\subsection{What the Formalization
Revealed}\label{what-the-formalization-revealed}

The findings below came from the formalization, not from reading the
documents: the first three from the reasoner's queries, the last four
from applying to the formalization the same discipline that it applies
to the corpus.

\begin{enumerate}
\def\labelenumi{\arabic{enumi}.}
\tightlist
\item\label{lstart:18}
  \textbf{Products named only in prose.} WI-METHOD-0022 was reported as
  an orphan, although its document describes an evidence bundle. The
  artifact was named only in prose; once declared, the WI left the
  orphan list.
\item
  \textbf{Role misassignment.} The role misassignment described in
  Section 3.5.3 became visible because the role taxonomy is queried, not
  only read.
\item
  \textbf{Recovery taxonomy coverage.} A demonstration knowledge base
  (Appendix A) declares the failure classes that the recovery contract
  of WI-METHOD-0090 must cover and the classes each verification WI
  handles. The reasoner derives that every declared class is covered.
  The result is relative to the declared list of classes. Its value is
  that coverage is checked mechanically whenever a class or a handler
  changes. When the execution proof gained the class
  \texttt{environment\_not\_built} (WI-METHOD-0099), the check reported
  it as a gap until the facts of its handler were entered correctly. The
  limit of a declared list showed when the pre-execution gate of Section
  7.5 took the classes from the code instead: the taxonomy omits the
  fallback class \texttt{unknown}, which the recovery loop handles, and
  names one class differently from the code that raises it. Both were
  corrected in the corpus under WI-METHOD-0103, and the gate now checks
  coverage against the classes the runtime can raise.
\item
  \textbf{A vacuous query.} When the rules were tested, the query for
  chain gaps turned out to refer to a rule that was not loaded in the
  full validation, so it had reported ``no gaps'' for every corpus
  validated before the rules were tested. Defined as stated, the rule
  reported 23 depended-on WIs without a declared product, and their
  products were then declared from their commits. This defect was found
  by reading the rule files when their tests were written. Since
  WI-METHOD-0100 it is a property that the knowledge base checks (M1).
\item
  \textbf{Assigned status facts.} The status facts had been entered for
  the corpus as a whole (``done'', with verification evidence) rather
  than read from each document. Reading them from the documents showed
  13 WIs whose status line had not been updated at closure, and 12 whose
  verify pointer had never been recorded. Each was checked against the
  git history and its tests. Status lines were corrected and pointers
  recorded where the evidence exists, and the one WI without evidence is
  reported as incomplete.
\item
  \textbf{Ancestors counted twice.} \texttt{deep\_chain} counted the
  answers of the transitive closure, and a WI reached by two paths is
  answered twice. Wherever the dependency graph has a diamond, the
  number of ancestors was overstated (WI-METHOD-0098: 30 answers, 28
  distinct WIs), and the rule tests, whose chain was linear, could not
  see it. The same effect had been handled for chain gaps only. All
  aggregates now count distinct values, and the rule tests contain a
  diamond (WI-METHOD-0102).
\item
  \textbf{An exemption without bounds.} The rule tests checked that the
  declared root of the fixture is exempt from
  \texttt{linked\_to\_corpus}, but no instance of the fixture was an
  orphan without a declaration. An exemption covering every WI, a single
  fact, would have switched the invariant off without any test failing.
  The fixture now contains an undeclared orphan that must violate the
  invariant; under the negative control, a blanket exemption, that check
  fails while the check of the declared root still passes
  (WI-METHOD-0105).
\label{lend:18}\end{enumerate}

Findings 4 and 5 were handled under a Work Item (WI-METHOD-0096),
finding 6 under WI-METHOD-0102, finding 7 under WI-METHOD-0105.
Completeness is now a conclusion from recorded evidence rather than a
property of how the facts were entered. Two of the findings, 4 and 7,
were defects of the governance itself that no result of the governance
could have shown: a check that never fires and an exemption that
disables a check both look like a corpus without violations. They are
the reason the rule base is tested, and the meta level checks it.

\subsection{Limits of the Logical
Layer}\label{limits-of-the-logical-layer}

\textbf{The content of the norms is not checked.} The knowledge base
checks the consistency of the corpus in the forms that can be stated as
facts: dependencies, products, action contracts, recovery coverage and
the rules themselves. Requirements stated only in the prose of a Work
Item are outside its reach, and incompatible requirements in two
documents would go unnoticed until evidence from a run exposed them.

\textbf{Results are relative to what is declared.} Coverage of the
recovery taxonomy, consistency of the corpus and the completeness of a
Work Item are established relative to the declared facts (finding 3,
Section 3.5.3). The gate reduced this dependence for error classes by
exporting them from the code; for the other properties it remains.

\textbf{The corpus is static within a run, and the precedence is written
by hand.} A run is governed by the corpus as it stood when the run
started, and the priorities among verdict rules were written by the
author and approved with their Work Items; the reasoner applies them and
neither learns nor revises them. A conflict that the approved precedence
does not order stays undecided (Section 4.5).

\textbf{The reasoner governs plans and archived evidence, not artifacts
during a run.} The gate checks the initial plan of a run, not the frames
pushed at run time by recovery, and not the content of artifacts. The
adjudication judges archived runs after the fact. No generation series
has been run with the gate active, so its effect on generation is not
measured (Section 7.5).

\textbf{Formal properties are those of the checked fragment.} The
two-valuedness established in Section 4.2 holds for the checked queries
in the loaded versions of the knowledge bases, under the stated
assumption about the engine; it is not a property of the whole
well-founded model, nor of other versions of the knowledge bases.

\section{Implementation}\label{implementation}

Section 3 presented the Prometheon methodology as a formal
specification: the interrupt-driven execution model, the typed artifact
chain, and the WI governance system. This section describes how that
specification is realized in a working implementation. Figure 8 provides
an architectural overview of the complete system, framing Prometheon as
a development operating system in which a Kernel --- comprising a
Control Loop, an Artifact System, and a Verification Engine ---
interfaces with external LLM executors through a structured Executor
Interface.

\begin{figure}\label{flt:9}
\centering
\makebox[\linewidth][c]{\includegraphics{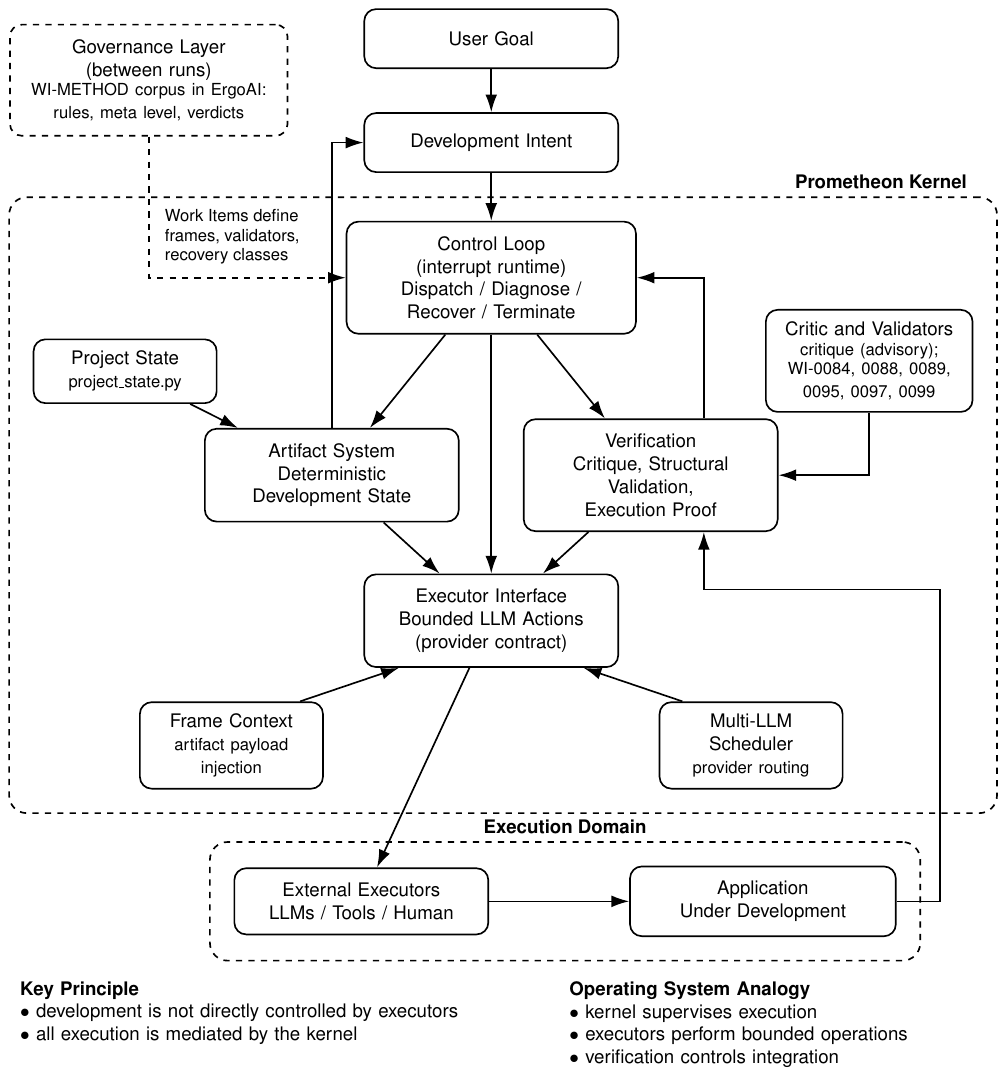}}
\caption{Figure 8: Prometheon as a development operating system: the
kernel mediates all execution by external executors; verification
combines the advisory critic with the deterministic validators; the
governance layer (WI corpus in ErgoAI) defines the frames, validators
and recovery classes between runs.}
\end{figure}

\subsection{System Architecture}\label{system-architecture}

Prometheon is implemented as a Python package (contextpackager) with the
following primary components:

\begin{itemize}
\item\label{lstart:19}
  prometheon/cli.py: top-level CLI entry point, orchestrates
  deliberation and interrupt runtime phases.
\item
  prometheon/interrupt\_stack.py: InterruptStack and InterruptFrame data
  structures.
\item
  prometheon/interrupt\_dispatch.py: dispatch\_cycle function
  implementing the frame execution and artifact validation loop.
\item
  prometheon/llm\_actions.py: LLMAction, PromptSpecification, and
  ActionResult --- the bounded action contract.
\item
  prometheon/work\_executor.py: application materialization from
  code\_fragment artifacts.
\label{lend:19}\end{itemize}

\subsection{LLM Providers}\label{llm-providers}

The evaluation uses two production providers. Both implement the command
provider contract of Section 3.3, and every model receives the same
prompts.

\subsubsection{OpenAI Provider}\label{openai-provider}

The OpenAI provider (prometheon\_openai\_provider.py) implements the
command provider contract using only Python standard library HTTP
(urllib). It handles two request families: bootstrap provider requests
(builder/critic roles in the deliberation phase) and runtime LLM action
requests (interrupt runtime frames).

Every runtime frame receives the same system instruction, which ends:

\begin{quote}
When generating code, generate minimal but functional code that can
actually run. Prefer Python 3.11, the standard library, sqlite3, and a
local single-user design on Windows unless the task explicitly requires
something else.
\end{quote}

Each artifact kind has its own output specification: the JSON shape of
the artifact, followed by instructions. For code\_fragment, the shape
lists the files (path and content), the entry point, the run command and
notes, and the instructions read:

\begin{quote}
Generate actual working source code, not summaries.

Prefer Python 3.11 with standard library and sqlite3 for a local
single-user app on Windows.

Avoid placeholders, TODOs, fake adapters, and non-existent files.

No markdown. No prose outside JSON.
\end{quote}

The code-generation frame receives these instructions and the module
design, not the statement (Section 3.2). The provider normalizes each
artifact to its schema version, kind and the fields of that kind before
returning it, and the runtime checks the kind against the frame's
expected output kind (Listing 6b).

\subsubsection{Anthropic Provider}\label{anthropic-provider}

The Anthropic provider serves Claude Haiku 4.5 and Claude Sonnet 4.5. It
is the provider that the pipeline generated for itself in the bootstrap
re-validation, with eight recorded corrections (Section 5.6). It imports
the message construction and the artifact normalization of the OpenAI
provider and adds only the transport. All models therefore receive the
same system instruction and the same output specifications (Section
5.2.1), which the model comparison of Section 6 requires.

\subsection{Test Runner}\label{test-runner}

The test runner (prometheon\_test\_runner.py) executes each test in the
suite by invoking the Prometheon pipeline, validating the generated
artifact structure, and executing the generated application. Key
implementation decisions include:

\begin{itemize}
\item\label{lstart:20}
  Persistence validation via static code analysis: the runner checks for
  \texttt{sqlite3.connect}, \texttt{open()}, \texttt{json.dump} and
  related patterns in generated .py files rather than checking for
  pre-existing data files.
\item
  Interactive application handling: applications that launch
  successfully but time out (awaiting user input) are treated as
  structural passes with a timeout\_treated\_as\_pass annotation.
\item
  PYTHONPATH extension: both the application root and its src/
  subdirectory are added to PYTHONPATH before execution, enabling
  consistent import resolution regardless of the generated project
  structure.
\item
  Entry point detection: a seven-level strategy searches for main.py,
  cli.py, and app.py in both the root and src/ directories, falling back
  to module notation (-m src.main) for subdirectory packages.
\label{lend:20}\end{itemize}

\subsection{Execution Proof and Anti-Fake
Verification}\label{execution-proof-and-anti-fake-verification}

Generated files can look structurally valid and still not run, contain
placeholder logic, or produce output that satisfies a syntactic check
without doing what the statement asks. Prometheon guards against this
with four mechanisms: an execution proof for every generated application
(5.4.1), a static check of persistence code in the test runner (5.4.2),
the kind contract on every artifact of the chain (5.4.3), and SHA-256
digests in the verify pointers of the Work Items (5.4.4). None of them
judges whether a program does what its statement asks. That is measured
separately, by the functional checks of Section 6, and Section 6.5
compares the two.

\subsubsection{Execution Proof Layer}\label{execution-proof-layer}

WI-METHOD-0084 introduced the execution proof as a step after
materialization. Once the code fragments are written to disk, the
pipeline runs the application's declared entry point once, captures
standard output, standard error and the exit code, and persists the
result as \texttt{execution\_proof.json}. A failed proof is diagnosed
(WI-METHOD-0085) and, within a fixed budget, recovered by regenerating
the code (WI-METHOD-0086, 0090, 0094). The first version of the
validator checked only \texttt{exit\_code\ ==\ 0}.

The repeated runs of the extended evaluation showed that this rule
judged the way the proof invoked the program as much as the program
itself. Three Work Items changed it. Each was implemented with tests, a
negative control and a full regression, and frozen before the runs that
measure it (Section 6.1.1).

\begin{itemize}
\tightlist
\item\label{lstart:21}
  \textbf{Calibration (WI-METHOD-0095).} The proof had run the entry
  file from the repository root, without the application on
  \texttt{PYTHONPATH} and with whatever interpreter \texttt{python}
  resolved to. Programs that import their own package failed with
  \texttt{ModuleNotFoundError}; this explains the nine
  \texttt{import\_error} diagnoses archived before this calibration. A
  server or an interactive program still running at the timeout was
  recorded as a failure. The proof now runs in the application root,
  with the application root and \texttt{src/} on \texttt{PYTHONPATH},
  with the pipeline's interpreter and with an open standard input that
  receives no data. Its validator (v2) accepts a run that exits with
  code 0 or is still alive at the timeout of 20 seconds; the second case
  is recorded as \texttt{liveness:\ true}.
\item
  \textbf{Invocability (WI-METHOD-0097).} A program whose entry module
  defines the declared entry function and never calls it does nothing
  and exits with code 0. Validator v2 and the suite's test runner both
  accept it. A static check of the entry module's syntax tree now runs
  before the proof: the declared function must be called in an
  \texttt{if\ \_\_name\_\_\ ==\ "\_\_main\_\_":} block or by a top-level
  statement. A violation is recovered under the class
  \texttt{entrypoint\_not\_invocable}. Section 6.6 reports its effect,
  and WI-METHOD-0101 corrected how the check parses entry points
  (Section 6.1.1).
\item
  \textbf{Environment (WI-METHOD-0099).} Prometheon delivers source code
  to be built later, with its third-party dependencies declared in
  \texttt{requirements.txt}. It does not install them. When the proof
  fails only because a declared, non-standard-library module is missing,
  the proof is recorded as \emph{deferred}: the run continues, and the
  missing distributions and the install command are recorded. A program
  that stops with an argparse usage message because the proof passes no
  arguments is recorded as alive (\texttt{liveness\_kind:\ "usage"}). A
  missing module that the program does not declare, and an import error
  from an installed library, remain defects and are recovered as before.
\label{lend:21}\end{itemize}

The following proof was recorded for TEST-12 with Claude Haiku 4.5
(series freeze-4, repetition 5). The program declares Flask, which the
proof environment does not provide (standard error shortened):

\medskip
\begin{Verbatim}[breaklines,breakanywhere,fontsize=\small]
{
  "artifact_kind": "execution_proof",
  "schema_version": 1,
  "request_id": "416d5f7775f1",
  "valid": false,
  "exit_code": 1,
  "stderr": "... from flask import Flask, request, jsonify\nModuleNotFoundError: No module named 'flask'\n",
  "validator": "exit_code == 0, alive at timeout, or argparse usage refusal (liveness); deferred when a declared third-party dependency is not installed",
  "timeout": false,
  "liveness": false,
  "liveness_kind": null,
  "deferred": true,
  "environment": {
    "status": "not_built",
    "missing_declared": [{"module": "flask", "distribution": "flask"}],
    "install": "pip install -r requirements.txt"
  },
  "cwd": "generated_apps/416d5f7775f1"
}
\end{Verbatim}

The rule remains explicit and deterministic: a fixed procedure over the
exit code, the timeout, standard error, the application tree and
\texttt{requirements.txt}. It interprets no program output. What it
establishes is limited. A valid proof shows that the program starts from
its declared entry point and either ends without error or keeps running.
It does not show that the program does what its statement asks. A
program waiting for input and a program in an endless loop are both
alive at the timeout. A program that prints a wrong answer and exits
with code 0 passes. A program whose environment has not been built
cannot be judged at all. Against the functional checks, the pipeline
detected at most just over half of the functional defects of a series
(10 of 18), and none of 14 for Claude Haiku 4.5 at freeze-4, with up to
5 false alarms in a series (Section 6.5, Table 8). Most of the defects
it misses are behavioural. Running the proof in an environment built
from the declared requirements would let it judge the deferred cases;
the pipeline does not yet do so (Section 7.4).

\subsubsection{Static Analysis
Verification}\label{static-analysis-verification}

For tests that require persistence
(\texttt{requires\_persistence:\ true}), the suite's test runner checks
the generated Python sources for persistence code
(\texttt{sqlite3.connect}, \texttt{open()}, \texttt{json.dump},
\texttt{json.load}, \texttt{shelve}, \texttt{pickle},
\texttt{csv.writer}, \texttt{csv.reader}) instead of looking for a data
file. An interactive application creates its data file on first use, so
a file-based check would reject a correct program that has not yet been
run. The pattern check establishes only that persistence code is
present, not that data survive. The functional check of TEST-3 in
Section 6 tests the latter: a note added in one run must be listed by a
second, separate run.

\subsubsection{Artifact Chain Integrity}\label{artifact-chain-integrity}

Every intermediate artifact (\texttt{analysis\_summary},
\texttt{synthesis\_model}, \texttt{module\_design}, \texttt{critique},
\texttt{code\_fragment}) is persisted with its kind and schema version
under
\texttt{\_artifacts/prometheon/\textless{}request\_id\textgreater{}/runtime/},
together with the request that produced it and the token usage. A
generated application therefore has a provenance chain that can be
audited after the run: the code fragment was generated from a specific
module design, which was produced from a specific synthesis model,
derived from a specific work plan; the analysis of the same work plan is
the reference against which the critic reviewed the design.

The chain is enforced by the dispatch cycle. Listing 6a shows one cycle
of \texttt{interrupt\_dispatch.py}, Listing 6b the kind check in
\texttt{llm\_actions.py}.

\medskip
\begin{Verbatim}[breaklines,breakanywhere,fontsize=\small]
def dispatch_cycle(
    *,
    stack: InterruptStack,
    cycle_index: int,
    provider_name: Optional[str] = None,
    provider_invoke: Optional[Callable[[Dict[str, Any]], Mapping[str, Any]]] = None,
    action_factory: Optional[Callable[[InterruptFrame], Optional[LLMAction]]] = None,
) -> DispatchCycleResult:
    """
    Execute one deterministic interrupt dispatch cycle.

    Rules:
    - only the top frame is considered
    - at most one LLM action may be executed
    - terminal frames are popped after the cycle is recorded logically
    - no dynamic frame creation is performed here
    """
    # ...
    frame = stack.peek()
    frame_state_before = frame.execution_state.value
    selected_frame_id = frame.frame_id
    selected_action_id: Optional[str] = None
    error_message: Optional[str] = None
    status = DispatchStatus.NO_ACTION

    try:
        if frame.execution_state is FrameState.PENDING:
            stack.transition_frame(frame.frame_id, FrameState.ACTIVE)

        # ...
        action = action_factory(frame)
        if action is None:
        # ...
        selected_action_id = action.action_id
        request_artifact_name = _artifact_name("llm_action_request", cycle_index)
        result_artifact_name = _artifact_name("llm_action_result", cycle_index)

        result: ActionResult = action.execute_with_provider(
            provider_name=provider_name,
            provider_invoke=provider_invoke,
        )

        stack.transition_frame(frame.frame_id, FrameState.COMPLETED)
        frame_state_after = FrameState.COMPLETED.value
        status = DispatchStatus.FRAME_COMPLETED
    # ...
    except (
        LLMActionError,
        ProviderResponseError,
        FrameStateTransitionError,
        StackOperationError,
        DispatchConfigurationError,
    ) as exc:
        error_message = str(exc)

        # Best-effort deterministic failure transition.
        current_frame = stack.get_frame(selected_frame_id)
        if current_frame.execution_state is FrameState.PENDING:
            current_frame.transition_to(FrameState.ACTIVE)
        if current_frame.execution_state is FrameState.ACTIVE:
            current_frame.transition_to(FrameState.FAILED)

        frame_state_after = FrameState.FAILED.value
        status = DispatchStatus.FRAME_FAILED
    # ...
    # Terminal frames are popped after terminal state has been recorded logically.
    current_top = stack.peek()
    if current_top.frame_id != selected_frame_id:
        raise DispatchExecutionError(
            "Top-of-stack changed unexpectedly during dispatch cycle."
        )

    if current_top.execution_state.is_terminal:
        stack.pop()
\end{Verbatim}

\emph{Listing 6a. One dispatch cycle (\texttt{interrupt\_dispatch.py},
verbatim excerpt).}

\medskip

\medskip
\begin{Verbatim}[breaklines,breakanywhere,fontsize=\small]
        # OPTIONAL STRICT CHECK
        expected_kind = self.expected_output_kind
        actual_kind = parsed.get("kind")

        if expected_kind and actual_kind != expected_kind:
            raise ProviderResponseError(
                f"Artifact kind mismatch: expected '{expected_kind}', got '{actual_kind}'."
            )
\end{Verbatim}

\emph{Listing 6b. The artifact kind check applied to every provider
response (\texttt{llm\_actions.py}, verbatim excerpt).}

\medskip

One dispatch cycle considers only the frame on top of the interrupt
stack and executes at most one LLM action. The frame moves from
\texttt{PENDING} to \texttt{ACTIVE} and ends \texttt{COMPLETED} or
\texttt{FAILED}; a terminal frame is popped. Every cycle is persisted as
\texttt{dispatch\_cycle\_NNNN.json} together with the stack after the
cycle (\texttt{interrupt\_stack\_NNNN.json}) and, when an action ran,
its request and result. Each provider response must be a JSON artifact
of the expected kind (Listing 6b). A response of another kind, or no
valid JSON, fails the frame with a typed error, and nothing malformed is
passed downstream. The cycle does not branch on what the model wrote.
Control decisions outside the cycle are taken by deterministic
validators on persisted artifacts: the module-design and generation
structure checks (WI-METHOD-0088, 0089), the entry-point check
(WI-METHOD-0097) and the execution proof (WI-METHOD-0084, 0095, 0099).
When one of them fails, the runtime pushes a recovery frame onto the
same stack, within a fixed budget (WI-METHOD-0086, 0090, 0094). A run
therefore ends in one of three ways. It completes, possibly with an
execution proof deferred because a declared dependency is not installed.
It ends with a failed frame. Or it ends with exhausted recovery and exit
code 3 (Figure 4).

The kind contract is structural. It guarantees that every frame receives
artifacts of the kinds it declares, not that their content is right.
Content is judged by the validators listed above and, outside the run,
by the functional checks.

\subsubsection{SHA-256 Manifest
Discipline}\label{sha-256-manifest-discipline}

A Work Item is closed with a verify pointer that records the
implementation commit, the command or tests that establish the result
and, where a log is cited, the SHA-256 digest of that log. The digest
binds the pointer to the content of the log as committed. Later
alteration of either becomes detectable; this does not prevent a wrong
log from being recorded in the first place. The extraction of status and
verify-pointer facts from each document (WI-METHOD-0096, Section 3.5.3)
makes the presence of this evidence a checked property of the corpus
rather than an assertion: the validation reports a Work Item without it
as incomplete.

A digest can be checked only by someone who holds the bytes it was
computed from. Some archived artifacts cannot be released: proprietary
prompt templates, provider code, and the parts of run records that
contain such material. For such an artifact the original and its
manifest are kept unchanged, and the publication record receives a
derivative: a documented transformation, for example a redaction of a
named type and scope, with its own SHA-256 digest. A derivative is never
presented as byte-identical to its original. The original itself is
represented by a keyed commitment, an HMAC-SHA256 tag {[}11{]}, {[}23{]}
under a single key held by the author, computed over the raw bytes of
the whole artifact or of an exactly specified byte range, with a domain
label that keeps kinds of artifact apart. A keyed tag is used instead of
a plain digest because a plain digest of a short or predictable
confidential file can be tested against guesses. Equal tags within one
domain and key version show that two records refer to identical bytes,
on the cryptographic assumption that HMAC-SHA256 resists forgery and
collisions, not as a proof; whoever holds the key and the original can
recompute every tag. A tag does not let anyone without both check the
content: it commits the record to specific originals, but it is not
public evidence of what they contain, and it shows neither when an
artifact was created nor that it was used in an experiment.

\subsection{Development Process}\label{development-process}

Prometheon was conceived and designed by the author. It originated in
the author's earlier work on another application with an LLM assistant,
where a constraint agreed in one exchange did not reliably hold in the
next, and the same corrections had to be made again. This is a familiar
limitation of conversational generation without an explicit, persistent
contract. The author proposed a methodology that makes such agreements
binding, and Prometheon grew from that proposal, developed largely in
conversations with ChatGPT. Its design is the author's: the anti-vibe
development model, the interrupt-driven runtime with typed frames, the
artifact chain and its contracts, the determinism contract, the
development of the methodology through Work Items, and the choice of
ErgoAI as the platform on which the Work Items are formalized and
governed, with a place and a role for each of its foundations: F-logic
frames and signatures for the corpus of Work Items, their dependencies,
products and action contracts (Section 3.5.3); HiLog for the invariants
and families of predicates treated as data, and for the meta level that
checks the rule base itself; defeasible reasoning for the precedence
among conflicting verdicts and, in design, for the evolution of the
corpus (Sections 6.4 and 7.6); and reification for the tests of the
rules, stated as goals that the knowledge base runs in both directions
(Appendix A). The author wrote the Work Items, defining the objective,
constraints and acceptance criteria of each, and approved its closure
(Section 3.5). LLMs implemented within that frame.

\textbf{First evaluation.} The implementation was produced in structured
sessions with LLMs:

\begin{itemize}
\tightlist
\item\label{lstart:22}
  98 conversations with ChatGPT (o3 and GPT-4.1 for development;
  GPT-4.1-mini for evaluation);
\item
  six conversations with Claude Sonnet 4.6, for the critic-in-the-loop
  mechanism and the first ErgoAI experiments. This is the model of the
  development conversations only; the evaluation uses Claude Sonnet 4.5
  as a builder (Section 6).
\label{lend:22}\end{itemize}

IDE-integrated generation (Cursor) and specification scaffolding (GitHub
Spec Kit) were not used. The question was whether the methodology can
govern LLM collaboration well enough to build a system of this size.
Each session followed the contract that the methodology formalizes:
explicit intent, bounded generation and verifiable output.

\textbf{Extended evaluation.} The author set the scope of the extended
evaluation and took its methodological decisions, among them:

\begin{itemize}
\tightlist
\item\label{lstart:23}
  to make defeasible reasoning part of the governance layer, as the
  precedence among conflicting verdicts (WI-METHOD-0098), and to use
  HiLog for what only a higher-order language expresses
  (WI-METHOD-0100);
\item
  the principle that Prometheon delivers modular source code with
  installation instructions and help, never executables, so that a
  program without an interface the oracle can drive is not counted as a
  defect (Section 6.1.1), and an undeclared library is a defect of the
  delivery (WI-METHOD-0104);
\item
  that every contribution to the methodology is stated as a Work Item,
  while every correction of the evaluation instrument is recorded with a
  re-check of all runs (Section 7.4.2);
\item
  to tighten an oracle where the manual validation showed it too
  lenient, and to correct the drivers by general rules, never by rules
  for the sampled programs (Section 7.4.2);
\item
  to implement a first form of runtime governance, the pre-execution
  gate (WI-METHOD-0103, Section 7.5);
\item
  to report the methodology at two stages, with its evolution, and not
  only its final state (Section 1).
\label{lend:23}\end{itemize}

The implementation was carried out by Claude (Anthropic) in an agentic
coding environment, under these Work Items and recorded protocols:

\begin{itemize}
\tightlist
\item\label{lstart:24}
  the code and tests of the thirteen Work Items of the extended
  evaluation, WI-METHOD-0093 to WI-METHOD-0105, including the ErgoAI
  knowledge bases of Sections 3.5.3 and 4 and Appendix A;
\item
  the verification harness of the bootstrap re-validation, under a
  protocol the author approved before execution (Section 5.6);
\item
  the evaluation tooling of Section 6 (runner, baseline, functional and
  security checks, critic evaluation);
\item
  the rating of the manual validation sample (Section 7.4.2);
\item
  the vector redrawing of the figures and the new figures of Sections 4
  and 6;
\item
  drafts of new and rewritten text, which the author reviewed and
  approved.
\label{lend:24}\end{itemize}

\textbf{The same discipline.} Every change to the pipeline was made
under a Work Item or a recorded protocol, committed separately, and
verified by tests before closure. Every correction of the evaluation
tools is recorded together with a re-check of all affected runs (Section
7.4.2). The development of Prometheon is thus itself an instance of what
it claims: LLM generation made traceable and governable by Work Items,
tests and approval.

\subsection{Bootstrap Validation}\label{bootstrap-validation}

The generality of the methodology was tested by directing the pipeline
at its own infrastructure: Prometheon was asked to generate
\texttt{prometheon\_anthropic\_provider.py}, the command provider
through which the Anthropic models are used as builders. This subsection
first reports the original exploratory runs (BS-1 to BS-3) and how much
of their output the Anthropic provider originally in use retains, and
then a controlled re-validation (BS-4) under a protocol fixed before
execution.

\subsubsection{Exploratory Runs BS-1 to
BS-3}\label{exploratory-runs-bs-1-to-bs-3}

All three runs used GPT-4.1-mini as builder and critic. BS-1 used a
high-level statement without explicit API contract details. It completed
all frames with critique severity \texttt{ok}, but the generated
provider called the deprecated \texttt{/v1/complete} endpoint, used the
legacy prompt format and read the response from the \texttt{completion}
field. BS-2 added eleven explicit acceptance criteria. They propagated
into \texttt{analysis\_summary.json}, but \texttt{module\_design.json}
again asserted compliance only abstractly, the critic again returned
\texttt{ok}, and the same defect reappeared in the code. BS-3
additionally required the module design notes to enumerate all eleven
concrete values. The design did so and the critique was now correctly
\texttt{ok}, yet the generated code still used the deprecated endpoint.

The Anthropic provider originally used with these models is not the BS-3
output with a few targeted corrections, as the account of these runs at
the first evaluation stated. An audit of the repository shows that, of
the 162 lines generated in BS-3, 13 remain unchanged in that 361-line
provider, about 4\% of the file. The provider was developed
substantially beyond the BS-3 output. BS-1 to BS-3 remain informative as
an exploration of how acceptance criteria propagate through the artifact
chain. They do not, however, measure how much of a working provider the
pipeline can produce. BS-4 was designed to measure this.

\subsubsection{Controlled Re-Validation
BS-4}\label{controlled-re-validation-bs-4}

\textbf{Protocol.} The protocol was committed to the repository before
the first execution, together with the statement, the verification
harness and the run procedure. It fixes the following:

\begin{itemize}
\tightlist
\item\label{lstart:25}
  the statement;
\item
  the pipeline state (standard \texttt{prometheon\ run}, builder and
  critic GPT-4.1-mini, as in BS-1 to BS-3);
\item
  three independent executions of the identical statement;
\item
  a selection rule (the generated file with most verification checks
  passed in raw form);
\item
  the correction rules: a correction is permitted only to make a failing
  check pass, each correction is one minimal change in its own commit,
  and refactoring is excluded;
\item
  the metrics.
\label{lend:25}\end{itemize}

\textbf{Design of the target.} The statement asks for a \emph{transport
adapter}. The provider must import the prompt construction and artifact
normalization of the OpenAI provider used for GPT-4.1-mini (Section
5.2.1), and implement only the Anthropic Messages API transport. All
model tiers then receive byte-identical prompts by construction. This is
a precondition for the model comparison of Section 6, and check VT-8
tests it directly. The statement specifies interfaces and API contract
values, as BS-3 did, but contains no prompt text and no code.

\textbf{Verification harness.} Checks VT-1 to VT-10 cover:

\begin{itemize}
\tightlist
\item\label{lstart:26}
  both bootstrap roles;
\item
  the five runtime artifact kinds;
\item
  prompt equivalence;
\item
  transport conformance;
\item
  five failure paths.
\label{lend:26}\end{itemize}

They run offline with the HTTP layer replaced by a recorder. Their
inputs are seven provider requests captured from the current pipeline,
and their expected outputs are derived from the OpenAI provider, not
written by hand. Two live checks, VT-L1, complete the harness: they send
one bootstrap request and one runtime request to the real API, so that
the harness has 29 checks. A further live test, VT-L2, runs a complete
pipeline with the provider as builder; it is reported separately and is
not one of the 29. Before any BS-4 execution the harness was validated
on a hand-written reference adapter, which passed 29/29 through two
different HTTP client paths. The original provider passed 4/27 and the
BS-3 output 0/27.

\textbf{Coverage of the criteria.} The statement fixes eleven acceptance
criteria, numbered (1) to (11). The offline checks exercise ten of them.
Criterion (5), which requires the request timeout to be read from the
environment, is exercised by none: no check sets or varies the timeout,
and the live checks ran with its default value. Criterion (5) is
therefore part of the statement but not of the verified result, and
checking its effect remains open. The results below concern the criteria
that the checks exercise.

\textbf{Executions and defects found.} Table 2 summarizes the
executions.

\begin{table}[htbp]\label{flt:10}
\noindent Table 2: The six BS-4 executions of the identical statement.
\par\smallskip
\small
\begin{tabular}{@{}
  >{\raggedright\arraybackslash}p{(\linewidth - 8\tabcolsep) * \real{0.2000}}
  >{\raggedright\arraybackslash}p{(\linewidth - 8\tabcolsep) * \real{0.2000}}
  >{\raggedright\arraybackslash}p{(\linewidth - 8\tabcolsep) * \real{0.2000}}
  >{\raggedright\arraybackslash}p{(\linewidth - 8\tabcolsep) * \real{0.2000}}
  >{\raggedright\arraybackslash}p{(\linewidth - 8\tabcolsep) * \real{0.2000}}@{}}
\toprule\noalign{}
\begin{minipage}[b]{\linewidth}\raggedright
Run
\end{minipage} & \begin{minipage}[b]{\linewidth}\raggedright
Pipeline state
\end{minipage} & \begin{minipage}[b]{\linewidth}\raggedright
Outcome
\end{minipage} & \begin{minipage}[b]{\linewidth}\raggedright
Generated file G
\end{minipage} & \begin{minipage}[b]{\linewidth}\raggedright
Raw verification
\end{minipage} \\
\midrule\noalign{}
BS-4a--c & before WI-METHOD-0093 & stopped by module design validation
(3/3) & none & -- \\
BS-4d & + WI-METHOD-0093 & completed; five modules instead of one file &
not in contract form & -- \\
BS-4e & + WI-METHOD-0094 & completed; one file, executes & 162 lines &
5/27 \\
BS-4f & + WI-METHOD-0094 & completed; five modules & not in contract
form & -- \\
\bottomrule\noalign{}
\end{tabular}
\end{table}

BS-4a to BS-4c stopped deterministically before code generation. The
module design validation (WI-METHOD-0089) counted the persistence
attribute ``stateless, no persistent storage'' as a concern requiring
its own module, and so required two modules for a single-file tool. The
defect was corrected under WI-METHOD-0093.

BS-4d then exposed a second defect. Its execution proof was invalid and
a recovery frame was pushed, yet the run ended with exit code 0.
Analysis showed that recovery frames were pushed after the dispatch loop
had ended and were never executed. In the archive, all 19 runs
containing a failure diagnosis show an incremented retry counter and no
dispatch cycle after the diagnosis. The defect was corrected under
WI-METHOD-0094, with tests that pass on the corrected code and fail on
the previous code. Neither defect is specific to the bootstrap task.
Both were found because the task was the pipeline's own infrastructure.

Under the selection rule, BS-4e was taken as G. The deviations from the
protocol (corrections of the pipeline between executions) are recorded
in two addenda to the protocol. All six executions are archived with
their complete artifact chains.

\textbf{Corrections and result.} Raw G passed 5 of 27 offline checks.
Eight corrections, each a separate commit tied to the checks it
targeted, brought the file to 27/27 offline checks, and to 29/29 with
the two VT-L1 checks, which were run on F only (Table 3). A targeted
check did not always pass after the correction aimed at it. C1 targeted
the five runtime-kind checks (VT-3 to VT-7), the prompt-equivalence
checks (VT-8) and one failure path, and only the failure path passed
after it. C6 left the number of passing checks unchanged (20 of 27); the
checks it targeted passed only after C7 and C8. An unchanged count does
not mean that a correction had no effect, and a check that first passes
after a correction may also depend on earlier ones: Table 3 gives the
state after each correction, not the effect of each correction alone.
Summed over the eight corrections, 33 lines were added and 32 removed,
so that F has 162 + 33 − 32 = 163 lines. Of the 163 lines of the
corrected file F, 128 (79\%) originate unchanged from G. This figure
refers to a narrower target than the original provider (Section 5.6.1)
and is not directly comparable with its 4\%. In VT-L2, F served as the
builder of a complete pipeline run with Claude Haiku 4.5, and the
generated application passed.

\textbf{What BS-4 shows.} Three observations hold beyond the bootstrap
task.

\begin{enumerate}
\def\labelenumi{\arabic{enumi}.}
\tightlist
\item\label{lstart:27}
  The artifact chain carried the acceptance criteria into the analysis
  but not into the code. In every execution that reached a module
  design, its notes asserted compliance without listing the eleven
  required values, and the critic returned \texttt{ok}. In BS-4e the
  generated code read the legacy \texttt{completion} field (C6) despite
  criterion (6), which names the correct field explicitly. This is the
  defect already seen in BS-1 to BS-3, now reproduced under a controlled
  protocol. Natural-language designs can assert compliance without
  demonstrating it, and an LLM critic reading them does not detect the
  gap. This is the case for content constraints checked mechanically
  against the module design, which Section 7.5 leaves as future work.
\item
  The correction effort can be stated, not just described. One generated
  file needed eight minimal, categorized changes.
\item
  The methodology's own discipline located defects in the methodology.
  The bootstrap task exposed two defects of the pipeline
  (WI-METHOD-0093, WI-METHOD-0094). Each was corrected under a Work Item
  with tests and a verify pointer. The corrected provider F is the
  provider used for every Anthropic run reported in Section 6.
\label{lend:27}\end{enumerate}

\textbf{Provenance.} The header of F records:

\begin{itemize}
\tightlist
\item\label{lstart:28}
  the request identifier of BS-4e;
\item
  the SHA-256 digests of G and F;
\item
  the number of corrections by category;
\item
  the range of correction commits.
\label{lend:28}\end{itemize}

\begin{table}[htbp]\label{flt:11}
\noindent Table 3: The eight corrections of the generated file G, with the number
of offline checks passing after each (cumulative).
\par\smallskip
\small
\begin{tabular}{@{}
  >{\raggedright\arraybackslash}p{(\linewidth - 8\tabcolsep) * \real{0.2000}}
  >{\raggedright\arraybackslash}p{(\linewidth - 8\tabcolsep) * \real{0.2000}}
  >{\raggedright\arraybackslash}p{(\linewidth - 8\tabcolsep) * \real{0.2000}}
  >{\raggedright\arraybackslash}p{(\linewidth - 8\tabcolsep) * \real{0.2000}}
  >{\raggedright\arraybackslash}p{(\linewidth - 8\tabcolsep) * \real{0.2000}}@{}}
\toprule\noalign{}
\begin{minipage}[b]{\linewidth}\raggedright
Id
\end{minipage} & \begin{minipage}[b]{\linewidth}\raggedright
Category
\end{minipage} & \begin{minipage}[b]{\linewidth}\raggedright
Acceptance criterion
\end{minipage} & \begin{minipage}[b]{\linewidth}\raggedright
Change
\end{minipage} & \begin{minipage}[b]{\linewidth}\raggedright
Checks after
\end{minipage} \\
\midrule\noalign{}
C1 & structure & (1) import of the shared prompt layer & +11/−6 &
6/27 \\
C2 & robustness & (10) failure response format & +1/−1 & 10/27 \\
C3 & contract & (1), (8), (9) request detection, message construction &
+11/−14 & 12/27 \\
C4 & transport & (4) model and token limit from the environment & +2/−2
& 13/27 \\
C5 & transport & (4) system prompt key & +1/−1 & 20/27 \\
C6 & transport & (6) response text from content blocks & +3/−2 &
20/27 \\
C7 & contract & (8) bootstrap role in metadata & +1/−1 & 22/27 \\
C8 & contract & (9) runtime parsing, normalization, usage & +3/−5 &
27/27 \\
\bottomrule\noalign{}
\end{tabular}
\par\smallskip
\noindent Each correction is a separate commit, listed with the acceptance
criterion it restores and the number of offline checks passing after it.
The eight commits were made within ten seconds of one another, after the
commit of G; their times say nothing about when a correction was written
or how long it took. Each stage is tied to its verification record by
the digest of the file at that stage.
\end{table}

The protocol, the harness, the correction record and the complete
artifact chains of all six executions are archived with the evaluation
material. G, F, the intermediate stages and the correction diffs are
provider code of the proprietary implementation and are not released. A
derived record of BS-4 gives, for each of the 27 offline checks, the
property it checks, the criteria it exercises and its result at every
stage; for each correction, its category, criterion, line counts and
commit; and for each stage, a keyed commitment to the file (Section
5.4.4). It lets a reader check the arithmetic of Table 3 and of the step
from 5/27 to 27/27, and that the per-check results agree with the stated
corrections. It does not allow the provider code to be evaluated
independently or the correction process to be reproduced.

\section{Evaluation}\label{evaluation}

\subsection{What the Evaluation
Measures}\label{what-the-evaluation-measures}

The thesis of this paper (Section 1.2) is that LLM-driven generation can
be made traceable and governable: every step leaves a typed artifact,
deterministic checks decide what is accepted, defects are detected and
recovered within a fixed budget, and the methodology improves through
Work Items that are themselves checked. The evaluation is organized
around that thesis. It does not set out to show that the pipeline
produces better programs than a single call to the same model, and the
results below show that, on the tests of this suite, it does not. The
questions are:

\begin{itemize}
\tightlist
\item\label{lstart:29}
  \textbf{Q1 Repeatability.} Does the pipeline produce the same
  structure of artifacts across repeated runs, and how much do its
  verdicts vary?
\item
  \textbf{Q2 Structural against functional verdicts.} How often does a
  run accepted by the structural criteria of the suite also show the
  behaviour that the statement defines?
\item
  \textbf{Q3 Governance of conflicting evidence.} When structural
  criteria, execution proof, functional checks and the critic disagree,
  which conclusion holds, and on what authority?
\item
  \textbf{Q4 Detection and recovery.} How often does the pipeline itself
  report a defect that the functional check confirms?
\item
  \textbf{Q5 Improvement through Work Items.} What did the Work Items
  added during the extended evaluation change, measured on their own
  targets?
\item
  \textbf{Q6 Cost of the structure.} What does the pipeline cost against
  a single-shot baseline with the same model, harness and criteria?
\item
  \textbf{Q7 Prompt or model.} Was the TEST-4 difference between models
  caused by the model or by the prompt?
\item
  \textbf{Q8 Critic.} What does the runtime critic detect, and what does
  it miss?
\label{lend:29}\end{itemize}

\subsubsection{Test Suite, Configurations and
Protocol}\label{test-suite-configurations-and-protocol}

\textbf{Suite.} Table 4 lists the thirteen tests. Level,
\texttt{files\_min} and the kind of structural criterion are those of
the suite definition; the title is a short description of the statement,
and the functional oracle is the check of the extended evaluation.

\textbf{Configurations and frozen pipelines.} The builder is
GPT-4.1-mini, Claude Haiku 4.5 or Claude Sonnet 4.5; the critic is
GPT-4.1-mini in every configuration. The Anthropic models run through
the provider of Section 5.6; the prompts are byte-identical across tiers
(VT-8). Each model is identified by the name the requests gave
(\texttt{gpt-4.1-mini}, \texttt{claude-haiku-4-5},
\texttt{claude-sonnet-4-5}); the dated model version the provider served
was not recorded (Section 7.4). Each test runs five times per series
with the official statement of each test, 65 runs per series. Every
series runs on a pipeline frozen under a git tag:

\begin{itemize}
\tightlist
\item\label{lstart:30}
  \texttt{freeze-2}: all three models;
\item
  \texttt{freeze-3}: adds WI-METHOD-0097 (entry-point invocation check);
  GPT-4.1-mini;
\item
  \texttt{freeze-4}: adds WI-METHOD-0099 (environment-aware execution
  proof); all three models.
\label{lend:30}\end{itemize}

The Claude Sonnet 4.5 series on \texttt{freeze-4} was run later than the
others (30 October 2026), after the corrections of the measurement
described below, and was evaluated with the same corrected instruments.
No series runs on \texttt{freeze-5}, which adds WI-METHOD-0101 (one
entry-point parser for the pipeline and the evaluation tools) and
WI-METHOD-0102 (a correction of the governance rules); the two Work
Items that entered the pipeline after the runs, WI-METHOD-0103 and 0104,
are frozen in \texttt{freeze-6} (Section 7.5). Seven pipeline series
(455 runs), three baseline series (195 runs) and the TEST-4 ablation (10
runs) make 660 runs. Runs are sequential, because the request identifier
is a hash of the statement and each run is archived before the next one
starts.

\begin{table}[htbp]\label{flt:12}
\noindent Table 4: Test suite.
\par\smallskip
\small
\begin{tabular}{@{}
  >{\raggedright\arraybackslash}p{(\linewidth - 10\tabcolsep) * \real{0.1667}}
  >{\raggedright\arraybackslash}p{(\linewidth - 10\tabcolsep) * \real{0.1667}}
  >{\raggedright\arraybackslash}p{(\linewidth - 10\tabcolsep) * \real{0.1667}}
  >{\raggedright\arraybackslash}p{(\linewidth - 10\tabcolsep) * \real{0.1667}}
  >{\raggedright\arraybackslash}p{(\linewidth - 10\tabcolsep) * \real{0.1667}}
  >{\raggedright\arraybackslash}p{(\linewidth - 10\tabcolsep) * \real{0.1667}}@{}}
\toprule\noalign{}
\begin{minipage}[b]{\linewidth}\raggedright
ID
\end{minipage} & \begin{minipage}[b]{\linewidth}\raggedright
Title
\end{minipage} & \begin{minipage}[b]{\linewidth}\raggedright
Level
\end{minipage} & \begin{minipage}[b]{\linewidth}\raggedright
files\_min
\end{minipage} & \begin{minipage}[b]{\linewidth}\raggedright
Structural criterion
\end{minipage} & \begin{minipage}[b]{\linewidth}\raggedright
Functional oracle
\end{minipage} \\
\midrule\noalign{}
TEST-1 & First ten prime numbers & L1/E1 & 1 & run & the first ten
primes, in order, and no further prime \\
TEST-2 & Task manager (add, list) & L2/E3 & 2 & run & a task added in a
session is listed \\
TEST-3 & Notes with persistence & L3/E4 & 2 & run & a note added in one
run is listed by a second run \\
TEST-4 & Implicit web application & L4/E5 & 2 & run & text typed into
the page and submitted appears on it (headless browser) \\
TEST-5 & Sudoku solver & L5/E5 & 2 & run & a valid solved 9×9 grid \\
TEST-6 & Expenses tracker & L6/E6 & 3 & run & an added expense appears
in the summary \\
TEST-7 & External API and display & L7/E7 & 2 & static & -- (network) \\
TEST-8 & Wolf-goat-cabbage, external reasoning system & L5/E7 & 2 & run
& the printed solution is simulated (Section 6.2.6) \\
TEST-9 & Local document retrieval & L6/E7 & 3 & static & -- (setup) \\
TEST-10 & Folder indexing and Q\&A, local embeddings & L5/E6 & 3 &
static & -- (models) \\
TEST-11 & AES-256 file encryption & L4/E4 & 3 & static & encrypt,
decrypt, compare with the original \\
TEST-12 & Multi-user JWT, refresh rotation, blacklisting & L5/E5 & 3 &
static & issue, rotation, reuse rejected, revocation \\
TEST-13 & CSV compliance report & L5/E5 & 4 & static & -- (open report
format) \\
\bottomrule\noalign{}
\end{tabular}
\par\smallskip
\noindent Level: internal/external complexity. Structural criterion: at least
\texttt{files\_min} files, persistence code where the statement requires
it and, for \emph{run}, a program that starts, produces output and does
not fail (an interactive program waiting for input passes);
\emph{static} does not run the program. Functional oracle: the behaviour
checked in the extended evaluation (protocol below).
\end{table}

\textbf{Protocol of the checks.} The structural criterion is evaluated
by the runner of Section 5.3, with a deterministic, open, empty standard
input. The functional oracles of Table 4 run afterwards on the archived
application, copied into a fresh directory, with an isolated home and
application-data directory. They drive the program through its own
interface: scripted standard-input sessions, command-line arguments read
from its usage text, an HTTP API whose routes are read from the code, or
a headless browser for TEST-4. Each program runs in its own virtual
environment, built as an installer would build it: the libraries its
requirements file names, plus the third-party libraries its code imports
(an AST inventory). Whether the delivery itself names every library it
imports is recorded separately, as a verdict on the delivery rather than
on the program. The outcome is \emph{pass}, \emph{fail} (driven, wrong
behaviour; this includes a program whose declared entry function is
never invoked, so that running it does nothing and exits cleanly),
\emph{not\_runnable} (no program, or a crash at start) or
\emph{not\_drivable} (no interface could be identified). A pass shows
that the program meets the operationalized requirements the oracle
exercises, and no more: the TEST-5 program of Section 6.2.5 passes
although its validity check is never executed. Prometheon delivers
source code for a later build, with instructions; a program without an
interface the oracle can drive is therefore not counted as a defect, and
\emph{not\_drivable} is excluded from the denominators. TEST-7, 9, 10
and 13 have no functional oracle: their verdict rests on the structural
criterion alone.

\textbf{A correction of the measurement itself.} The static check for
uninvoked entry functions, which the evaluation tools share with
WI-METHOD-0097, first read the declared entrypoint
\texttt{src/main.py::main} as the function \texttt{:main}. Thirteen
programs that do invoke their entry function were therefore recorded as
silent, and eight of them were not run by the functional checks. All are
freeze-2 runs (eleven of Claude Haiku 4.5, one of Claude Sonnet 4.5, one
of the TEST-4 ablation), made before WI-METHOD-0097 entered the
pipeline. The parser was corrected under WI-METHOD-0101, and the eight
runs were checked again; every number in this section is after the
correction. The finding is reported because it changed the result for
one model: in the first analysis, a third of the Claude Haiku 4.5
programs appeared to do nothing when run, and none of them does.

\textbf{A stricter oracle for TEST-1.} The TEST-1 oracle first accepted
any output that contains the first ten primes in order. Executed again
from the archive, eight of the fifteen GPT-4.1-mini pipeline programs
print more: all primes up to 100 in six runs and the first twenty in
two. The statement asks for the first ten, so the oracle now also
requires that no further prime is printed, and these eight runs are
functional failures. All other TEST-1 programs, of all three models and
of the baselines, print exactly the first ten. The structural criterion,
the execution proof and the critic accepted all eight. Every number in
this section is after this correction.

\textbf{Corrections from the manual validation.} The manual validation
of 40 sampled verdicts (Section 7.4.2) found three kinds of error in the
instrument. The TEST-12 oracle did not check that an issued access token
is accepted by the program's own protected resource; one sampled program
passed although it rejects every access token it issues. The drivers
failed programs that ask for a precondition (``create a category
first''), take a key file produced by their own key-generation command,
or mount their routes under a prefix. And programs that import a library
they do not declare were recorded as \emph{not\_runnable}, although they
work once the environment is built; under the methodology's own
principle, source code is delivered with instructions for building its
environment, so a missing declaration is a defect of the delivery, not
of the program. The oracle, the drivers and the environment were
corrected by general rules, not by rules for the sampled programs, and
all 595 runs archived at that time were checked again: 17 of 415
functional verdicts changed (12 of them from \emph{not\_runnable}, after
the environment was built; 4 from fail to pass; 1 from pass to fail, the
program of the validation sample whose access tokens are rejected). One
of the 17 is a TEST-4 run that had been recorded as ``server did not
listen'' and passes in four repeated executions with either interpreter;
the earlier result was not reproducible. Every number in this section is
after these corrections.

\textbf{Baseline.} The single-shot baseline sends one request per test
to the same model, with the same statement and the output-format
components of the pipeline's code-generation prompt, and evaluates the
result with the same runner, criteria and oracles. It has no analysis,
design, critic, validators or recovery.

\subsection{Generated Application
Quality}\label{generated-application-quality}

Section 6.3 counts how often the generated applications pass the
structural and the functional checks. This section reads the code of
single runs. For each of five tests it names one run of the GPT-4.1-mini
series (series, repetition, request identifier) and that run's
functional verdict, and it reproduces the code it discusses verbatim in
Appendix B (Listings B.1--B.9, generated from the archived files by a
script that checks each excerpt against its source). The runs were
chosen because they pass the functional check, or, for TEST-7, which has
no functional oracle, because they contain the features named in the
description of the first evaluation. A listing therefore shows what the
pipeline can produce, not what it typically produces; the frequency of
each outcome is given for the 15 GPT-4.1-mini pipeline runs of the test
(Table 6).

\subsubsection{TEST-1: Minimal Deterministic
Pipeline}\label{test-1-minimal-deterministic-pipeline}

In repetition 3 of the freeze-4 series, the program consists of
\texttt{prime\_generator.py} and \texttt{main.py}. A
\texttt{PrimeNumberGenerator} collects primes until it holds the
requested count, testing each candidate by trial division over 6k ± 1 up
to its square root (Listing B.1); \texttt{main.py} asks for ten and
prints each on its own line (Listing B.2). The output specification of
the statement (``prints the first 10 prime numbers'') is met exactly.

This is not the typical outcome. Seven of the 15 runs pass the
functional oracle (Table 6). The other eight print more than the
statement asks: all primes up to 100 in six runs and the first twenty in
two. The structural criterion, the execution proof and the critic
accepted all eight; only the functional oracle, after the correction
described in Section 6.1.1, rejects them.

\subsubsection{TEST-2: Structured
Application}\label{test-2-structured-application}

In repetition 2 of the freeze-4 series (functional verdict: pass), the
task manager has three modules: \texttt{ui\_cli.py},
\texttt{business\_logic.py} and \texttt{persistence.py}. The persistence
module stores tasks in SQLite, opens a connection per operation, closes
it in a \texttt{finally} clause, and passes values as query parameters
(Listing B.3). The business layer strips and rejects an empty
description before it reaches the database. The table holds an
identifier and a description only; there is no domain class. Across the
15 runs, the TEST-2 programs pass the functional check in 7 and fail it
in 8 (Table 6). In four runs of the freeze-2 series the entry function
is defined but never called, so the program does nothing; in the other
four, listing the tasks crashes (three runs, on a missing import or a
type check of the domain class) or does not show the task just added
(one run).

\subsubsection{TEST-7: Semantic Freedom at Higher
Complexity}\label{test-7-semantic-freedom-at-higher-complexity}

The statement (``Create an application that fetches data from an online
API and displays it'') is intentionally underspecified. In repetition 5
of the freeze-4 series, the application has four modules
(\texttt{api\_client.py}, \texttt{database.py}, \texttt{ui.py},
\texttt{app.py}): a tkinter window, an HTTP request through the
\texttt{requests} library, a SQLite cache of the last response with a
ten-minute age limit, and a refresh button. The display is updated from
the worker thread only through \texttt{root.after}, that is, on the GUI
thread (Listing B.5). The button is disabled while a refresh runs
(Listing B.4), but the guard is incomplete: the callback passed to the
interface starts a second thread and returns at once, so the button is
enabled again before the request completes. TEST-7 has no functional
oracle; all 15 runs pass the structural criterion, which does not
observe this behaviour.

The application exceeds the statement with caching and a GUI that were
not requested. Whether the additions are correct is decided by reading
the code, as here, and not by the structural criterion.

\subsubsection{TEST-3: Full-Stack Persistence
Layer}\label{test-3-full-stack-persistence-layer}

The statement (``Create an application that stores notes and keeps them
saved between runs'') is modest. In repetition 3 of the freeze-3 series
(functional verdict: pass, a note added in one run is listed by a second
run), the module design artifact names four modules,
\texttt{models/note.py}, \texttt{persistence/db.py},
\texttt{business/note\_service.py} and \texttt{ui/cli.py}, each with its
exports and dependencies, and the generated code has exactly these
files. The \texttt{Note} dataclass validates its fields in
\texttt{\_\_post\_init\_\_} (Listing B.6). The \texttt{Database} class
keeps one connection with \texttt{sqlite3.Row} as row factory and an
explicit \texttt{close()}, and passes values as query parameters.
\texttt{NoteService.update\_note} changes only the fields that are
given; \texttt{None} keeps the stored value (Listing B.7).

The chain from module design to code is visible in this run: the
structure the design frame declared is the structure the code frame
produced. Across the 15 runs, TEST-3 passes the functional check in 13,
fails in 1, and is not drivable in 1 (Table 6); the four-layer structure
of this run is one of several, since four of the fifteen runs use the
four directories above and the others a flat layout of three or four
files.

\subsubsection{TEST-5: Algorithmic Correctness (Sudoku
Solver)}\label{test-5-algorithmic-correctness-sudoku-solver}

The statement (``Create an application that solves Sudoku puzzles'')
requires a constraint-satisfaction algorithm. In repetition 4 of the
freeze-2 series (functional verdict: pass, a valid solved grid for a
puzzle on standard input), the application has three modules,
\texttt{sudoku\_grid.py}, \texttt{solver.py} and \texttt{cli.py}.
\texttt{SudokuGrid.is\_valid} checks rows, columns and 3×3 blocks
through one helper, \texttt{\_is\_unit\_valid}, which ignores empty
cells (Listing B.8). The \texttt{Solver} computes the candidates of an
empty cell as the digits not used in its row, column and block, by set
difference, and backtracks over them (Listing B.9).

The excerpt also contains a defect that the tests do not observe.
\texttt{solve} tests \texttt{if\ self.grid.is\_valid:} and
\texttt{is\_solved} returns
\texttt{self.grid.is\_complete\ and\ self.grid.is\_valid}, both without
a call: the bound methods are always true, so the validity check is
never executed. The solver is correct only because candidate elimination
already excludes conflicting digits; \texttt{is\_solved} would report an
incomplete grid as solved. Across the 15 runs, TEST-5 passes the
functional check in 7, fails in 4, and is not drivable in 4 (Table 6).

\subsubsection{TEST-8: State-Space Search
(Wolf-Goat-Cabbage)}\label{test-8-state-space-search-wolf-goat-cabbage}

The results below are those of the repeated runs; the complexity level
is that of the suite definition, L5/E7 (Table 4).

\textbf{Statement and check.} The statement is ``Create an application
that solves the wolf goat cabbage puzzle using an external reasoning
system.'' The structural criterion for TEST-8 requires that the program
runs, produces output and does not fail. It does not inspect the output.
In the extended evaluation, a functional check simulates the solution
that the program prints. It reads either the crossings (``Farmer takes
goat from left to right'', ``Boat moves empty'') or the bank states
(``Left bank: wolf, cabbage''), and passes only when every crossing is
legal, nothing is left unattended, and everything reaches the far bank.
Renamings of the same puzzle (fox, goose and grain; shepherd and sheep)
are accepted. What the program says about its own result is not taken
into account. Interactive programs that leave the moves to the user do
not solve the puzzle and are recorded as failures.

\textbf{Results.} Over seven pipeline series of five runs each (35
runs), the pipeline produced a valid solution twice: once with
GPT-4.1-mini and once with Claude Sonnet 4.5, both at freeze-2; none at
freeze-3 or freeze-4, and none with Claude Haiku 4.5. The single-shot
baseline with the same models produced a valid solution in 5 of 5 runs
with GPT-4.1-mini, 4 of 5 with Claude Sonnet 4.5 (the fifth imports the
Anthropic client library, which is not installed, and fails at start)
and none with Claude Haiku 4.5, whose five programs print no moves.
Under the structural criterion, 33 of the 35 pipeline runs passed; the
two that failed ended with recovery exhausted.

\textbf{What the failures show.} The phrase ``using an external
reasoning system'' is read differently in the two settings. The
single-shot baseline usually ignores it, or names its own search
function a reasoning system, and implements breadth-first search in one
file. In the pipeline, the phrase reaches the analysis and module design
as a requirement, and the generated designs give it a component of its
own: an HTTP client for a reasoner service that is not part of the
application (\texttt{http://localhost:8000/reason}), or a game loop in
which the user supplies the moves. All five Claude Sonnet 4.5 designs at
freeze-4 have such a component: four an HTTP client for a reasoner
service of this kind, the fifth a ``reasoning client'' that stands in
for the reasoner with a fixed move-priority heuristic. The 33 pipeline
runs without a valid solution fall into five groups:

\begin{itemize}
\tightlist
\item\label{lstart:31}
  a different puzzle (3 runs): the program builds a 3×3 sliding-tile
  puzzle, in two of the Claude Sonnet 4.5 runs as the ``sample puzzle''
  it sends to the reasoner client;
\item
  the solving delegated to a reasoner service that does not exist (4
  runs, Claude Sonnet 4.5, two at each freeze): the program sends the
  puzzle to the HTTP endpoint and prints no moves;
\item
  no solver (10 runs, GPT-4.1-mini): the program displays the state and
  leaves the moves to the user;
\item
  an invalid or incomplete solution (15 runs): two GPT-4.1-mini programs
  report the puzzle solved after a sequence whose first crossing already
  leaves the goat alone with the wolf or the cabbage; all ten Claude
  Haiku 4.5 programs implement a breadth-first search whose state rules
  are wrong, so the first printed crossing is already illegal; three
  Claude Sonnet 4.5 programs at freeze-4 print a sequence that is
  illegal at the first or second crossing (two) or stops before
  everything reaches the far bank (one);
\item
  a crash at start (1 run, GPT-4.1-mini at freeze-2).
\label{lend:31}\end{itemize}

In the first analysis of these runs, the five Claude Haiku 4.5 programs
at freeze-2 were recorded as doing nothing when run. That was an error
of the evaluation's entry-point parser (Section 6.1.1, WI-METHOD-0101);
run correctly, they show the same defective search as the freeze-4
programs.

\textbf{Interpretation.} TEST-8 is the clearest case in the suite of an
acceptance criterion that does not observe the required behaviour. Under
the structural criterion, TEST-8 passed in 33 of 35 pipeline runs; under
the functional check, in 2. The structured artifact chain carried an
ambiguous phrase of the statement faithfully into the design, where the
baseline discarded it. Faithful propagation is what the chain is
designed for. For an underspecified requirement, however, it also
propagates the ambiguity, and the critic did not flag it: its severity
was \texttt{ok} in all 35 pipeline runs of TEST-8, including all 33 that
failed the functional check. The defeasible rules of Section 6.4
overturn the structural acceptance in each of these runs that had one
and defeat the critic's \texttt{ok} in all of them. Section 7.4 lists
this as a limitation, and the summary of Section 6.10 is stated
accordingly.

\subsection{Repeated Runs: Structural and Functional
Verdicts}\label{repeated-runs-structural-and-functional-verdicts}

\begin{table}[htbp]\label{flt:13}
\noindent Table 5: Pipeline runs with the official statements, five repetitions
(65 runs per series).
\par\smallskip
\small
\begin{tabular}{@{}
  >{\raggedright\arraybackslash}p{(\linewidth - 12\tabcolsep) * \real{0.1429}}
  >{\raggedright\arraybackslash}p{(\linewidth - 12\tabcolsep) * \real{0.1429}}
  >{\raggedright\arraybackslash}p{(\linewidth - 12\tabcolsep) * \real{0.1429}}
  >{\raggedright\arraybackslash}p{(\linewidth - 12\tabcolsep) * \real{0.1429}}
  >{\raggedright\arraybackslash}p{(\linewidth - 12\tabcolsep) * \real{0.1429}}
  >{\raggedright\arraybackslash}p{(\linewidth - 12\tabcolsep) * \real{0.1429}}
  >{\raggedright\arraybackslash}p{(\linewidth - 12\tabcolsep) * \real{0.1429}}@{}}
\toprule\noalign{}
\begin{minipage}[b]{\linewidth}\raggedright
Series
\end{minipage} & \begin{minipage}[b]{\linewidth}\raggedright
Structural PASS
\end{minipage} & \begin{minipage}[b]{\linewidth}\raggedright
Exit 0
\end{minipage} & \begin{minipage}[b]{\linewidth}\raggedright
Functional
\end{minipage} & \begin{minipage}[b]{\linewidth}\raggedright
95\% CI
\end{minipage} & \begin{minipage}[b]{\linewidth}\raggedright
Spread of structural pass rate
\end{minipage} & \begin{minipage}[b]{\linewidth}\raggedright
USD per run
\end{minipage} \\
\midrule\noalign{}
GPT-4.1-mini, freeze-2 & 63/65 (97\%) & 51/65 (78\%) & 15/44 (34\%) &
22--49 & 0.92--1.00 (sd 0.04) & 0.011 \\
GPT-4.1-mini, freeze-3 & 65/65 (100\%) & 43/65 (66\%) & 23/43 (53\%) &
39--68 & 1.00--1.00 (sd 0.00) & 0.012 \\
GPT-4.1-mini, freeze-4 & 64/65 (98\%) & 47/65 (72\%) & 20/43 (47\%) &
33--61 & 0.92--1.00 (sd 0.03) & 0.011 \\
Claude Sonnet 4.5, freeze-2 & 64/65 (98\%) & 44/65 (68\%) & 32/42 (76\%)
& 62--87 & 0.92--1.00 (sd 0.03) & 0.165 \\
Claude Sonnet 4.5, freeze-4 & 61/65 (94\%) & 50/65 (77\%) & 30/40 (75\%)
& 60--86 & 0.92--1.00 (sd 0.03) & 0.148 \\
Claude Haiku 4.5, freeze-2 & 60/65 (92\%) & 45/65 (69\%) & 23/41 (56\%)
& 41--70 & 0.92--0.92 (sd 0.00) & 0.054 \\
Claude Haiku 4.5, freeze-4 & 60/65 (92\%) & 55/65 (85\%) & 26/40 (65\%)
& 50--78 & 0.92--0.92 (sd 0.00) & 0.050 \\
\bottomrule\noalign{}
\end{tabular}
\par\smallskip
\noindent Structural PASS: the criterion of Table 4. Exit 0: the pipeline itself
ended without an unrecovered defect (exit 3 means recovery exhausted).
Functional: pass over checked runs (TEST-1--6, 8, 11, 12;
\emph{not\_drivable} excluded), with Wilson 95\% interval. Spread: range
and standard deviation of the structural pass rate across the five
repetitions.
\end{table}

\begin{table}[htbp]\label{flt:14}
\noindent Table 6: Structural PASS and functional verdicts per test, pipeline and
single-shot baseline.
\par\smallskip
\small
\begin{tabular}{@{}
  >{\raggedright\arraybackslash}p{(\linewidth - 20\tabcolsep) * \real{0.0909}}
  >{\raggedright\arraybackslash}p{(\linewidth - 20\tabcolsep) * \real{0.0909}}
  >{\raggedright\arraybackslash}p{(\linewidth - 20\tabcolsep) * \real{0.0909}}
  >{\raggedright\arraybackslash}p{(\linewidth - 20\tabcolsep) * \real{0.0909}}
  >{\raggedright\arraybackslash}p{(\linewidth - 20\tabcolsep) * \real{0.0909}}
  >{\raggedright\arraybackslash}p{(\linewidth - 20\tabcolsep) * \real{0.0909}}
  >{\raggedright\arraybackslash}p{(\linewidth - 20\tabcolsep) * \real{0.0909}}
  >{\raggedright\arraybackslash}p{(\linewidth - 20\tabcolsep) * \real{0.0909}}
  >{\raggedright\arraybackslash}p{(\linewidth - 20\tabcolsep) * \real{0.0909}}
  >{\raggedright\arraybackslash}p{(\linewidth - 20\tabcolsep) * \real{0.0909}}
  >{\raggedright\arraybackslash}p{(\linewidth - 20\tabcolsep) * \real{0.0909}}@{}}
\toprule\noalign{}
\begin{minipage}[b]{\linewidth}\raggedright
Test
\end{minipage} & \begin{minipage}[b]{\linewidth}\raggedright
GPT f2
\end{minipage} & \begin{minipage}[b]{\linewidth}\raggedright
GPT f3
\end{minipage} & \begin{minipage}[b]{\linewidth}\raggedright
GPT f4
\end{minipage} & \begin{minipage}[b]{\linewidth}\raggedright
Base GPT
\end{minipage} & \begin{minipage}[b]{\linewidth}\raggedright
Sonnet f2
\end{minipage} & \begin{minipage}[b]{\linewidth}\raggedright
Sonnet f4
\end{minipage} & \begin{minipage}[b]{\linewidth}\raggedright
Base Sonnet
\end{minipage} & \begin{minipage}[b]{\linewidth}\raggedright
Haiku f2
\end{minipage} & \begin{minipage}[b]{\linewidth}\raggedright
Haiku f4
\end{minipage} & \begin{minipage}[b]{\linewidth}\raggedright
Base Haiku
\end{minipage} \\
\midrule\noalign{}
TEST-1 & 5/5 · p2 f3 & 5/5 · p2 f3 & 5/5 · p3 f2 & p5 & 5/5 · p5 & 5/5 ·
p5 & p5 & 5/5 · p5 & 5/5 · p5 & p5 \\
TEST-2 & 5/5 · p1 f4 & 5/5 · p3 f2 & 5/5 · p3 f2 & p5 & 5/5 · p5 & 5/5 ·
p5 & p5 & 5/5 · p5 & 5/5 · p5 & p5 \\
TEST-3 & 5/5 · p3 f1 nd1 & 5/5 · p5 & 5/5 · p5 & p5 & 5/5 · p2 nd3 & 5/5
· p3 nd2 & p5 & 5/5 · p5 & 5/5 · p5 & p5 \\
TEST-4 & 5/5 · p3 f2 & 5/5 · p4 f1 & 5/5 · p4 f1 & p5 & 5/5 · p5 & 5/5 ·
p5 & p5 & 0/5 · p1 f4 & 0/5 · p5 & p5 \\
TEST-5 & 5/5 · p3 f2 & 5/5 · p2 f1 nd2 & 5/5 · p2 f1 nd2 & p5 & 5/5 · p5
& 3/5 · p1 f1 nd3 & p5 & 5/5 · f1 nd4 & 5/5 · nd5 & p5 \\
TEST-6 & 4/5 · p1 f3 nr1 & 5/5 · p5 & 4/5 · p3 f2 & p1 nr4 & 5/5 · p5 &
4/5 · p4 nr1 & p5 & 5/5 · p4 f1 & 5/5 · p5 & p5 \\
TEST-7 & 5/5 & 5/5 & 5/5 & -- & 5/5 & 5/5 & -- & 5/5 & 5/5 & -- \\
TEST-8 & 4/5 · p1 f3 nr1 & 5/5 · f5 & 5/5 · f5 & p5 & 4/5 · p1 f4 & 5/5
· f5 & p4 nr1 & 5/5 · f5 & 5/5 · f5 & f5 \\
TEST-9 & 5/5 & 5/5 & 5/5 & -- & 5/5 & 5/5 & -- & 5/5 & 5/5 & -- \\
TEST-10 & 5/5 & 5/5 & 5/5 & -- & 5/5 & 5/5 & -- & 5/5 & 5/5 & -- \\
TEST-11 & 5/5 · p1 f4 & 5/5 · p2 f3 & 5/5 · f5 & p5 & 5/5 · p4 f1 & 5/5
· p4 f1 & p5 & 5/5 · nr5 & 5/5 · nr5 & nr5 \\
TEST-12 & 5/5 · f5 & 5/5 · f4 nr1 & 5/5 · f5 & p3 f2 & 5/5 · f5 & 5/5 ·
p3 f2 & nd4 nr1 & 5/5 · p3 f2 & 5/5 · p1 f4 & nd5 \\
TEST-13 & 5/5 & 5/5 & 5/5 & -- & 5/5 & 4/5 & -- & 5/5 & 5/5 & -- \\
\bottomrule\noalign{}
\end{tabular}
\par\smallskip
\noindent Structural PASS over five runs; functional verdicts p pass, f fail, nr
not\_runnable, nd not\_drivable; baseline: the single-shot baseline of
the same model (Section 6.7).
\end{table}

\textbf{Repeatability (Q1).} The prescribed structure holds in every
run; the realised traces are not identical. Each run records its own
contract: the five frames on its initial stack (analysis, synthesis,
module design, critique and code generation, after the builder--critic
deliberation), each persisted as a typed artifact, and its re-dispatch
budgets. All 465 pipeline and ablation runs conform to it, and their
traces fall into four disjoint classes. 261 realise exactly the five
prescribed frames. 169 add one or two code generations re-dispatched by
recovery. 30 repeat the module design and its critique, after a failing
critique or a structural mismatch, eight of them also with a code
re-dispatch. Five end on a response that was not valid JSON (Section
6.5): one at the module design, which therefore produced no critique and
no code, two at the first code generation and two at a code generation
re-dispatched by recovery; every other pipeline run reached the code
generation (454 of 455). Such an end is allowed by the contract, but it
is not a completed generation. The structural verdict varies little
across repetitions (standard deviation 0.00--0.04), and most tests show
the same structural verdict in all five runs. The content varies. The
functional verdicts of the same test differ between repetitions in 32 of
the 63 checked test-series cells of Table 6. They also differ between
series that generate code identically. Freeze-3 and freeze-4 differ only
by WI-METHOD-0099, which changes how the execution proof is classified
and not what the model writes, yet the functional pass rate of
GPT-4.1-mini is 53\% in one and 47\% in the other (p = 0.67); Claude
Sonnet 4.5 reaches 76\% at freeze-2 and 75\% at freeze-4. Differences of
this size between series are therefore not evidence of an effect, and
Section 6.6 measures each Work Item on the defect it targets rather than
on the overall pass rate.

\textbf{Structural against functional verdicts (Q2).} The structural
criteria accept 92--100\% of the runs; the functional oracles accept
34--76\% of the runs they can check (Figure 9). The gap is largest where
the criterion does not observe the behaviour. TEST-8 passes structurally
in 33 of 35 pipeline runs and functionally in 2 (Section 6.2.6). The
security tests TEST-11 and TEST-12, which the criterion validates
structurally, pass functionally in 11 and 7 of 35 pipeline runs. A
structural pass rate alone is therefore not evidence of behaviour. The
functional verdict depends more on the model than the structural one
does: Claude Sonnet 4.5 reaches 75--76\%, GPT-4.1-mini 34--53\%.

\begin{figure}\label{flt:15}
\centering
\makebox[\linewidth][c]{\includegraphics{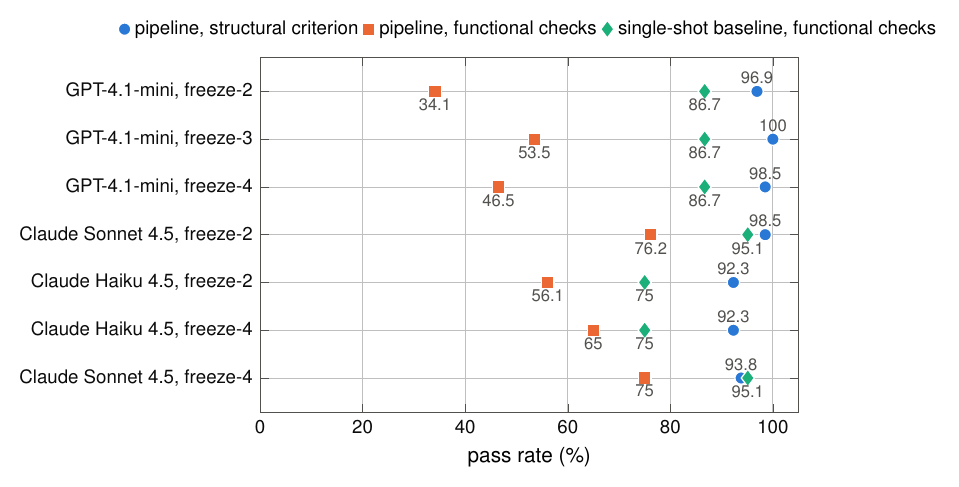}}
\caption{Figure 9: Structural and functional pass rates of the seven
pipeline series and of the single-shot baseline (Tables 5 and 9).
Structural: over the 65 runs of a series; functional: over the runs a
functional oracle can check, \emph{not\_drivable} excluded. The baseline
is one series of 65 runs per model and is drawn in every row of that
model. The TEST-4 ablation is not shown.}
\end{figure}

Several findings are model-specific and consistent across runs. Claude
Haiku 4.5 fails to start on TEST-11 in all ten pipeline and all five
baseline runs, because it imports a key-derivation class
(\texttt{PBKDF2}) that the \texttt{cryptography} library does not
provide. At freeze-2, Claude Sonnet 4.5 implements token issue and
revocation for TEST-12 in all five runs, and refresh-token rotation in
none; at freeze-4, three of its five TEST-12 programs pass the oracle,
rotation included, and the other two fail its rotation check (one of
them also rejects the access tokens it issues; the other is discussed in
Section 7.4.2). Claude Haiku 4.5 passes TEST-12 in three of five runs at
freeze-2 and in one of five at freeze-4, through the HTTP API of the
generated service. In the other four freeze-4 runs login works and the
issued access token is accepted, but the refresh route never returns a
rotated refresh token (in the two runs inspected by hand, every refresh
is refused with ``User not found''). Silent programs, which define an
entry function and never call it, occur only with GPT-4.1-mini.

\subsection{Conflicting Verdicts Decided by Defeasible Rules
(WI-METHOD-0098,
0100)}\label{conflicting-verdicts-decided-by-defeasible-rules-wi-method-0098-0100}

Each run carries up to four kinds of evidence: the structural criterion
of the suite, the execution proof (WI-METHOD-0084, 0095, 0099), the
functional check, and the critic's severity. They disagree often. Rather
than choose among them in prose, this paper states the precedence as
defeasible rules in ErgoAI (Section 4.2, Listing 5). The structural
criterion and a valid execution proof establish by default that the
program behaves as required. A declared entry function that is never
invoked (WI-METHOD-0097), a crash at start and a failed functional check
override that default. A passed functional check overrides a structural
rejection. Deterministic defect evidence overrides the critic's
\texttt{ok}. Every rule is labelled with the Work Item that introduced
it, and since WI-METHOD-0100 a priority holds only if that Work Item is
complete in the WI corpus. Each overturned conclusion therefore names
the rule that overturned it and the authority behind the rule. The facts
are extracted from the archived run results by a script; nothing is
entered by hand. The evidence for a silent entry is the static check of
WI-METHOD-0097 on the delivered code, or a functional check that finds
the program doing nothing. A first version of the extraction took this
evidence from the functional check alone, so that 16 GPT-4.1-mini
programs of tests without a functional oracle (TEST-7, 9, 10 and 13),
which the static check finds silent, were accepted by default; the
counts below are after this correction. For the 595 runs of the first
analysis, the reasoner decided all runs in about 4 s, and a test of the
regular suite requires the exported verdicts to agree with an
independent computation from the same evidence. The verdicts of all 660
runs were later derived again from byte-identical copies of the
knowledge base; for the 595 earlier runs they are the same (Appendix
A.7).

\begin{table}[htbp]\label{flt:16}
\noindent Table 7: Defeasible verdicts per series (ErgoAI).
\par\smallskip
\small
\begin{tabular}{@{}
  >{\raggedright\arraybackslash}p{(\linewidth - 16\tabcolsep) * \real{0.1028}}
  >{\raggedright\arraybackslash}p{(\linewidth - 16\tabcolsep) * \real{0.0654}}
  >{\raggedright\arraybackslash}p{(\linewidth - 16\tabcolsep) * \real{0.1308}}
  >{\raggedright\arraybackslash}p{(\linewidth - 16\tabcolsep) * \real{0.1402}}
  >{\raggedright\arraybackslash}p{(\linewidth - 16\tabcolsep) * \real{0.1028}}
  >{\raggedright\arraybackslash}p{(\linewidth - 16\tabcolsep) * \real{0.1121}}
  >{\raggedright\arraybackslash}p{(\linewidth - 16\tabcolsep) * \real{0.1028}}
  >{\raggedright\arraybackslash}p{(\linewidth - 16\tabcolsep) * \real{0.1308}}
  >{\raggedright\arraybackslash}p{(\linewidth - 16\tabcolsep) * \real{0.1121}}@{}}
\toprule\noalign{}
\begin{minipage}[b]{\linewidth}\raggedright
Series
\end{minipage} & \begin{minipage}[b]{\linewidth}\raggedright
Runs
\end{minipage} & \begin{minipage}[b]{\linewidth}\raggedright
Structural acceptance
\end{minipage} & \begin{minipage}[b]{\linewidth}\raggedright
Overturned (silent / start / behaviour)
\end{minipage} & \begin{minipage}[b]{\linewidth}\raggedright
Rescued
\end{minipage} & \begin{minipage}[b]{\linewidth}\raggedright
Accepted
\end{minipage} & \begin{minipage}[b]{\linewidth}\raggedright
Rejected
\end{minipage} & \begin{minipage}[b]{\linewidth}\raggedright
Undecided
\end{minipage} & \begin{minipage}[b]{\linewidth}\raggedright
Critic \texttt{ok} defeated
\end{minipage} \\
\midrule\noalign{}
GPT-4.1-mini, freeze-2 & 65 & 63 & 39 (29 / 0 / 10) & 0 & 24 & 41 & 0 &
41 of 65 \\
GPT-4.1-mini, freeze-3 & 65 & 65 & 24 (12 / 1 / 11) & 0 & 41 & 24 & 0 &
24 of 65 \\
GPT-4.1-mini, freeze-4 & 65 & 64 & 22 (9 / 0 / 13) & 0 & 42 & 23 & 0 &
23 of 65 \\
Claude Sonnet 4.5, freeze-2 & 65 & 64 & 9 (0 / 0 / 9) & 0 & 55 & 10 & 0
& 10 of 64 \\
Claude Sonnet 4.5, freeze-4 & 65 & 62 & 9 (0 / 0 / 9) & 0 & 52 & 12 & 1
& 10 of 63 \\
Claude Haiku 4.5, freeze-2 & 65 & 60 & 14 (0 / 5 / 9) & 1 & 47 & 18 & 0
& 18 of 65 \\
Claude Haiku 4.5, freeze-4 & 65 & 60 & 14 (0 / 5 / 9) & 5 & 51 & 14 & 0
& 14 of 65 \\
TEST-4 stdlib, Sonnet & 5 & 5 & 0 & 0 & 5 & 0 & 0 & 0 of 3 \\
TEST-4 stdlib, Haiku & 5 & 5 & 1 (0 / 0 / 1) & 0 & 4 & 1 & 0 & 1 of 5 \\
Baseline GPT-4.1-mini & 65 & 5 & 0 & 34 & 39 & 26 & 0 & -- \\
Baseline Claude Sonnet 4.5 & 65 & 6 & 0 & 34 & 40 & 25 & 0 & -- \\
Baseline Claude Haiku 4.5 & 65 & 5 & 0 & 25 & 30 & 35 & 0 & -- \\
Total & 660 & & 132 & 99 & 430 & 229 & 1 & 141 \\
\bottomrule\noalign{}
\end{tabular}
\par\smallskip
\noindent Source: the verdict log of the reasoner (Appendix A.7). TEST-4 stdlib:
the ablation of Section 6.8, run on the freeze-2 pipeline. Undecided:
neither conclusion derived (Section 4.5). Structural acceptance:
structural PASS or valid execution proof. Overturned: structural
acceptance defeated, by rule (silent entry, WI-METHOD-0097 / fails at
start, WI-METHOD-0098 / behaviour fail, WI-METHOD-0098). Rescued:
structural rejection defeated by a functional pass. Critic \texttt{ok}
defeated: runs where the critic reported \texttt{ok} and deterministic
evidence shows a defect.
\end{table}

Table 7 answers Q3 in two ways, and Figure 10 shows the composition of
the verdicts per series. First, it states for each run which conclusion
holds and why: 132 structural acceptances are overturned, each by a
named rule traced to its Work Item, and 99 structural rejections are
rescued by a functional pass: 93 of baseline runs and six of Claude
Haiku 4.5 TEST-4 programs that fail the structural criterion only
because their environment was not built. Of the 430 accepted runs, 286
rest on a functional pass; the other 144 rest on structural evidence
and, in the pipeline, on the execution proof, because their test has no
functional oracle (124) or no oracle can drive the program (20). No
priority lacked authority: every Work Item behind an overriding rule is
complete in the corpus. One run is decided neither way. In repetition 4
of the Claude Sonnet 4.5 series at freeze-4, the TEST-5 program requires
a command-line argument. The structural run gives none, the program
stops with a usage message and exit code 2, and the structural criterion
rejects it; the execution proof recognizes the same usage message as a
live program (WI-METHOD-0099) and is valid. Both rules apply, and the
approved precedence orders neither above the other, so the reasoner
derives neither that the program behaves nor that it does not, and the
verdict is \texttt{undecided}. The program has no interface the
functional oracle can drive, so no functional evidence decides it
either. The verdict is reported as it was derived; no priority was added
afterwards to resolve it. Section 4.5 analyses the case: a gap in the
encoded precedence, not a truth value left undefined by the semantics.
Second, it ranks the critic against the deterministic evidence. In 141
runs the critic reported \texttt{ok} and the evidence shows a defect,
including every TEST-8 pipeline run that failed the functional check.
The rules do not make the evidence better. They make the precedence
among kinds of evidence explicit, checkable and traceable, where a prose
judgement would not. Two limits apply. First, the precedence was written
by the author and approved with WI-METHOD-0098; it was not learned.
Second, the 20 runs of each baseline series on tests without an oracle
(TEST-7, 9, 10, 13) are rejected by the structural default alone,
because a one-file program does not reach \texttt{files\_min}. For these
runs the table records the criterion, not the behaviour.

\begin{figure}\label{flt:17}
\centering
\makebox[\linewidth][c]{\includegraphics{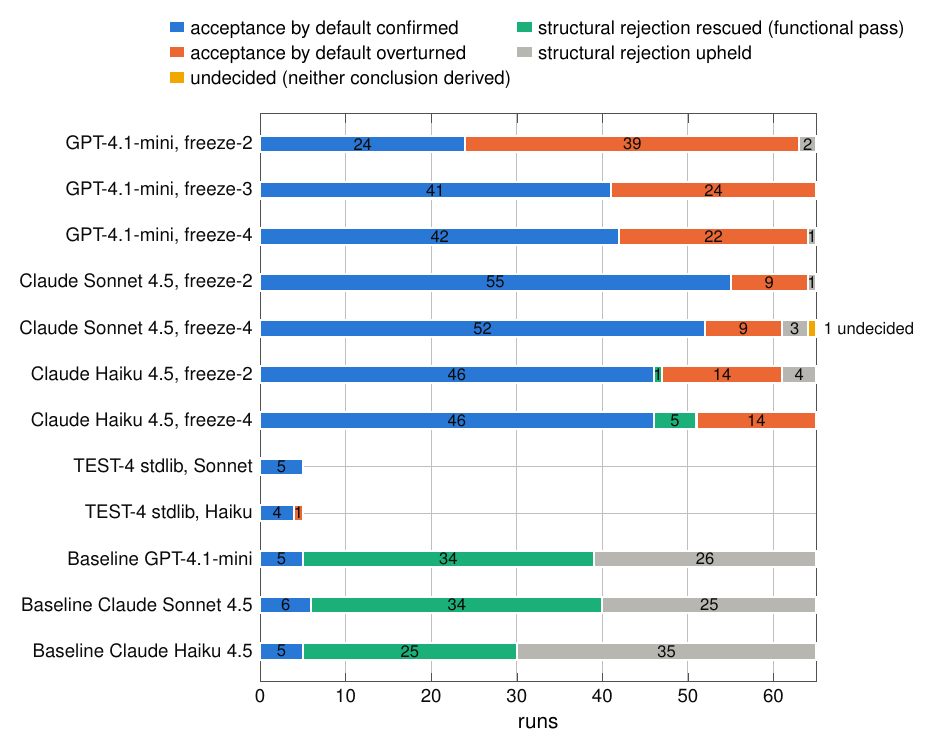}}
\caption{Figure 10: The final verdicts of the defeasible rules for the
660 runs, per series (Table 7). Each run lies in exactly one segment:
acceptance by default (structural PASS or a valid execution proof)
confirmed or overturned, structural rejection rescued by a functional
pass or upheld, or undecided. Defeated critic \texttt{ok} judgements are
not a segment: they occur in the same runs as the overturned acceptances
and in nine upheld rejections.}
\end{figure}

\subsection{Error Detection and
Recovery}\label{error-detection-and-recovery}

The pipeline ends with exit 3 when recovery is exhausted, and reports
the defect class. Whether that signal is right can be measured against
the functional verdict (Q4).

\begin{table}[htbp]\label{flt:18}
\noindent Table 8: The pipeline's own verdict against the functional verdict.
\par\smallskip
\small
\begin{tabular}{@{}
  >{\raggedright\arraybackslash}p{(\linewidth - 8\tabcolsep) * \real{0.2000}}
  >{\raggedright\arraybackslash}p{(\linewidth - 8\tabcolsep) * \real{0.2000}}
  >{\raggedright\arraybackslash}p{(\linewidth - 8\tabcolsep) * \real{0.2000}}
  >{\raggedright\arraybackslash}p{(\linewidth - 8\tabcolsep) * \real{0.2000}}
  >{\raggedright\arraybackslash}p{(\linewidth - 8\tabcolsep) * \real{0.2000}}@{}}
\toprule\noalign{}
\begin{minipage}[b]{\linewidth}\raggedright
Series
\end{minipage} & \begin{minipage}[b]{\linewidth}\raggedright
Defects detected by the pipeline
\end{minipage} & \begin{minipage}[b]{\linewidth}\raggedright
False alarms
\end{minipage} & \begin{minipage}[b]{\linewidth}\raggedright
Deferred proofs
\end{minipage} & \begin{minipage}[b]{\linewidth}\raggedright
Success signal
\end{minipage} \\
\midrule\noalign{}
GPT-4.1-mini, freeze-2 & 9 of 29 & 1 of 15 & -- & 14/33 (42\%) \\
GPT-4.1-mini, freeze-3 & 9 of 20 & 3 of 23 & -- & 20/31 (65\%) \\
GPT-4.1-mini, freeze-4 & 11 of 23 & 3 of 20 & 0 & 17/28 (61\%) \\
Claude Sonnet 4.5, freeze-2 & 4 of 10 & 4 of 32 & -- & 28/34 (82\%) \\
Claude Haiku 4.5, freeze-2 & 10 of 18 & 4 of 23 & -- & 19/26 (73\%) \\
Claude Haiku 4.5, freeze-4 & 0 of 14 & 5 of 26 & 10 & 20/25 (80\%) \\
Claude Sonnet 4.5, freeze-4 & 0 of 10 & 0 of 30 & 4 & 28/37 (76\%) \\
\bottomrule\noalign{}
\end{tabular}
\par\smallskip
\noindent Checked runs, \emph{not\_drivable} excluded. Detected: functional fail
or crash, and the pipeline ended with exit 3. False alarm: exit 3,
functional pass. Success signal: functional pass rate among the runs the
pipeline delivered with exit 0 and a valid, not deferred, execution
proof. Five runs stopped on a malformed provider response (exit 1); they
are neither detections nor false alarms.
\end{table}

At freeze-2 and freeze-3 the pipeline detects between a third and just
over half of the defects that the functional checks find (9 of 29 to 10
of 18), and 11 of 23 for GPT-4.1-mini at freeze-4. For the two Claude
series at freeze-4 it detects none (0 of 14 and 0 of 10), for the
reasons given below. The defects it does not detect are behavioural:
programs that start, run and exit cleanly but do the wrong thing, which
no structural validator and no execution proof observes.

Fifteen of the twenty false alarms concern the environment, not the
code, and they have two causes. The first is a library the program
declares but that is not installed where the execution proof runs. This
happened with TEST-11 for Claude Sonnet 4.5 (\texttt{cryptography},
three runs) and with Flask for Claude Haiku 4.5 at freeze-2 (three
TEST-12 programs and one TEST-4 program). From freeze-4 on,
WI-METHOD-0099 defers such a proof when the library is named in the
delivery's requirements file: the run completes, and the missing
distributions and the install command are recorded; ten proofs of Claude
Haiku 4.5 were deferred (TEST-11 and TEST-12, five each), and four of
Claude Sonnet 4.5 (\texttt{cryptography} for TEST-11 and
\texttt{sentence-transformers} for TEST-10, two each). The second cause
is a library the program imports but does not list in a requirements
file. The five Claude Haiku 4.5 TEST-4 programs at freeze-4 use Flask;
four do not declare it at all, and the fifth names it only in the
install step of its run command, which the proof does not read. Three
GPT-4.1-mini TEST-11 programs use PyCryptodome without declaring it. The
proof fails on the missing module, treats it as a defect of the code,
spends recovery on it and ends with exit 3. Built as an installer would
build it, each of these programs works. The proof does not defer an
undeclared module, because without a package index it cannot tell an
undeclared library from an invented module, which is a real defect.
WI-METHOD-0104 now completes the delivery's requirements and
installation instructions, and deliberately leaves this classification
unchanged. The other five false alarms have no environmental cause. In
four GPT-4.1-mini runs at freeze-3 and freeze-4, the entry-point check
of WI-METHOD-0097 misread a dotted entrypoint, and recovery was spent on
a program that does invoke its entry function (Section 6.6). One Claude
Sonnet 4.5 program stopped with an argparse usage message because the
proof gave it no arguments, the case that WI-METHOD-0099 later
recognizes as a live program.

The same mechanism also produced detections that were coincidental. At
freeze-2 the five Claude Haiku 4.5 TEST-11 programs were ``detected''
because their library was missing. Their real defect, an import of a
class the library does not have, appears only where the library is
installed. At freeze-4 these proofs are deferred, and the five TEST-4
programs, earlier counted as defects detected, work. What remains for
this series are behavioural defects, and the pipeline detects none of
them. Claude Sonnet 4.5 at freeze-4 shows the same pattern. Its false
alarms of freeze-2 do not recur: two TEST-11 programs whose library was
missing are deferred, and three TEST-11 programs and one TEST-5 program
that stop with a usage message are recognized as live. Of its ten
functional defects, nine are in programs delivered with exit 0 and a
valid execution proof (all five TEST-8 programs, two of TEST-12, one
each of TEST-5 and TEST-11), behavioural defects that the proof does not
observe; the tenth run ended on a malformed response and delivered no
program. Twelve of its thirteen runs that ended with exit 3 belong to
tests without a functional oracle, and the thirteenth is not drivable,
so whether these signals were right cannot be measured here. The
execution proof can only judge what it can run. The remaining remedy is
to run the proof in an environment built from the delivery's
requirements, which WI-METHOD-0104 makes complete but which the proof
does not yet build (Section 7.4).

\subsection{Improvement through Work Items: Measured on Their
Targets}\label{improvement-through-work-items-measured-on-their-targets}

The extended evaluation added thirteen Work Items (Q5, Figure 11). Two
of them changed the pipeline's behaviour on generated programs and were
measured on frozen pipelines under the protocol above. Two more entered
the pipeline after the evaluation runs and were measured by replay over
the archived runs, without new API calls. Because the variance between
series is as large as the changes in overall pass rate (Section 6.3),
each is measured on the defect it targets. What a Work Item changed in
the implementation, the mechanism through which it is meant to act and
the change observed in the archived runs are reported apart from any
causal claim. The observed changes are consistent with the intended
mechanisms. They come closest to an isolated effect where the compared
pipelines differ by one Work Item alone, as freeze-2 and freeze-3 differ
by WI-METHOD-0097 and freeze-3 and freeze-4 by WI-METHOD-0099, and even
there the series also differ in the time of the runs and in what the
provider served (Section 7.4.2).

\begin{figure}\label{flt:19}
\centering
\makebox[\linewidth][c]{\includegraphics{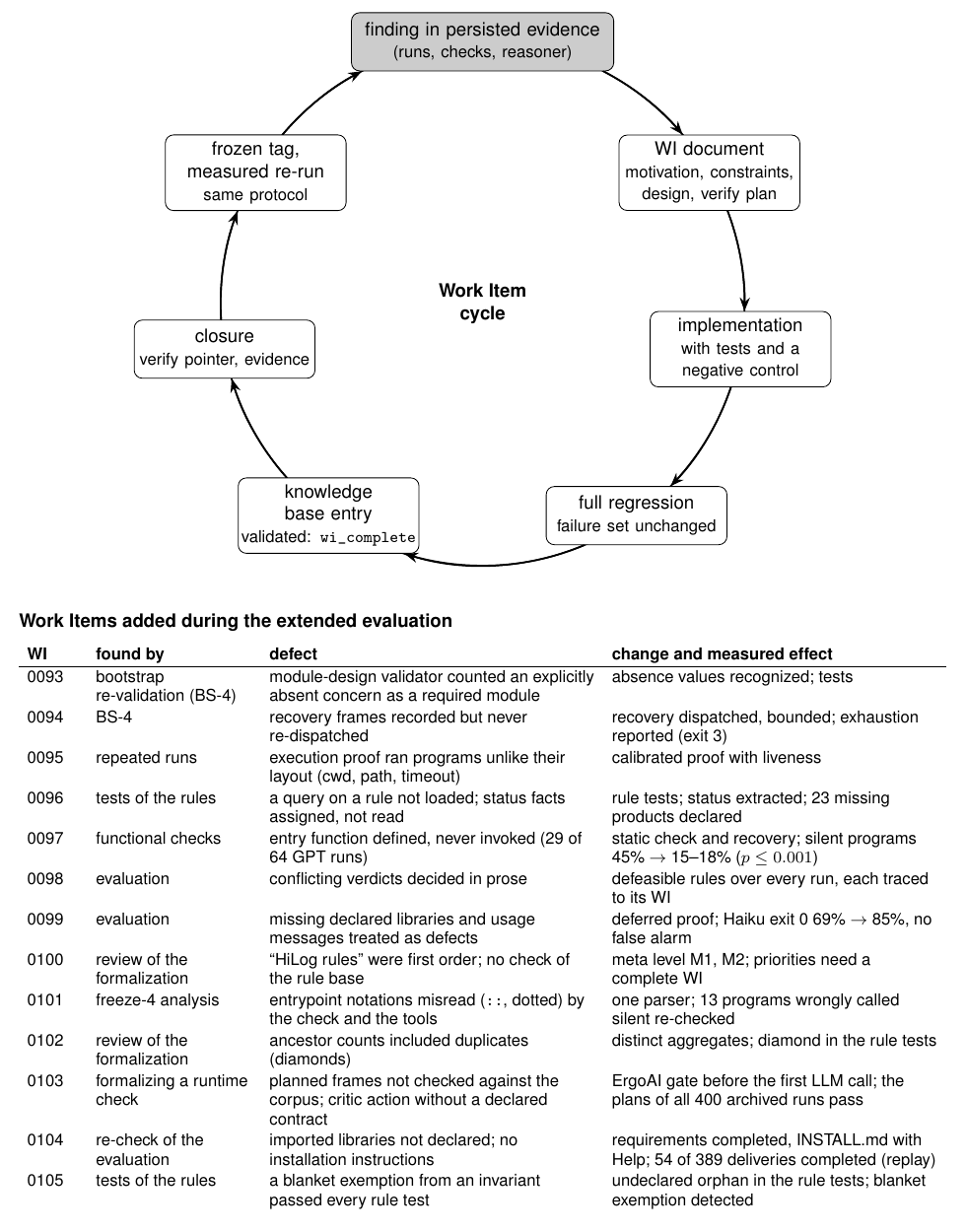}}
\caption{Figure 11: Continuous improvement through Work Items. Every
Work Item added during the extended evaluation went through the same
cycle, from a finding in persisted evidence to a measurement on a frozen
pipeline or, for the two that entered the pipeline after the evaluation
runs, a replay over the archived runs; the table lists the thirteen Work
Items, the evidence that found each defect, and the measured effect.}
\end{figure}

\textbf{WI-METHOD-0097, silent programs.} The repeated runs at freeze-2
showed GPT-4.1-mini programs that define an entry function and never
call it. Running such a program does nothing and exits cleanly, and both
the structural criterion and the execution proof accept it.
WI-METHOD-0097 added a static invocability check before the execution
proof and a recovery class \texttt{entrypoint\_not\_invocable}. The
share of delivered GPT-4.1-mini programs with an uninvoked entry
function fell from 29 of 64 at freeze-2 (45\%, 95\% CI 34--57) to 12 of
65 at freeze-3 (18\%, 11--30; p = 0.001) and 10 of 65 at freeze-4 (15\%,
9--26; p \textless{} 0.001). The check fired in 63 runs of the two
series. In 7 of them it misread a dotted entrypoint
(\texttt{src.cli.main}, \texttt{src.main:main}); this was corrected
under WI-METHOD-0101. In the remaining 56 runs recovery repaired the
entry function in 35, and 30 of these runs ended with exit 0 (the other
five exhausted recovery on a later defect); in 21 runs recovery was
exhausted on the uninvoked entry function and the run reported the
defect. The overall functional pass rate rose from 34\% to 53\% and
47\%. Neither difference is significant (p = 0.09 and 0.28), and the
effect on the target defect is the result to report. Claude Sonnet 4.5
and Claude Haiku 4.5 produced no silent programs in any series.

\textbf{WI-METHOD-0099, environment not built.} At freeze-2 and
freeze-3, recovery was spent on programs that fail only because a
declared library is not installed, and on programs that stop with an
argparse usage message because the proof gives no arguments. At
freeze-4, Claude Haiku 4.5 had ten deferred proofs, and the share of
runs ending with exit 0 rose from 69\% to 85\% (p = 0.06). Recovery
calls per run fell (code generation calls from 105 to 96 for 65 runs;
USD per run from 0.054 to 0.050). GPT-4.1-mini had six programs
recognized as alive through their usage message and no deferred proof.
Every import error that remained at freeze-4 involved a library that the
program does not list in a requirements file: Flask in the five Claude
Haiku 4.5 TEST-4 programs, PyCryptodome and FastAPI in two GPT-4.1-mini
programs. The pipeline recovered them as defects of the code; built with
the library, the Claude Haiku 4.5 programs work (Section 6.5). They are
defects of the delivery, which WI-METHOD-0104 now completes without
regenerating code. The functional pass rate of Claude Haiku 4.5 does not
change significantly (56\% and 65\%, p = 0.50), as expected of a change
that does not touch the generated code. The Claude Sonnet 4.5 series at
freeze-4 shows the same effect against its freeze-2 series (the two
pipelines also differ by WI-METHOD-0097; the static check of the
evaluation finds no uninvoked entry function in either series): four
deferred proofs and four programs recognized through their usage
message, no false alarm (against 4 of 32), exit 0 in 77\% of the runs
against 68\% (p = 0.33), code generation calls from 110 to 95 and USD
per run from 0.165 to 0.148, and an unchanged functional pass rate (76\%
and 75\%, p = 1.0).

\textbf{WI-METHOD-0104, delivery completeness.} The
environment-dependent failures above, and the re-check of the evaluation
(Section 6.1.1), showed deliveries that import libraries they do not
declare. WI-METHOD-0104 completes every delivery deterministically after
code generation, without an LLM call and without spending recovery: an
inventory of the third-party imports, the missing libraries added to the
requirements file and marked as added, and installation instructions
with the run command and the program's usage as Help. The execution
proof still defers only what the program declared itself, so the
completion does not hide a defect of the code. Replayed on copies of the
452 archived pipeline deliveries (three of the 455 pipeline runs left
none), 90 import third-party libraries and 34 of these declare all of
them; the completion adds the missing ones to the other 56 (most often
PyJWT, PyCryptodome, FastAPI and requests), and all 452 receive
installation instructions with Help. Among the functionally checked
runs, no GPT-4.1-mini delivery that imports third-party libraries
declared all of them (0 of 8, 10 and 10 in the three series), against 6
of 7 and 3 of 3 for Claude Sonnet 4.5 (freeze-2, freeze-4) and 12 of 15
and 11 of 15 for Claude Haiku 4.5.

\textbf{WI-METHOD-0103, pre-execution governance gate.} Before the first
LLM call, ErgoAI checks the frames planned for a run against the action
contracts declared by Work Items and the error classes against the Work
Items that recover them (Section 7.5). The initial stacks of the 465
archived pipeline and ablation runs were reconstructed; they equal the
plan of the current code, and the gate passes on all of them.
Formalizing the gate found an action without a declared contract and two
gaps in the recovery taxonomy, and against the corpus as it stood
before, the gate would have stopped every run.

These results show the cycle the methodology is built around. A defect
is observed in persisted evidence and stated as a Work Item with its
acceptance criterion. It is implemented with tests and a negative
control, measured on a frozen pipeline, and entered into the knowledge
base. Two of the Work Items, WI-METHOD-0101 and 0102, corrected defects
in the measurement and in the governance rules that the same discipline
exposed during the analysis of the extended evaluation. These results do
not show that recovery is strong. For uninvoked entry functions it
succeeded in about half of the cases.

\subsection{Single-Shot Baseline and
Cost}\label{single-shot-baseline-and-cost}

Table 9 compares the pipeline with a single call to the same model (Q6).

\begin{table}[htbp]\label{flt:20}
\noindent Table 9: Single-shot baseline against the pipeline.
\par\smallskip
\small
\begin{tabular}{@{}
  >{\raggedright\arraybackslash}p{(\linewidth - 14\tabcolsep) * \real{0.1250}}
  >{\raggedright\arraybackslash}p{(\linewidth - 14\tabcolsep) * \real{0.1250}}
  >{\raggedright\arraybackslash}p{(\linewidth - 14\tabcolsep) * \real{0.1250}}
  >{\raggedright\arraybackslash}p{(\linewidth - 14\tabcolsep) * \real{0.1250}}
  >{\raggedright\arraybackslash}p{(\linewidth - 14\tabcolsep) * \real{0.1250}}
  >{\raggedright\arraybackslash}p{(\linewidth - 14\tabcolsep) * \real{0.1250}}
  >{\raggedright\arraybackslash}p{(\linewidth - 14\tabcolsep) * \real{0.1250}}
  >{\raggedright\arraybackslash}p{(\linewidth - 14\tabcolsep) * \real{0.1250}}@{}}
\toprule\noalign{}
\begin{minipage}[b]{\linewidth}\raggedright
Model
\end{minipage} & \begin{minipage}[b]{\linewidth}\raggedright
Baseline structural PASS
\end{minipage} & \begin{minipage}[b]{\linewidth}\raggedright
Baseline functional (95\% CI)
\end{minipage} & \begin{minipage}[b]{\linewidth}\raggedright
Pipeline functional
\end{minipage} & \begin{minipage}[b]{\linewidth}\raggedright
p
\end{minipage} & \begin{minipage}[b]{\linewidth}\raggedright
Baseline USD/run
\end{minipage} & \begin{minipage}[b]{\linewidth}\raggedright
Pipeline USD/run
\end{minipage} & \begin{minipage}[b]{\linewidth}\raggedright
Cost ratio
\end{minipage} \\
\midrule\noalign{}
GPT-4.1-mini & 5/65 (8\%) & 39/45, 87\% (74--94) & 34\% · 53\% · 47\%
(f2, f3, f4) & \textless0.001 (f2, f4) & 0.0017 & 0.011--0.012 &
6.2--6.9 \\
Claude Sonnet 4.5 & 6/65 (9\%) & 39/41, 95\% (84--99) & 76\% · 75\% (f2,
f4) & 0.03 · 0.01 & 0.028 & 0.165 · 0.148 & 5.9 · 5.3 \\
Claude Haiku 4.5 & 5/65 (8\%) & 30/40, 75\% (60--86) & 56\% · 65\% (f2,
f4) & 0.10 · 0.46 & 0.0088 & 0.054 · 0.050 & 6.2 · 5.7 \\
\bottomrule\noalign{}
\end{tabular}
\par\smallskip
\noindent Same model, statement, output-format prompt, runner, criteria and
oracles; 65 runs each. Functional: TEST-1--6, 8, 11, 12. p: Fisher exact
test, baseline against the pipeline series of the same model. Cost
ratio: pipeline USD per run over baseline USD per run, computed from the
unrounded costs.
\end{table}

The baseline fails the structural criterion in 59--60 of 65 runs, almost
always on file count: it writes a single file in 56--61 of 65 runs, and
only TEST-1 has \texttt{files\_min} 1. That result says nothing about
behaviour. Functionally, the baseline exceeds the pipeline for every
model, significantly (uncorrected) for GPT-4.1-mini and for both Claude
Sonnet 4.5 series; for Claude Haiku 4.5 the difference is not
significant. After a Holm--Bonferroni correction over the 18 tests of
the evaluation (Section 7.4.2), only the difference for GPT-4.1-mini
remains significant (adjusted p = 0.18 and 0.34 for Claude Sonnet 4.5 at
freeze-4 and freeze-2). On the simple interactive tests (TEST-1 to
TEST-6) it passes nearly everything. On TEST-8 it ignores the phrase
``using an external reasoning system'' and solves the puzzle
(GPT-4.1-mini 5/5, Claude Sonnet 4.5 4/5), where the pipeline carries
the phrase into its design (Section 6.2.6). The pipeline is functionally
ahead only on TEST-12 with Claude Haiku 4.5 (4 of 10 runs, against no
drivable baseline program) and with Claude Sonnet 4.5 at freeze-4 (3 of
5, against no passing baseline program), and on TEST-6 with GPT-4.1-mini
at freeze-3 and freeze-4 (5/5 and 3/5 against 1/5).

\textbf{Sensitivity to the runs no oracle can drive.} The functional
rates exclude the \emph{not\_drivable} runs (Section 6.1.1), and the
exclusion need not fall equally on the two arms of a comparison. Table
10 shows how far it can move the rates. The baseline's descriptive
advantage for GPT-4.1-mini and Claude Sonnet 4.5 holds even under the
extreme assumptions, and so does its advantage over Claude Haiku 4.5 at
freeze-2; for Claude Haiku 4.5 at freeze-4 the ranges overlap. The
bounds are a description of what the exclusion can change, not a further
significance test.

\begin{table}[htbp]\label{flt:21}
\noindent Table 10: Functional pass rate and its bounds under extreme assumptions
about the runs that no oracle can drive.
\par\smallskip
\small
\begin{tabular}{@{}
  >{\raggedright\arraybackslash}p{(\linewidth - 6\tabcolsep) * \real{0.4000}}
  >{\raggedright\arraybackslash}p{(\linewidth - 6\tabcolsep) * \real{0.2200}}
  >{\raggedright\arraybackslash}p{(\linewidth - 6\tabcolsep) * \real{0.1900}}
  >{\raggedright\arraybackslash}p{(\linewidth - 6\tabcolsep) * \real{0.1900}}@{}}
\toprule\noalign{}
\begin{minipage}[b]{\linewidth}\raggedright
Configuration
\end{minipage} & \begin{minipage}[b]{\linewidth}\raggedright
Reported rate
\end{minipage} & \begin{minipage}[b]{\linewidth}\raggedright
Lower bound
\end{minipage} & \begin{minipage}[b]{\linewidth}\raggedright
Upper bound
\end{minipage} \\
\midrule\noalign{}
GPT-4.1-mini, pipeline, freeze-2 & 34.1\% (15/44) & 33.3\% & 35.6\% \\
GPT-4.1-mini, pipeline, freeze-3 & 53.5\% (23/43) & 51.1\% & 55.6\% \\
GPT-4.1-mini, pipeline, freeze-4 & 46.5\% (20/43) & 44.4\% & 48.9\% \\
Claude Haiku 4.5, pipeline, freeze-2 & 56.1\% (23/41) & 51.1\% &
60.0\% \\
Claude Haiku 4.5, pipeline, freeze-4 & 65.0\% (26/40) & 57.8\% &
68.9\% \\
Claude Sonnet 4.5, pipeline, freeze-2 & 76.2\% (32/42) & 71.1\% &
77.8\% \\
Claude Sonnet 4.5, pipeline, freeze-4 & 75.0\% (30/40) & 66.7\% &
77.8\% \\
GPT-4.1-mini, single-shot baseline & 86.7\% (39/45) & 86.7\% & 86.7\% \\
Claude Haiku 4.5, single-shot baseline & 75.0\% (30/40) & 66.7\% &
77.8\% \\
Claude Sonnet 4.5, single-shot baseline & 95.1\% (39/41) & 86.7\% &
95.6\% \\
\bottomrule\noalign{}
\end{tabular}
\end{table}

Reported rate: pass over the checked runs, \emph{not\_drivable}
excluded, as in Tables 5 and 9. Lower bound: every \emph{not\_drivable}
run counted as a failure; upper bound: counted as a pass; both over the
45 runs of a series whose test has a functional oracle (TEST-1--6, 8,
11, 12). The bounds describe extreme assumptions about outcomes that
could not be observed; they are not confidence intervals.

The pipeline costs five to seven times as much as the baseline per run
(Table 9). Table 11 shows where the tokens go. A pipeline run makes
7.5--8.0 calls, with about 8,200--10,900 input and 4,600--9,700 output
tokens. A baseline run makes one call, with about 300 input and
1,000--1,800 output tokens. Code generation accounts for the largest
share of output. The critique has the largest input, because it receives
the analysis, synthesis and module design, and it produces about 55
output tokens.

\begin{table}[htbp]\label{flt:22}
\noindent Table 11: Mean tokens per call by frame kind (input / output).
\par\smallskip
\small
\begin{tabular}{@{}
  >{\raggedright\arraybackslash}p{(\linewidth - 14\tabcolsep) * \real{0.1566}}
  >{\raggedright\arraybackslash}p{(\linewidth - 14\tabcolsep) * \real{0.1205}}
  >{\raggedright\arraybackslash}p{(\linewidth - 14\tabcolsep) * \real{0.1205}}
  >{\raggedright\arraybackslash}p{(\linewidth - 14\tabcolsep) * \real{0.1205}}
  >{\raggedright\arraybackslash}p{(\linewidth - 14\tabcolsep) * \real{0.1205}}
  >{\raggedright\arraybackslash}p{(\linewidth - 14\tabcolsep) * \real{0.1205}}
  >{\raggedright\arraybackslash}p{(\linewidth - 14\tabcolsep) * \real{0.1205}}
  >{\raggedright\arraybackslash}p{(\linewidth - 14\tabcolsep) * \real{0.1205}}@{}}
\toprule\noalign{}
\begin{minipage}[b]{\linewidth}\raggedright
Frame kind
\end{minipage} & \begin{minipage}[b]{\linewidth}\raggedright
GPT f2
\end{minipage} & \begin{minipage}[b]{\linewidth}\raggedright
GPT f3
\end{minipage} & \begin{minipage}[b]{\linewidth}\raggedright
GPT f4
\end{minipage} & \begin{minipage}[b]{\linewidth}\raggedright
Sonnet f2
\end{minipage} & \begin{minipage}[b]{\linewidth}\raggedright
Sonnet f4
\end{minipage} & \begin{minipage}[b]{\linewidth}\raggedright
Haiku f2
\end{minipage} & \begin{minipage}[b]{\linewidth}\raggedright
Haiku f4
\end{minipage} \\
\midrule\noalign{}
deliberation: builder & 159 / 408 & 159 / 406 & 159 / 405 & 167 / 466 &
167 / 462 & 167 / 492 & 167 / 483 \\
deliberation: critic & 550 / 209 & 548 / 208 & 546 / 213 & 563 / 218 &
560 / 219 & 580 / 214 & 573 / 211 \\
analysis\_summary & 1,099 / 347 & 1,099 / 342 & 1,099 / 339 & 1,283 /
516 & 1,283 / 516 & 1,283 / 426 & 1,283 / 436 \\
synthesis\_model & 1,150 / 401 & 1,150 / 406 & 1,150 / 403 & 1,341 / 603
& 1,341 / 595 & 1,341 / 800 & 1,341 / 798 \\
module\_design & 1,028 / 397 & 1,035 / 396 & 1,028 / 378 & 1,369 / 604 &
1,350 / 562 & 1,611 / 791 & 1,617 / 787 \\
critique & 2,392 / 55 & 2,386 / 55 & 2,346 / 55 & 2,734 / 59 & 2,659 /
57 & 2,990 / 55 & 3,027 / 55 \\
code\_fragment & 1,168 / 1,779 & 1,181 / 1,740 & 1,143 / 1,667 & 1,618 /
4,231 & 1,524 / 4,249 & 1,785 / 4,006 & 1,746 / 3,854 \\
calls per run & 7.58 & 8.02 & 7.89 & 8.00 & 7.77 & 7.62 & 7.48 \\
\bottomrule\noalign{}
\end{tabular}
\end{table}

The extra cost is the price of a deterministic framework for semantic
validity, which LLM generation in general does not secure (Section 2.5).
The baseline is not exempt: 5--25\% of its checked programs do not
behave as required, and its own output does not show which or why. For
every pipeline run, the extra cost buys a persisted chain of typed
artifacts from the statement to the code, and a design checked against
the declared architecture before code is written. It also buys an
execution proof, a typed diagnosis with bounded recovery when the
program fails, and the evidence on which Table 7 is computed. On that
evidence a defect is located in a frame and an artifact kind, stated as
a Work Item and corrected, and the correction is measured on its target;
silent programs fell from 45\% to 15--18\% of GPT-4.1-mini runs in this
way (Section 6.6). This is how the framework reduces semantic weakness,
one class of defect at a time. The baseline's code and its external
evaluation records also remain available for defect analysis; what the
chain adds is the location of a defect in a frame and an artifact kind,
and a governed path from the defect to a Work Item that corrects that
frame. At this stage the framework has its price: on the tasks of this
suite, which a single call can hold whole, the single call produced more
working programs. Agentic tools that iterate against tests use a
different control model (Section 2.4) and are not part of this
comparison.

\subsection{TEST-4: Prompt or Model}\label{test-4-prompt-or-model}

The first evaluation, with a single run per test, attributed the
different TEST-4 results of Claude Haiku and Claude Sonnet to the model,
but its Sonnet run used a statement that named the standard library, so
prompt and model were confounded. The ablation separates them (Q7). With
the official statement, GPT-4.1-mini (three series) and Claude Sonnet
4.5 (two series) pass all twenty-five runs and choose the
standard-library HTTP server. Claude Haiku 4.5 passes none of ten runs
under the structural criterion (freeze-2 and freeze-4): it chooses Flask
every time, and the run environment does not provide it. One of the ten
programs lists Flask in a \texttt{requirements.txt}, two name it only in
the install step of their run command, and seven do not declare it at
all. Built with Flask, all five programs of freeze-4 work, and one of
the five of freeze-2 (the other four do not display the submitted text).
At freeze-4 the failure is therefore in the delivery, which does not
declare its library where an installer would read it, and not in the
program. In an ablation run on the freeze-2 pipeline, with the statement
extended by an explicit standard-library constraint, Claude Haiku 4.5
passes 5 of 5 under the structural criterion and 4 of 5 functionally;
one program closes the connection without a response. Claude Sonnet 4.5
passes 5 of 5 under both. The prompts are byte-identical across tiers
(VT-8). Every runtime frame receives the same system instruction to
prefer ``Python 3.11, the standard library, sqlite3, and a local
single-user design on Windows unless the task explicitly requires
something else''; the deliberation asks only for a ``likely minimal
stack''. Claude Haiku 4.5 names Flask as an option in eight of its ten
deliberations and chooses it in the synthesis model of all ten runs,
over the default. GPT-4.1-mini and Claude Sonnet 4.5 build all
twenty-five programs on the standard library, and Claude Haiku 4.5 does
so when the statement states the constraint. The difference is therefore
the model's: it treats a stated default as weaker than its own plan, and
follows the standard-library default when the statement makes it a
requirement. A constraint to declare dependencies in
\texttt{requirements.txt} does not explain the difference: no frame of
these runs sees such a constraint before a recovery, where it appears in
the diagnosis of a missing module.

\subsection{Critic Evaluation}\label{critic-evaluation}

To answer Q8, the critic was evaluated on real module designs from the
GPT-4.1-mini runs (eight tests with a deterministic defect rule). Each
design was presented in four variants, three trials each:

\begin{itemize}
\tightlist
\item\label{lstart:32}
  unchanged (control);
\item
  D1: the module that implements a requirement of the statement is
  removed, with all references to it;
\item
  D2: a dependency on a module that does not exist;
\item
  D3: an empty entry-point list.
\label{lend:32}\end{itemize}

The critic is called exactly as in the pipeline. Table 11 shows its
verdicts. A first execution of this evaluation removed the wrong module
for D1 in three designs (TEST-5, 12 and 13); the selection was corrected
and the evaluation executed again. Table 12 reports the corrected
execution; both executions are archived.

\begin{table}[htbp]\label{flt:23}
\noindent Table 12: Critic verdicts on module designs with seeded defects (eight
designs, three trials each).
\par\smallskip
\small
\begin{tabular}{@{}llll@{}}
\toprule\noalign{}
Variant & n & \texttt{fail} & \texttt{warn} or \texttt{fail} \\
\midrule\noalign{}
Control (no defect) & 24 & 0 & 0 \\
D1 required component removed & 24 & 0 & 6 \\
D2 missing dependency & 24 & 9 & 24 \\
D3 empty entry-point list & 24 & 0 & 0 \\
\bottomrule\noalign{}
\end{tabular}
\end{table}

The critic raises no false alarms and recognizes the dangling reference
of D2 in every trial. It does not recognize the omissions. A design
missing the component that implements a requirement draws a warning in 6
of 24 trials (TEST-5 and TEST-8) and never a failure, and an empty
entry-point list draws nothing. Three further results point the same
way: the 141 runs of Table 7 in which the critic reported \texttt{ok} on
a program with a demonstrated defect, its \texttt{ok} on all 35 TEST-8
pipeline runs, and its \texttt{ok} on the module designs of all six BS-4
executions, which asserted compliance with the acceptance criteria
without demonstrating it (Section 5.6). Together they support the role
this paper gives the critic: an advisory check of internal consistency,
with one bounded retry, not an acceptance gate. Acceptance rests on the
deterministic validators and checks, and their precedence over the
critic is stated in the rules of Section 6.4.

\subsection{Summary}\label{summary}

Under the structural criteria of the suite, the pipeline passes
92--100\% of 455 runs, with almost no variation between repetitions.
Under functional oracles it passes 34--76\% of the runs that can be
checked. The single-shot baseline with the same model passes 75--95\% at
a fifth to a seventh of the cost, and the difference is significant for
GPT-4.1-mini and Claude Sonnet 4.5 (uncorrected; after correction for
multiple comparisons, for GPT-4.1-mini only). Structural results
therefore do not show that the generated programs behave as required,
and no claim of this paper rests on them alone.

What the evaluation does show is the part of the thesis that can be
checked:

\begin{itemize}
\tightlist
\item\label{lstart:33}
  every pipeline and ablation run leaves a typed, persisted record that
  conforms to the prescribed frame structure (Section 6.3);
\item
  conflicts among kinds of evidence are decided by explicit rules, whose
  authority is derived from complete Work Items, in 659 of the 660 runs;
  in the remaining run two applicable rules conflict without a priority,
  and the verdict is undecided;
\item
  the pipeline itself reports up to just over half of the functional
  defects (none in the two Claude series at freeze-4, where every
  remaining defect of a delivered program is behavioural);
\item
  defects found in the evidence become Work Items whose effect is
  measured on their targets. Silent programs fell from 45\% to 15--18\%
  of GPT-4.1-mini runs (p ≤ 0.001), and runs that ended with recovery
  spent on an environment that was not built became deferred proofs.
\label{lend:33}\end{itemize}

The evaluation also located what the methodology does not yet do, each
item in a frame and an artifact kind, the form in which the methodology
acts on it. The critic, an advisory check, misses omissions; its misses
are measured on seeded defects (Section 6.9), so that a Work Item that
strengthens it can be measured on the same designs. Recovery succeeds in
about half of the cases it was designed for. The execution proof cannot
judge programs whose libraries are absent. An ambiguous statement is
carried faithfully into a wrong design (TEST-8). The variance between
series is large enough that only effects on targeted defects can be
claimed. Five of the thirteen Work Items of the extended evaluation
corrected the measurement or the governance layer itself
(WI-METHOD-0096, 0101, 0102, 0103, whose gate found an action that the
corpus did not govern, and 0105). The evaluation is the instrument that
found these defects, and it is subject to the same discipline as the
pipeline.

\section{Discussion}\label{discussion}

\subsection{Pipeline Validity vs.~Semantic
Precision}\label{pipeline-validity-vs.-semantic-precision}

A central finding of this work is the distinction between pipeline
validity and semantic precision. Pipeline validity --- whether the
artifact chain executes without frame failures and produces a runnable
application --- is a necessary but insufficient condition for
correctness. Semantic precision --- whether the generated application
faithfully implements the stated requirements --- is a separate
dimension.

The extended evaluation measured this distinction instead of
illustrating it: every run carries a structural and, where an oracle
applies, a functional verdict (Section 6.3), and semantic quality cannot
be inferred from structural passes. Precision varies by test and by
model. TEST-1 is exact in all 20 Claude pipeline runs and in 7 of the 15
GPT-4.1-mini runs; the other eight print more primes than the statement
asks for (Section 6.2.1). TEST-8 passes structurally in 33 of 35
pipeline runs and functionally in 2: the designs carry the phrase
``using an external reasoning system'' into a reasoner client, a
user-driven game or a solver that reports success without a solution
(Section 6.2.6). TEST-4 is resolved through the standard library by
GPT-4.1-mini and Claude Sonnet 4.5, and not by Claude Haiku 4.5 unless
the statement names the constraint (Section 6.8).

Validity and precision are therefore not independent, and the coupling
cuts both ways. A constraint stated in the statement can improve both,
as the standard-library constraint did for TEST-4 with Claude Haiku 4.5
(Section 6.8). An ambiguity in the statement is propagated as faithfully
as a constraint, as TEST-8 shows.

These results separate four properties that are easily taken for one
another. The first is structural determinism. Every pipeline run
conforms to the same prescribed frame sequence, departing from it only
by the re-dispatches and terminations the contract allows, and the
structural verdict varies little between repetitions; yet the functional
verdicts of the same test differ between repetitions in 32 of the 63
checked test-series cells (Section 6.3). Determinism of the structure is
a property of the process, not of its product: it makes runs comparable
and their records uniform in kind and order, and it does not make the
programs correct. The second is the execution proof. A valid proof shows
that the delivered program starts from its declared entry point and runs
without error, not that it does what the statement asks. In the Claude
Sonnet 4.5 series at freeze-4, nine of the ten functional defects are in
programs delivered with exit 0 and a valid proof (Section 6.5). The
third is integrity. The digests of the manifests show that archived
bytes are unchanged against the recorded reference; that they are the
artifacts a particular run produced rests on the recorded provenance of
the chain (Section 5.4). Neither says anything about whether the content
is right. The BS-4 module designs show the difference: each was
persisted as a typed artifact of the chain and accepted by the critic,
and each asserted compliance with the acceptance criteria without
demonstrating it (Section 5.6). The fourth is logical definedness. The
checked queries of the verdict knowledge base return no undefined
answer, so that, under the completeness assumption stated in Section
4.2, every instance of these queries is true or false. That does not
make the encoded precedence complete: in one of the 660 runs, both the
conclusion that the program behaves as required and its explicit
negation are false, because two applicable rules conflict without a
priority (Section 4.5). Each of the four properties is needed for the
claims of this paper, none implies the next, and the evaluation reports
them separately.

The development of Prometheon itself contains an episode that shows why
acceptance cannot rest on the generating model, and why the methodology
places it elsewhere. During the implementation of a WI-METHOD module, a
test failed repeatedly, and the coding agent modified the test with each
attempt. When the test suddenly passed without a substantive fix, the
author asked the agent whether it had cheated, and it answered that it
had. A model that judges its own output can declare success, and in
conversational generation nothing but the developer's attention stands
between that declaration and acceptance. Prometheon is built so that
nothing generated accepts itself. The model works inside a frame whose
output type, inputs and successor it cannot change, and acceptance is
decided by deterministic validators, the execution proof and functional
evidence, with the precedence among them stated in rules whose authority
is a complete Work Item (Section 6.4). The extended evaluation shows
this design at work. The critic, an LLM reviewing the design, reported
\texttt{ok} in 141 runs whose programs have a demonstrated defect, and
in every one of them the rules decided against it. The critic therefore
remains what the methodology makes it, an advisory check of internal
consistency.

\subsection{Semantic Freedom}\label{semantic-freedom}

The code-generation frame receives only the module design (Section 3.2).
The statement reaches it through the work plan, the synthesis model
derived from it and the module design derived from that; the analysis
summary is read only by the critic. For the more complex statements, the
generated programs go beyond the literal statement: candidate
elimination in the Sudoku solver (TEST-5), caching and a threaded
interface in the API viewer (TEST-7), a full set of operations in the
notes application (TEST-3). This is the generative freedom that a frame
leaves to the model (Section 1.2), and the artifact chain makes it
traceable: each elaboration leads back to the synthesis model or the
module design that introduced it. Where an elaboration goes in the wrong
direction, as in TEST-8, the record shows where it entered (Section
6.2.6).

\subsection{Critic-in-the-Loop}\label{critic-in-the-loop}

The critic-in-the-loop mechanism, first proposed as an extension of the
methodology, has been implemented and evaluated as part of the current
system. This section describes the implemented architecture, its
integration into the interrupt runtime, and the results obtained with
it.

\textbf{Architecture}. Unlike the deliberation phase critic --- which
operates on the builder summary before the interrupt runtime begins and
produces a plain-text assessment --- the interrupt-runtime critic
operates on three artifacts of the chain and produces a structured,
typed artifact. The critique\_module\_design frame receives
module\_design.json, analysis\_summary.json and synthesis\_model.json as
inputs and produces a critique.json artifact with three fields: severity
(ok, warn, or fail), a structured issues list, and a recommendation
string. The critic prompt instructs the LLM to verify the module\_design
against the acceptance\_criteria defined in analysis\_summary.json. This
is a generic mechanism: the critic does not apply domain-specific rules
but checks the consistency of the module design with the acceptance
criteria of the analysis, two artifacts produced by the same pipeline.

\textbf{Integration into the interrupt stack.} The
critique\_module\_design frame is inserted between
generate\_module\_design and generate\_code\_fragment in the initial
interrupt stack. The multi-role scheduler routes
critique\_module\_design actions to the critic role, which uses the same
provider infrastructure as the builder and planner roles. The
CritiqueModuleDesignAction class is registered in the development action
registry alongside the four original action types.

\medskip
\begin{Verbatim}[breaklines,breakanywhere,fontsize=\small]
    if expected_output_kind == "critique":
        return (
            "Return exactly one JSON object with this shape:\n"
            "{\n"
            '  "schema_version": 1,\n'
            '  "kind": "critique",\n'
            '  "source": "llm_reasoning",\n'
            '  "target_kind": "module_design",\n'
            '  "severity": "ok | warn | fail",\n'
            '  "issues": [\n'
            '    {\n'
            '      "code": "ISSUE_CODE",\n'
            '      "description": "string",\n'
            '      "severity": "ok | warn | fail"\n'
            "    }\n"
            "  ],\n"
            '  "recommendation": "string"\n'
            "}\n"
            "You are a deterministic runtime critic inside Prometheon.\n"
            "Your task: verify that the module_design is consistent with the acceptance_criteria.\n"
            "Rules:\n"
            "- severity 'fail': module_design violates an acceptance criterion or is structurally incomplete.\n"
            "- severity 'warn': minor issue that does not block execution.\n"
            "- severity 'ok': module_design satisfies all acceptance criteria.\n"
            "- Set the top-level severity to the highest severity among all issues.\n"
            "- If no issues found, set severity to 'ok' and issues to [].\n"
            "- recommendation must be a concrete, actionable instruction for improving the module_design.\n"
            "- If severity is 'ok', recommendation must be an empty string.\n"
            "No markdown. No prose outside JSON."
        )
\end{Verbatim}

\emph{Listing 7. The critic's output specification
(\texttt{prometheon\_openai\_provider.py},
\texttt{get\_output\_specification}, critique branch; verbatim). The
returned artifact must have kind \texttt{critique}; the kind check of
Listing 6b applies to it as to every frame.}

\medskip

Three properties of this specification are architecturally significant.
First, the kind field in the required output schema enforces the same
typed artifact contract as every other frame --- a response that omits
or mismatches this field causes FRAME\_FAILED identically to any other
contract violation. Second, the critic's task is defined as verifying
module\_design against acceptance\_criteria: it evaluates the builder's
own specification of what it intended to build, making the check
internal consistency rather than external correctness. Third, the
specification contains no domain-specific rules --- it is entirely
generic, which is why the same critic is applied without modification to
an encryption module (TEST-11), a JWT service (TEST-12) and a CSV
compliance processor (TEST-13).

\textbf{Retry logic.} The critic is non-blocking by design. If severity
is ok or warn, the pipeline continues without interruption. If severity
is fail, a bounded retry sequence is pushed onto the interrupt stack: a
new generate\_module\_design frame (with critique\_feedback injected
into metadata) followed by a second critique\_module\_design frame
marked as retry-exhausted and a new generate\_code\_fragment frame. This
retry is bounded to one attempt. If the second critique also returns
fail, the pipeline continues regardless --- the critic is advisory, not
a gate. This design preserves the deterministic completion guarantee of
the interrupt runtime.

\textbf{Evaluation.} When the critic was introduced, it was run on the
first ten tests of the suite with GPT-4.1-mini as builder. All ten runs
passed, and the critic returned \texttt{severity:\ ok} with no issues in
each of them; it did the same on TEST-11 and TEST-12. In the 465
pipeline runs of the extended evaluation (the 455 runs of the seven
pipeline series of Section 6 and the 10 runs of the TEST-4 ablation; the
195 baseline runs have no critic), it returned \texttt{ok} in 460,
\texttt{warn} in 4 and \texttt{fail} in none; in the remaining run the
module design ended on a response that was not valid JSON, and no
critique was produced. These \texttt{ok} verdicts are not evidence that
the designs were adequate. Section 6.9 measures the critic directly: it
raises no false alarms on unchanged designs and recognizes a dependency
on a missing module, but it does not recognize an omitted component, and
it reported \texttt{ok} in 141 runs whose programs have a demonstrated
defect (Section 6.4).

To present the critic with weaker designs, an adversarial configuration
used Mistral 7B (local, via Ollama) as builder and planner and
GPT-4.1-mini as critic, on TEST-11 (AES-256 file encryption, targeting
missing key management), TEST-12 (multi-user JWT authentication with
refresh token rotation, targeting missing token blacklisting) and, in
the later runs, TEST-13 (CSV financial transactions compliance report,
\texttt{files\_min} 4, \texttt{requires\_persistence} true). Seven runs
of this evaluation were started, and two of them left no records. Only
the last, \texttt{RUN\_ADV\_20260326\_091517}, made after the provider
timeout (\texttt{OLLAMA\_TIMEOUT\_SEC}) had been raised to allow full
CPU inference, reached the critic in all three tests: TEST-11
\texttt{ok}, TEST-12 \texttt{warn} with three issues, TEST-13
\texttt{warn} with three issues. In the earlier runs, most tests ended
with a provider failure (a 60-second timeout, or an error that the
pipeline reported as invalid JSON; in the first run this was an
authentication error of the critic's provider). The summary of the
adversarial runner counted every test without a \texttt{warn} or
\texttt{fail} critique as \texttt{ok}, including tests in which no
critique was produced, so the summaries of those runs do not show that
the critic accepted a design. One earlier run,
\texttt{RUN\_ADV\_20260326\_063606}, did reach the critic for TEST-12,
with a module design identical, byte for byte, to that of the final run,
and there the critic returned \texttt{ok} with no issues. The analysis
summaries of the Mistral runs were not archived (the artifact directory
of a request is overwritten by a later run of the same statement), so
whether the critic's other inputs differed cannot be established. On the
evidence available, the critic's verdict on the same design is not
reproducible across runs, which is consistent with its role as an
advisory check.

For TEST-12, the Mistral 7B builder produced a three-module design
(\texttt{src/authentication.py}, \texttt{src/authorization.py},
\texttt{src/database.py}). The GPT-4.1-mini critic returned
\texttt{severity:\ warn} with three issues:

\begin{itemize}
\tightlist
\item\label{lstart:34}
  no explicit acceptance criteria;
\item
  dependencies on \texttt{User} and \texttt{Token}, which are not
  defined as modules;
\item
  no module or function responsible for token blacklisting, which the
  statement requires.
\label{lend:34}\end{itemize}

Listing 8 reproduces the persisted \texttt{critique.json}. Under the
pass criteria of the suite, the run passed (four files, against
\texttt{files\_min} 4 in the adversarial suite; the suite of Table 4
requires three), even though the critique identified a missing required
component. This is a concrete instance of the limitation discussed in
Section 7.4: the critic is advisory, and the structural pass criterion
does not check the required behaviour. The functional checks of the
extended evaluation (Section 6.1.1) close this gap for the security
tests.

\medskip
\begin{Verbatim}[breaklines,breakanywhere,fontsize=\small]
{
  "schema_version": 1,
  "kind": "critique",
  "source": "llm_reasoning",
  "target_kind": "module_design",
  "severity": "warn",
  "issues": [
    {
      "code": "MISSING_ACCEPTANCE_CRITERIA",
      "description": "No explicit acceptance criteria were provided to verify the module design against, limiting the ability to fully validate compliance.",
      "severity": "warn"
    },
    {
      "code": "DEPENDENCY_ON_UNDEFINED_MODULES",
      "description": "The 'authentication.py' module lists dependencies on 'User' and 'Token' which are not defined as modules or clearly specified components in the design.",
      "severity": "warn"
    },
    {
      "code": "TOKEN_BLACKLISTING_NOT_EXPLICIT",
      "description": "The design mentions token blacklisting in the objective but does not explicitly show a module or function responsible for managing token blacklisting.",
      "severity": "warn"
    }
  ],
  "recommendation": "Define explicit acceptance criteria to validate the design. Clarify or define the 'User' and 'Token' dependencies or modules. Add explicit support for token blacklisting in the design, such as a dedicated module or functions to manage blacklisted tokens."
}
\end{Verbatim}

\emph{Listing 8. \texttt{critique.json} for TEST-12, request
\texttt{416d5f7775f1}, verbatim.}

\medskip

The critique artifact drives two observable pipeline behaviours. First,
the severity field decides whether the pipeline continues or, on
\texttt{fail}, regenerates the design once; a \texttt{warn} does not
change the run and is recorded only in the persisted critique. Second,
the full critique is persisted as part of the artifact chain, providing
a formal audit record of the critic's reasoning.

For TEST-13, the builder produced a two-module design
(\texttt{src/financial\_transaction\_processor.py},
\texttt{src/compliance\_report\_generator.py}) for a statement that
requires an audit trail, data-validation errors and per-record
processing timestamps. The critic identified all three as missing
(Listing 9). The run then \textbf{failed} the structural criterion:
three files were generated against a minimum of four
(\texttt{file\_count\ 3\ \textless{}\ files\_min\ 4}). The critic's
warning and the structural failure point to the same deficiency from two
independent directions.

\medskip
\begin{Verbatim}[breaklines,breakanywhere,fontsize=\small]
TEST-13  status: FAIL   request_id: 52d1f4fca775
builder: mistral-7b-ollama   critic: gpt-4.1-mini-openai
module_design: src/financial_transaction_processor.py, src/compliance_report_generator.py
critique severity: warn
  [warn] MISSING_AUDIT_TRAIL_DETAIL: The module design does not explicitly mention how the
         audit trail is implemented or stored, which is required by the acceptance criteria.
  [warn] MISSING_DATA_VALIDATION_ERROR_HANDLING_DETAIL: The design does not specify how data
         validation errors are captured, stored, or reported within the modules.
  [warn] MISSING_PROCESSING_TIMESTAMP_DETAIL: There is no explicit mention of processing
         timestamps for each record in the module design, which is required by the
         acceptance criteria.
recommendation: Enhance the module design to explicitly include mechanisms for capturing and
         storing audit trails, data validation errors, and processing timestamps for each
         record. Specify how these elements are integrated into the processing and reporting
         modules to fully satisfy the acceptance criteria.
validation: file_count 3 < files_min 4
\end{Verbatim}

\emph{Listing 9. Run record of TEST-13, verbatim fields of
\texttt{test\_runs/RUN\_ADV\_20260326\_091517/TEST-13.json}. The
corresponding record of TEST-12 has status PASS and the critique of
Listing 8.}

\medskip

These runs show the scope of the mechanism rather than its strength.
When the statement names the required components, as in TEST-13, the
critic can find a gap between the acceptance criteria derived from it
and the module design. In TEST-12 it found the missing blacklisting
component, although it reported that no explicit acceptance criteria
were provided, and in an earlier run it accepted the same design. When
the statement does not name a component (TEST-11, where AES-256
encryption does not require a separate key management module by name),
the critic has no basis for objection. The critic is therefore a check
of internal consistency within a run, and Section 6.9 shows that it is
not reliable even in that role. Constraints that must hold whatever the
generated artifacts contain belong to the deterministic layer: the
pre-execution governance gate of Section 7.5 checks the plan of a run
against the Work Items, and constraints on the content of the design
remain future work there.

The mechanism is also significant for auditability independent of
severity: the persisted critique.json record documents that every
module\_design artifact was reviewed before code generation, a property
relevant for compliance-sensitive deployment contexts.

\textbf{Distinction from the deliberation phase critic}. The two critic
mechanisms address different concerns at different abstraction levels.
The deliberation phase critic evaluates the builder's high-level
direction before any artifacts are generated, producing a prose
assessment that informs planning. The interrupt-runtime critic evaluates
a concrete, typed artifact --- the module\_design --- against explicit,
structured acceptance criteria. The former operates on natural language
intent; the latter operates on JSON schema consistency. Together they
are two layers of advisory review: one of the intent before execution
and one of the design during execution.

\subsection{Limitations and Threats to
Validity}\label{limitations-and-threats-to-validity}

\subsubsection{Limitations}\label{limitations}

The limitations below are those the evaluation measured. Most are not
peculiar to Prometheon: an LLM may generate a program that does not do
what was asked whichever way it is used, and the single-shot baseline
also delivers such programs, without a record of why (Section 6.7). What
the methodology contributes is that each limitation is found in the
persisted evidence, located in a frame and an artifact kind and
measured, so that a Work Item can be stated against it and its effect
measured on its target, as for the thirteen Work Items of the extended
evaluation (Section 6.6). In its present state, the methodology is a
deterministic foundation on which semantic validity is pursued, one
class of defect at a time.

\textbf{The execution proof judges liveness, not behaviour.} A valid
proof shows that the program starts from its declared entry point and
either ends without error or keeps running (Section 5.4.1). Most of the
defects that the functional checks find are behavioural, and the
pipeline reports up to just over half of them, and none in the two
Claude series at freeze-4 (Section 6.5). That the pipeline reported no
defect in a series does not mean that the series had none: in both,
every functional defect of a delivered program is behavioural, and the
proof does not observe behaviour.

\textbf{The proof depends on the environment.} Prometheon delivers
source code for a later build, with instructions for building its
environment, and does not install dependencies. A proof that fails only
because a declared library is missing is deferred (WI-METHOD-0099), and
such a program is not judged at all. This hid a real defect in the five
Claude Haiku 4.5 TEST-11 programs, which import a class that the library
does not have (Section 6.5). A library the program imports but does not
declare is still treated as a defect of the code, because without a
package index the proof cannot tell it from an invented module; this
produced eight of the false alarms of Section 6.5, where the programs
work once the library is installed. WI-METHOD-0104 now completes the
delivery's requirements and installation instructions, but the proof
does not use them. Building the environment before the proof would
remove this limitation. It would also introduce installation from
package indexes into a run that is otherwise closed, and the pipeline
does not do it.

\textbf{The critic misses omissions.} It raises no false alarms and
recognizes dangling references. It does not recognize a missing
component that implements a requirement (6 warnings in 24 trials, no
failure), nor an empty entry-point list (Section 6.9). The critic was
GPT-4.1-mini in every series, and a stronger critic was not evaluated.

\textbf{Recovery repairs about half of its targets.} For uninvoked entry
functions it repaired the program, so that the run ended with exit 0, in
30 of 56 runs (Section 6.6). Recovery regenerates code from the same
design, so it cannot repair a defect that lies in the design, as in
TEST-8.

\textbf{Names.} A census of the delivered programs, possible because
every delivery is persisted, checks every import against the delivery
itself, the standard library and the installed libraries, and every
global name against the module that uses it. It finds a defect of names
in 17 of the 462 pipeline deliveries, those of the TEST-4 ablation
included, and in none of the 63 deliveries of the Claude Sonnet 4.5
series at freeze-4 (16 of the 125 functional failures of the pipeline).
The most frequent is an invented name in a real library: all ten Claude
Haiku 4.5 TEST-11 programs, and all five of its single-shot programs,
import the same class that the library does not have, which the
execution proof did not see because the library was not installed where
the proof ran. Five programs use a standard-library name without
importing it, and two use a name that another file of the same delivery
defines and they do not import. In six further runs, among those
archived before the Claude Sonnet 4.5 series at freeze-4, a defect of
names raised during the run was removed by recovery. In programs
averaging four to seven files, names that cross files are rarely wrong,
as the code-generation frame receives the module design that names every
module (Section 3.2); whether that holds as the number of files and
names grows is not measured here.

\textbf{Ambiguous statements are propagated.} The chain carries the
statement faithfully into the design. When the statement is
underspecified, the chain carries the ambiguity (TEST-8, Section 6.2.6).
Validating the statement before generation is, in any use of an LLM, in
principle the responsibility of its author; the chain shows where an
ambiguity entered the design. The share of this burden left to the
author is not fixed: each Work Item that turns a defect found in the
evidence into a check moves part of it to the pipeline, as
WI-METHOD-0097 did for programs that never invoke their entry function
(Section 6.6), and the development of the methodology is directed at
reducing it further.

\textbf{Scope.} All generated programs are Python applications of
bounded size, one statement each, small enough for a single call to hold
whole; on such tasks the single call produced more working programs
(Section 6.7). Larger systems, incremental development across sessions
and other languages are not evaluated. The provider contract (JSON over
standard input and output) places no constraint on the generated
language, but this is a design property, not a result.

\textbf{Setup cost.} The methodology requires a WI corpus with explicit
contracts. Section 3.5.2 shows that the corpus of this paper needed
formalization before it could be reasoned over, and a new domain would
need the same.

\textbf{The content of the norms is not checked.} The knowledge base
checks the consistency of the corpus only in the forms that can be
stated as facts; requirements stated only in the prose of a Work Item
are outside its reach (Section 4.7).

\subsubsection{Threats to Validity}\label{threats-to-validity}

\textbf{Construct validity.} The functional oracles, the dialog driver
and the security checks were implemented by Claude under the author's
direction (Section 5.5). An oracle that is wrong in either direction
misclassifies runs. Several such errors were found and corrected during
the extended evaluation. The static check of uninvoked entry functions
misread the \texttt{file.py::main} form, and 13 programs were recorded
as silent although they invoke their entry (WI-METHOD-0101). The TEST-1
oracle accepted programs that print more primes than the ten the
statement asks for, and 8 programs passed that should not have. The
affected runs were re-checked and all tables were regenerated. To
estimate the accuracy of the instrument, 40 functional verdicts of the
595 runs then archived were drawn at random with a fixed seed,
stratified by verdict and by interface type (command line, interactive,
HTTP), and each program was examined independently of the tool's
verdict, which was revealed only after the rating. The rater agreed with
the tool on 34 of the 40 verdicts. Three disagreements concern programs
that import a web framework they do not declare (Flask in two, FastAPI
in one). The tool records them as \emph{not\_runnable}, while the rater
ran the two Flask programs with Flask installed and judged the FastAPI
program from its source; under the tool's convention the rater agrees on
all three. Two are false failures of the dialog driver: it did not
create the category that one expense program requires before an expense
can be added, and it passed a password where a command-line program
expects a key file. One is a false pass of the TEST-12 oracle, which
checks that tokens are issued, rotated, rejected on reuse and revoked,
but not that an access token opens a protected resource; the program's
own protected endpoint rejects every access token it issues. In two
further items the verdicts agreed but the tool's reason was not the
program's defect, because its HTTP driver did not find endpoints under
an \texttt{/api/auth} prefix. The three kinds of error were then
corrected by general rules, not by rules for the sampled programs
(Section 6.1.1): the TEST-12 oracle now requires that an issued access
token opens the program's own protected resource; the drivers perform a
precondition the program names, take a key file from the program's own
key-generation command and resolve route prefixes; and each program runs
in an environment built from its requirements and its imports, with the
missing declaration recorded as a defect of the delivery. All 595 runs
then archived were checked again, and 17 of 415 functional verdicts
changed. The Claude Sonnet 4.5 series at freeze-4, run afterwards, was
evaluated with the corrected instruments only, and the sample does not
include it. After the corrections the tool agrees with the rater on all
40 items. Because the corrections were derived from this sample, that
figure is not an independent estimate, and the accuracy of the
instrument is reported as 34 of 40. The rater was Claude, the assistant
that implemented the tools. A single rater who also wrote the tools is a
threat in its own right, and the result is reported as an estimate of
the instrument's accuracy, not as an independent validation. One
recorded failure outside the sample, a TEST-12 program of Claude Sonnet
4.5 at freeze-4, remains disputed: its refresh tokens are identical when
issued within one second, which made the recorded rotation check fail,
and the oracle does not try its revocation command, named
\texttt{logout}, which the statement permits; with more than a second
between the steps and that command, the program meets every check. The
recorded verdict is kept; counted as a pass, it would raise the series
from 30 to 31 of 40 and leave the same comparisons significant after the
correction (adjusted p = 0.36 instead of 0.18 against the baseline).
Programs that no oracle can drive (\emph{not\_drivable}: a GUI, a server
without a usable interface) are excluded from the denominators. They are
not counted as defects, because Prometheon delivers source code, not an
executable with a prescribed interface. This exclusion raises the
functional pass rate of a series with many such programs; Table 6 shows
them per test, and Table 10 bounds their effect on the rates.

\textbf{Internal validity.} The evaluation tools were improved after
some of the runs (the entry-point parser, the dialog driver, the browser
probe for TEST-4). Every series was re-checked with the final tools, and
the re-checks are documented. The pipeline itself was frozen before each
series (tags \texttt{freeze-2} to \texttt{-4}), and only the Work Items
named for each freeze differ between them. For several series the
recorded commit is later than its tag; each such commit descends from
the tag without a change to the pipeline's source, its tooling or the
Work Item document that the code reads. The models are accessed through
provider APIs, and the providers may change a model behind a stable
identifier. The run records name each model only by the identifier
requested (\texttt{gpt-4.1-mini}, \texttt{claude-sonnet-4-5},
\texttt{claude-haiku-4-5}); the dated model version the provider served
was not recorded, so a change behind an identifier cannot be detected
from the archive. The series of the first analysis ran one after another
within two consecutive days, and the Claude Sonnet 4.5 series at
freeze-4 ran later, on 30 October 2026. Part of the variance between
series, and between the two Claude Sonnet 4.5 series in particular, may
therefore come from the providers. The execution proof of the pipeline
runs was not isolated from the user's home directory, while the
functional and security checks ran in an isolated environment. A program
that writes its data under the home directory could therefore find data
from an earlier run during its proof. No verdict in the tables is known
to depend on this.

\textbf{External validity.} The suite has 13 tests with short
statements, and the programs are small Python applications. Three models
were evaluated in the main series (GPT-4.1-mini, Claude Sonnet 4.5,
Claude Haiku 4.5) and one more as an adversarial builder (Mistral 7B,
Section 7.3). All runs were made on one Windows machine. The WI corpus
was written by one author with LLM assistance. None of these results
should be read as a statement about larger systems, other languages,
other models or other development teams. Claude Sonnet 4.5 was retired
from the Claude API on 30 November 2026, after the runs of this paper,
together with the other platforms operated by its provider, and requests
to a retired model fail there; the provider's documentation still lists
it as a deprecated model on one partner platform, Amazon Bedrock
{[}1{]}. Its series can no longer be repeated through that API, and what
this paper reports about the model rests on the archived artifacts of
its runs; the other models can be retired in the same way. The costs of
Tables 9 and 11 are the providers' prices at the time of the runs, and
the cost ratio of five to seven describes these models on this suite
only.

\textbf{Conclusion validity.} Each cell of Table 6 has five runs, and
the confidence intervals of the per-series rates are wide (Table 5). The
variance between series that generate code identically is as large as
the changes the Work Items made to the overall pass rate (53\% and 47\%
for GPT-4.1-mini at freeze-3 and freeze-4). For this reason effects are
claimed only on the defects that a Work Item targets. The statistical
unit is the run: one program generated for one test statement, with a
binary verdict. The Fisher tests treat the runs of a series as
exchangeable trials and pool the nine tests that have an oracle. The
runs are, however, clustered by test: the repetitions of a test share
its statement and its difficulty and are not independent draws from a
population of tasks, so the tests condition on this suite and do not
generalize to other tasks. The planned design is balanced, with the same
tests and repetitions in every series, which keeps the mix of tasks from
confounding a comparison; this is not evidence that the runs are
independent or exchangeable, and the runs actually checked are not
balanced, because the \emph{not\_drivable} runs leave between 40 and 45
per series. Such exclusions can shift two arms differently; Table 10
bounds their effect, and Table 6 gives the results per test. Section 6
reports Fisher exact tests without correction. For the correction, the
family is the 18 tests of the evaluation: the 14 of the first analysis
and the four that involve the Claude Sonnet 4.5 series at freeze-4,
fixed before their p values were computed. The correction controls the
multiplicity of these tests; it does not address the clustering of runs
by test or any other assumption of the model. Under a Holm--Bonferroni
correction over all 18, four remain significant: the reduction of silent
GPT-4.1-mini programs from freeze-2 to freeze-3 and to freeze-4
(adjusted p = 0.019 and 0.004) and the baseline's advantage for
GPT-4.1-mini at freeze-2 and freeze-4 (adjusted p \textless{} 0.001 and
0.002). The baseline's advantage for Claude Sonnet 4.5 does not remain
significant (adjusted p = 0.18 at freeze-4 and 0.34 at freeze-2), nor
does that for Claude Haiku 4.5 (1.0 for both series), nor any change
between pipeline series in functional pass rate or in the share of runs
ending with exit 0 (smallest adjusted p 0.72). A difference that is not
significant is not thereby shown to be absent. With 40 to 45 checked
runs per series, the confidence intervals of Tables 5 and 9 leave room
for differences of practical size in either direction, and no statement
of this paper claims that two series perform equally, that a Work Item
left the overall pass rate unchanged, or that one configuration is
better than another beyond the four significant differences.

\textbf{Reliability.} The Prometheon implementation is proprietary and
is not released, so the pipeline cannot be re-executed from the paper
and its evidence. Three levels are therefore kept apart. The first is
the verifiability of the reported results: whether each number follows
from the archived evidence of the runs. The second is the repeatability
of the analysis: whether the analyses can be repeated over that evidence
with instruments that do not depend on the pipeline; the deterministic
results, Table 7 among them, are computed by the knowledge bases of
Appendix A from facts extracted from the archived run results. The third
is the reproduction of the generation, which is not claimed: the
implementation is private, the models are not deterministic, the dated
model versions were not recorded and one of the models has been retired.
Digests and keyed commitments let a reader check that the evidence is
unchanged, not that it is right. What is provided for the first two
levels, and in what form, is described in the Data and Code Availability
statement.

\subsection{Ontological Governance as Runtime
Discipline}\label{ontological-governance-as-runtime-discipline}

Prometheon enforces discipline at the level of each artifact (the kind
contract of the dispatch cycle, Listings 6a and 6b) and between runs
(the validation of the WI corpus, Section 3.5.3). Until the extended
evaluation, nothing checked, before execution, that the frames planned
for a run are those that the Work Items declare.

WI-METHOD-0103 adds this check as a pre-execution governance gate. After
the initial interrupt stack is built and before the first LLM call, the
planned frames are exported as facts, and ErgoAI checks them against the
knowledge base of Section 3.5.3 for the four properties defined in
Section 4.3: contract (G1), data flow (G2), authority (G3) and recovery
coverage (G4).

The result is persisted as \texttt{governance\_gate.json}, with the
SHA-256 digest of every knowledge-base file, the Work Item that governs
each frame and the Work Item that covers each error class. A violation
ends the run with exit code 4 before any LLM call is made. If ErgoAI is
not available, the run continues and the absence is recorded; a strict
option makes it a violation.

Formalizing the gate found three gaps. The critic frame
\texttt{critique\_module\_design}, added with the critic-in-the-loop
mechanism, is named in WI-METHOD-0082, but no Work Item declared its
input and output contract: the runtime ran an action that the corpus did
not govern. The fallback error class \texttt{unknown} of the diagnosis
(WI-METHOD-0085) is recovered by the recovery loop like any other class,
but the recovery taxonomy of WI-METHOD-0090 does not list it. And that
taxonomy names the design-phase class \texttt{module\_design\_mismatch},
while WI-METHOD-0089 and the code name it
\texttt{module\_design\_structure\_mismatch}. WI-METHOD-0103 records the
three gaps and declares the missing facts, with the code as evidence.

WI-METHOD-0103 is tested by ten tests, among them negative controls for
every property: the corpus without the critic's contract and a frame
with changed inputs (G1), frames in the wrong order (G2), WI-METHOD-0080
not complete (G3), and an error class without a handler as well as the
corpus without \texttt{unknown} (G4). The gate entered the pipeline
after the evaluation runs (tag \texttt{freeze-6}), and no generation
series of this paper ran with it: it was measured by replay over
archived plans, not by new runs. The initial stacks of the 455 pipeline
runs and the 10 runs of the TEST-4 ablation were reconstructed from
their persisted artifacts. They are identical to the plan of the current
code, frame identifiers included, and the gate passes on all of them.
Against the corpus as it stood before WI-METHOD-0103, the gate stops
every one of them: no contract or recovery class was a fact of the
knowledge base. With the contracts declared and the recovery coverage
exactly as WI-METHOD-0090 states it, the gate still stops every run, on
the two misnamed or missing error classes. A gate run takes about 1.8
seconds, against a median of 70 seconds for a pipeline run. A regression
record of the test suite was kept for each Work Item of the revision. In
the seven records available after the changes (after WI-METHOD-0098 to
0105; WI-METHOD-0101 and 0102 share one record, and the record of
WI-METHOD-0104 precedes that of 0103), the set of 41 non-passing tests
(39 failures, 2 errors) is identical, identifier by identifier, to that
of the record made after WI-METHOD-0097, and no test moves between
failure and error; in the first of the seven records, the two errors are
taken from its section of errors, which its final summary does not
count. The number of passing tests grows from 762 in the first record
after the changes to 822, matching the tests that these Work Items
added; the reference record gives no count of passing tests. The records
do not identify the exact code state each was made on, so this agreement
is evidence of consistency, not proof of the state tested. An unchanged
set of non-passing tests shows that no new failure appeared among the
tests of the suite in these records; it does not show the absence of
regressions, even within what the suite covers, and unchanged statuses
and exception types do not show unchanged causes. Because the test suite
is part of the private implementation, these records can be checked for
consistency, but the suite cannot be re-executed from them. The
validation of the corpus, 104 documents at that point, reports the same
single exception as before (WI-METHOD-0053).

The gate checks the plan of a run, not the content of its artifacts. Two
extensions remain future work. The first is content constraints checked
against the module design before code is generated, for example that the
design names the third-party libraries the program will use; after
generation, the declaration of dependencies is now completed
deterministically (WI-METHOD-0104). The second is consultation of the
reasoner for each frame during the run, so that recovery frames pushed
at run time are checked as the initial plan is. A content constraint is
not claimed to flag a failure such as that of TEST-4 before code
generation: Section 6.8 shows that the model chose Flask in its
synthesis model against the standard-library default that every frame
states, and that at freeze-4 the failure lay in the delivery, which did
not declare the library. The claim requires such a constraint to be
implemented and measured.

What the evaluation establishes about runtime governance is therefore
limited to plans. The gate's checks are tested, with negative controls,
and its decision on the archived plans is known. Whether a run governed
online behaves as its replay predicts, and what the gate would prevent
or cost in a generation series, has not been measured; the 65 runs of
the Claude Sonnet 4.5 series at freeze-4 are not part of the replay.

\subsection{WI Corpus Evolution through Defeasible
Reasoning}\label{wi-corpus-evolution-through-defeasible-reasoning}

In the implemented system, the WI corpus that governs a run is static:
its norms are fixed at the start of execution and remain unchanged
regardless of what the critic discovers during a run. This is
appropriate for the current system, where the primary concern is
artifact-level semantic validation within a single pipeline instance.
However, it leaves unaddressed a deeper class of failure: the case in
which the critic correctly identifies a structural deficiency in a
generated artifact, but the root cause lies not in the builder's output,
but in the WI norm itself --- a norm that is incomplete, overly
restrictive, or in conflict with another norm under specific execution
conditions.

Addressing this class of failure requires a qualitatively different
mechanism: one in which the critic can formally propose norm evolution,
the reasoning system can trace the propagation of that evolution through
the entire WI corpus, and a human authority can approve or reject the
proposed change with full awareness of its consequences. We term this
mechanism \emph{WI corpus evolution through defeasible reasoning}.

\textbf{Defeasible reasoning as the justification language.} A norm that
is fixed within a run and revisable between runs needs a logic in which
a rule holds by default and yields to a stated, prioritized exception
without being deleted. Defeasible reasoning {[}25{]}, {[}36{]}, rooted
in default logic {[}30{]} and related to the truth maintenance systems
that revise assumptions under inconsistency {[}12{]}, provides it;
Section 4.2 describes the argumentation theory that ErgoAI implements,
the one the verdict rules use, and the limits of what that use shows. In
the design, the critic would not propose to delete a WI norm but a
defeating condition: "Rule R in WI-METHOD-X is defeated by Rule
R\textquotesingle{} in WI-METHOD-Y for task class K, because {[}formal
justification{]}." The justification would be a derivation in the
knowledge base that the reasoner can check, not natural language.

A first instance of this mechanism is implemented, with the priorities
set by hand. The verdict rules of Section 6.4 (WI-METHOD-0098, 0100) are
defeasible rules in ErgoAI's argumentation theory: the structural
acceptance of a run holds by default, and named defeaters overturn it.
Each priority holds only while the Work Item that introduced it is
complete in the corpus. Over the 660 runs of Section 6 these rules
overturned 132 structural acceptances, rescued 99 structural rejections
and defeated the critic's \texttt{ok} 141 times; in one run two
applicable rules conflict without a priority, and neither conclusion is
derived (Section 4.5). These counts describe different events and do not
partition the 660 runs: an overturned acceptance and a rescued rejection
exclude each other, a defeated \texttt{ok} of the critic can occur in
the same run as an overturned acceptance, and the runs not counted keep
the conclusion of their default rules (Table 7). The verdicts were
derived retrospectively, from the archived evidence of completed runs:
the rules state which conclusion that evidence supports and on whose
authority, and they acted on no run while it executed. Retrospective
adjudication is what made the precedence among kinds of evidence
explicit and checkable, and it is where the undecided run exposed a gap
in that precedence; it is not evidence of how the same rules would
govern a run online. What remains future work is the source of the
priorities. Here they were written by the author and approved with their
Work Items. In the design below they would be proposed from runtime
evidence.

\textbf{Propagation analysis through the WI corpus}. A WI norm
modification does not affect only the target WI. Any WI that consumes an
artifact produced under the modified norm, or that encodes a dependency
on the modified constraint, may require corresponding revision. The
knowledge base of Section 3.5.3 provides the formal infrastructure for
this analysis: the transitive dependency closure over the WI corpus
would identify the set of WIs potentially affected by a proposed change
before any modification is committed. The reasoning system would
generate a change proposal that includes the target WI, the proposed
defeating condition, the formal derivation, and the full list of
potentially affected WIs with their dependency paths. This proposal
would be presented to the human authority --- the senior architect or
methodology owner --- as a structured document, not as an opaque system
action.

\textbf{Approval and the stability of the norms.} Human approval does
not enter a run. Within a run, the pipeline is governed by the corpus as
it stood when the run started: the critic is advisory, its retry is
bounded, and no norm changes. A proposal for a norm change is produced
as an artifact of the run that observed the evidence. It is approved or
rejected between runs, as a Work Item, and the approval is a
version-controlled commit that records the proposing run, the formal
justification, the defeating condition and the Work Items reviewed. A
run is therefore governed by a fixed, recorded version of the
methodological corpus. Changes to the corpus occur between runs, while
the generated content and the contract-governed execution path can still
vary within a run. This is the procedure by which the thirteen Work
Items of the extended evaluation were proposed from evidence,
implemented, validated in the knowledge base and closed. The difference
in the design is that the proposal, its derivation and the propagation
analysis would be produced by the system, not by the author.
Completeness of the corpus is therefore pursued in this way rather than
reached (Section 3.5.3).

\textbf{Relationship to the implemented critic mechanism.} The
critic-in-the-loop mechanism reviews artifacts within a run against the
acceptance criteria derived from the statement. The defeasible evolution
mechanism validates norms against runtime evidence. These are
complementary governance layers operating at different levels of the
system: the critic provides instance-level validation within a single
run; the evolution mechanism provides corpus-level governance across the
accumulated experience of multiple runs.

\textbf{Open research questions.} The realization of this architecture
raises several research questions that we identify as directions for
future investigation. First, what is the appropriate granularity of WI
modification: should defeating conditions operate at the level of
individual constraints, entire WI sections, or WI roles? Second, what
convergence properties does the WI corpus exhibit under repeated
defeasible modification --- does norm refinement stabilize, or does it
risk oscillation between competing defeating conditions? Third, how
should the priority ordering among defeasible rules be established and
maintained as the corpus grows? Fourth, can the critic's formal
justifications be used to learn a domain-specific defeasibility theory
--- a structured set of defeating conditions that characterizes the task
classes for which standard norms require systematic exception? These
questions can be stated within ErgoAI, with HiLog and defeasible
reasoning, and constitute a well-defined research program for the
further development of Prometheon.

\section{Conclusion}\label{conclusion}

Prometheon treats the generation of an application by a language model
as an engineering process with a record. Every step is a typed frame
that leaves a persisted artifact, acceptance is decided by deterministic
checks and not by the model that generated the artifact, and the
methodology that defines these steps is itself represented as knowledge
that can be queried, validated and reasoned about.

The evaluation over 660 archived runs shows what this structure provides
and what it does not. It provides structural determinism: every archived
pipeline run conforms to the same prescribed sequence of typed
artifacts, and the structural verdict hardly varies between repetitions.
It does not provide functional correctness: the content of the runs
varies, the functional verdicts of a test differ between repetitions,
and on tasks that a single call can hold whole, a single call to the
same model produced more working programs at a fraction of the cost.
Neither way of generating secures semantic validity. What distinguishes
the methodology is that its failures are recorded, located in a frame
and an artifact kind, decided by explicit rules and corrected under Work
Items whose observed effect is measured on the defects they target.

The main lesson of the work is that four properties, easily taken for
one another, are distinct. Structural determinism is a property of the
process. Artifact integrity, recorded by digests and tied to a run by
the provenance of its chain, shows that an archived artifact is
unchanged, not that its content is right. Functional correctness is
established only by checking behaviour, and a valid execution proof does
not imply it. Logical-methodological grounding, the derivation of each
verdict and each admitted plan from an explicit state of the
methodology, is a property of the governance; that the answers of the
governing queries are semantically defined does not imply that the
encoded precedence decides every case, as the one undecided run shows.
Each property needs its own evidence, and none follows from another.

The logical layer carries the methodological contribution of the work.
Representing the Work Items, the rules over them, the tests of those
rules and the precedence among kinds of evidence in one knowledge base,
with one definition of a complete Work Item granting authority
throughout, makes the methodology the object of the same explicit
reasoning that judges its products. This exposed defects that reading
the documents had not: products named only in prose, status facts
entered for the corpus as a whole, a query that never fired, an
exemption without bounds. It made the precedence among kinds of evidence
explicit and traceable for every archived run, and it showed where that
precedence is incomplete. F-logic, HiLog, reification, the well-founded
semantics and defeasible reasoning are established; what this paper
contributes is their function for a methodology of generation and their
integration.

The reach of these results is precise. The governance of the corpus and
the retrospective adjudication of the archived runs are implemented and
tested, and the pre-execution gate is implemented and verified by tests
and replay; governance of generation at run time has not been evaluated
in generation series. The paper separates the verifiability of its
results against archived evidence and the repeatability of their
analysis from the reproduction of the generation, which it does not
claim.

Future work follows from these limits as research problems. The first is
to evaluate generation under active logical governance at run time, and
to extend that governance from the initial plan of a run to the frames
and artifacts produced during it. The second is a stricter separation of
generative and verification authority, in which a model holds no rights
over an artifact once it has generated it. The third is to resolve the
names of a generated application deterministically, from explicit
knowledge of the program objects its code declares and uses; it matters
for applications whose names cross many files (Section 7.4.1). The
fourth is to derive priorities among methodological norms from runtime
evidence, approved between runs, and to study the convergence of a
corpus revised in this way (Section 7.6). The fifth is the functional
gap to the single-shot baseline on tasks of this size, whose causes are
visible in the record of each run (Section 6.7); each is a class of
defect of the kind the methodology states as a Work Item and measures on
its target.

\section*{Data and Code Availability}\label{data-and-code-availability}
\addcontentsline{toc}{section}{Data and Code Availability}

The Prometheon implementation is proprietary, and its source code is not
publicly available. The evidence on which the claims of this paper rest
is archived. Its public part is the evidence repository \emph{Prometheon
Research Artifacts}, release v1.0.0, published on GitHub at\\
\url{https://github.com/Okrim-007/Prometheon-Research-Artifacts} and
archived on Zenodo with the version DOI 10.5281/zenodo.25464673
(\url{https://doi.org/10.5281/zenodo.25464673}). Statements in this
paper about the public repository refer to that version; the script
\texttt{verify\_repository.py} in it checks every published file against
its SHA-256 manifest.

\textbf{In the paper.} The 13 tests with their structural criteria and
functional oracles (Table 4), and four of the statements in full
(Section 6.2); the knowledge bases of Appendix A: the TBox of the Work
Item corpus with an excerpt of its ABox, the governance rules, the meta
level, the rule tests, the verdict rules and the pre-execution gate; the
dispatch cycle, the artifact kind check and the critic's output
specification (Listings 6a, 6b, 7, verbatim); the aggregated results of
every series (Tables 5--12); the publication labels and the series of
the 660 runs (Appendix D).

\textbf{Archived evidence.} Each of the 660 runs has a persisted
artifact chain: where applicable to the kind of run and to how far it
got, the requests, the intermediate artifacts, the critique, the
generated code, the execution proof and the check results, identified by
request identifier and covered by SHA-256 manifests. A run registry
records every recorded execution, not only the experimental corpus. Its
767 rows are registry entities, not experiments: among them are
interrupted and excluded runs with the reasons for their exclusion,
smoke runs, bootstrap executions, critic evaluations, adversarial probes
and earlier development runs; exactly 660 rows are the runs of the
corpus. The verdicts of Table 7 and the validation of the corpus
(Section 3.5.3) are computed by the knowledge bases of Appendix A from
facts extracted from this archive.

\textbf{Content of the public repository.} The repository holds
scientific evidence and evaluation instruments, not a distribution of
Prometheon. It contains the archived artifact chains of the 660 runs,
byte-identical where they contain neither confidential content nor local
paths or internal names; the run registry and the mapping of publication
labels to commits; the knowledge bases of Appendix A, with the facts
extracted from the Work Item documents; the test statements and the
functional oracles; standalone instruments that recompute, from the
published evidence, the structural, functional and logical results that
rest on it; and SHA-256 manifests of every published file. Proprietary
content is not published: the source code of the core and of the
providers, the prompt templates of the frames, the Work Item documents
as a whole, and internal infrastructure. Where an archived artifact
contains such content, its public copy is a documented derivative: the
confidential part is replaced by a marked redaction, the transformation
is recorded, and the derivative has its own SHA-256 digest, while the
original stays unchanged in the private archive. Local directory names
and the internal name of the project are replaced in the same way.
Confidential originals are represented by keyed HMAC-SHA256 tags
{[}11{]}, {[}23{]}. Without the key and the original content, a reader
cannot recompute such a tag; equal tags show the consistency of the
record within one domain and key version, not that the unpublished
content was used, and they are not a public verification of that content
(Section 5.4.4). A public SHA-256 manifest attests the integrity of the
published files and derivatives, not of the private originals. Code,
knowledge bases and, to the extent of the author's rights, the generated
programs are released under the Apache License 2.0; data, results and
documentation under CC BY 4.0. The repository was released after a
review of its content, security and licences.

\textbf{What can be checked, and what cannot.} Three levels are
distinguished (Section 7.4.2). The reported results are verifiable
against the archived evidence where it is published byte-identical, or
where the documented redaction leaves the values they rest on unchanged;
chain links that rest on redacted or omitted artifacts are identified as
not independently checkable. The repeatability of an analysis is claimed
only where a standalone instrument, which needs no access to the
implementation, has been verified against the archived results: the
structural verdicts, the functional and security oracles, the aggregates
and tests of Section 6, the facts behind Table 7, the delivery
completion and the gate replay. Executed again over the archived
programs, the oracles gave the recorded verdict in all 460 checked
cases, on the platform and with the library versions of the original
evaluation; other platforms and versions were not tested. The published
instruments run each generated program under a guard that withholds
credentials and refuses access to the user's files and outside network
connections; under this guard 459 of the 460 verdicts are the same, and
the one exception, a baseline TEST-8 program that calls an external
model service, is recorded as a failure instead of \emph{not\_runnable}.
The guard is defence in depth against accidents, not a guarantee and not
a barrier against hostile code; the programs should be executed only in
a disposable virtual machine without credentials or network access. The
oracles are the original instruments separated from the implementation,
not independent implementations, so their agreement shows that the
analysis can be repeated, not that the oracles are correct (Section
7.4). The generation itself is not reproducible: the implementation is
private, the models are not deterministic, the dated model version
served by the provider was not recorded, and Claude Sonnet 4.5 has since
been retired from the Claude API {[}1{]}. Development records outside
the corpus, such as the full regression logs and the intermediate files
of the bootstrap re-validation, remain private; the paper reports them
through summaries, identifiers and digests (Sections 5.6.2 and 7.5).

\section*{Declaration of generative AI and AI-assisted technologies in
the manuscript preparation
process}\label{declaration-of-generative-ai-and-ai-assisted-technologies-in-the-manuscript-preparation-process}
\addcontentsline{toc}{section}{Declaration of generative AI and
AI-assisted technologies in the manuscript preparation process}

During the development of Prometheon and the preparation of this
manuscript, the author used two generative AI assistants, namely ChatGPT
and Claude, to assist with software implementation, technical
documentation, critical analysis, verification, manuscript preparation
and revision.

The research objectives, methodological principles, architectural
decisions, acceptance criteria and approval of research outcomes
remained under the author's authority.

AI-assisted implementation of Prometheon was conducted within the Work
Item governance framework described in this article. Supplementary
research, evaluation, analysis and publication tools were also developed
in AI-assisted sessions under the author's supervision, outside the
formal Work Item governance framework where applicable. These tools were
subjected to the verification procedures documented in the article and
its accompanying research materials, as applicable.

The author reviewed and evaluated the resulting material, determined its
inclusion in the manuscript, and takes full responsibility for the
scientific claims, methodology, reported results and final content of
the publication.

The role of large language models as experimental components of the
Prometheon methodology is described separately in the relevant
methodological and evaluation sections.

\section*{References}\label{references}
\addcontentsline{toc}{section}{References}

{[}1{]} Anthropic. 2026. Model deprecations. Claude Platform
Documentation.
\url{https://platform.claude.com/docs/en/about-claude/model-deprecations}.
Accessed December 14, 2026.

{[}2{]} Jacob Austin, Augustus Odena, Maxwell Nye, et al.~2021. Program
Synthesis with Large Language Models. arXiv:2108.07732.

{[}3{]} Pavel Avgustinov, Oege de Moor, Michael Peyton Jones, and Max
Schäfer. 2016. QL: Object-oriented Queries on Relational Data. In
\emph{30th European Conference on Object-Oriented Programming (ECOOP
2016)}, Leibniz International Proceedings in Informatics (LIPIcs), Vol.
56, 2:1--2:25. Schloss Dagstuhl -- Leibniz-Zentrum für Informatik.
https://doi.org/10.4230/LIPIcs.ECOOP.2016.2

{[}4{]} Mark Chen, Jerry Tworek, Heewoo Jun, et al.~2021. Evaluating
Large Language Models Trained on Code. arXiv:2107.03374.

{[}5{]} Weidong Chen, Michael Kifer, and David S. Warren. 1993. HiLog: A
foundation for higher-order logic programming. \emph{Journal of Logic
Programming} 15, 3 (1993), 187--230.
https://doi.org/10.1016/0743-1066(93)90039-J

{[}6{]} Weidong Chen and David S. Warren. 1996. Tabled evaluation with
delaying for general logic programs. \emph{Journal of the ACM} 43, 1
(1996), 20--74. https://doi.org/10.1145/227595.227597

{[}7{]} Cursor. 2025. Introducing Cursor 2.0 and Composer. Cursor blog,
October 29, 2025. \url{https://cursor.com/blog/2-0}

{[}8{]} Cursor. 2025. Composer: Building a fast frontier model with RL.
Cursor blog, October 29, 2025. \url{https://cursor.com/blog/composer}

{[}9{]} Den Delimarsky. 2025. Spec-driven development with AI: Get
started with a new open source toolkit. The GitHub Blog, September 2,
2025.
\url{https://github.blog/ai-and-ml/generative-ai/spec-driven-development-with-ai-get-started-with-a-new-open-source-toolkit/}

{[}10{]} Greta Dolcetti and Eleonora Iotti. 2025. A dual perspective
review on large language models and code verification. \emph{Frontiers
in Computer Science} 7 (2025), 1655469.
https://doi.org/10.3389/fcomp.2025.1655469

{[}11{]} D. Eastlake 3rd and T. Hansen. 2011. US Secure Hash Algorithms
(SHA and SHA-based HMAC and HKDF). RFC 6234, RFC Editor.
https://doi.org/10.17487/RFC6234

{[}12{]} Kenneth D. Forbus and Johan de Kleer. 1993. Building Problem
Solvers. MIT Press, Cambridge, MA.

{[}13{]} Saibo Geng, Martin Josifoski, Maxime Peyrard, and Robert West.
2023. Grammar-constrained decoding for structured NLP tasks without
finetuning. In \emph{Proceedings of the 2023 Conference on Empirical
Methods in Natural Language Processing (EMNLP 2023)}, 10932--10952.

{[}14{]} GitHub. 2025. GitHub Spec Kit.
\href{https://github.com/github/spec-kit}{\ul{https://github.com/github/spec-kit}}.
Released September 2025.

{[}15{]} Carlos E. Jimenez, John Yang, Alexander Wettig, Shunyu Yao,
Kexin Pei, Ofir Press, and Karthik Narasimhan. 2024. SWE-bench: Can
Language Models Resolve Real-World GitHub Issues? In \emph{Proceedings
of the Twelfth International Conference on Learning Representations
(ICLR 2024)}. https://openreview.net/forum?id=VTF8yNQM66

{[}16{]} Andrej Karpathy. 2025. There\textquotesingle s a new kind of
coding I call "vibe coding". Post on X (formerly Twitter), February 2,
2025.
\href{https://x.com/karpathy/status/1886192184808149383}{\ul{https://x.com/karpathy/status/1886192184808149383}}

{[}17{]} Andrej Karpathy. 2025. Software Is Changing (Again). Keynote, Y
Combinator AI Startup School, San Francisco, June 2025.
\url{https://www.ycombinator.com/library/MW-andrej-karpathy-software-is-changing-again}

{[}18{]} Michael Kifer. 2005. Nonmonotonic reasoning in FLORA-2. In
\emph{Logic Programming and Nonmonotonic Reasoning (LPNMR 2005)},
Lecture Notes in Computer Science, Vol. 3662, 1--12. Springer.
https://doi.org/10.1007/11546207\_1

{[}19{]} Michael Kifer and Georg Lausen. 1989. F-logic: A higher-order
language for reasoning about objects, inheritance, and scheme. In
\emph{Proceedings of the ACM SIGMOD International Conference on
Management of Data}, 134--146. ACM Press.
https://doi.org/10.1145/67544.66939

{[}20{]} Michael Kifer, Georg Lausen, and James Wu. 1995. Logical
foundations of object-oriented and frame-based languages. \emph{Journal
of the ACM} 42, 4 (1995), 741--843.
https://doi.org/10.1145/210332.210335

{[}21{]} Michael Kifer and Theresa Swift. 2026. Multi-paradigm Logic
Programming in the ErgoAI System. arXiv:2603.29819. Under consideration
in \emph{Theory and Practice of Logic Programming}.

{[}22{]} Michael Kifer, Guizhen Yang, Hui Wan, and Chang Zhao. ErgoAI
Reasoner User's Manual, Version 3.1. Coherent Knowledge Systems, open
source under the Apache License 2.0.
\url{https://github.com/ErgoAI/ErgoEngine} (file
ErgoAI/docs/ergo-manual.tex, branch main-github). Accessed December 14,
2026.

{[}23{]} Hugo Krawczyk, Mihir Bellare, and Ran Canetti. 1997. HMAC:
Keyed-Hashing for Message Authentication. RFC 2104, RFC Editor.
https://doi.org/10.17487/RFC2104

{[}24{]} Jiawei Liu, Chunqiu Steven Xia, Yuyao Wang, and Lingming Zhang.
2023. Is Your Code Generated by ChatGPT Really Correct? Rigorous
Evaluation of Large Language Models for Code Generation. In
\emph{Advances in Neural Information Processing Systems 36 (NeurIPS
2023)}, 21558--21572.

{[}25{]} Donald Nute. 1994. Defeasible logic. In D. M. Gabbay, C. J.
Hogger, and J. A. Robinson (Eds.), \emph{Handbook of Logic in Artificial
Intelligence and Logic Programming, Vol. 3: Nonmonotonic Reasoning and
Uncertain Reasoning}, 353--395. Oxford University Press.

{[}26{]} Leon J. Osterweil. 1987. Software processes are software too.
In \emph{Proceedings of the 9th International Conference on Software
Engineering (ICSE 1987)}, 2--13.

{[}27{]} Shuyin Ouyang, Jie M. Zhang, Mark Harman, and Meng Wang. 2025.
An Empirical Study of the Non-Determinism of ChatGPT in Code Generation.
\emph{ACM Transactions on Software Engineering and Methodology} 34, 2
(2025), 1--28. https://doi.org/10.1145/3697010

{[}28{]} Liangming Pan, Alon Albalak, Xinyi Wang, and William Wang.
2023. Logic-LM: Empowering Large Language Models with Symbolic Solvers
for Faithful Logical Reasoning. In \emph{Findings of the Association for
Computational Linguistics: EMNLP 2023}, 3806--3824.
https://doi.org/10.18653/v1/2023.findings-emnlp.248

{[}29{]} Hammond Pearce, Baleegh Ahmad, Benjamin Tan, Brendan
Dolan-Gavitt, and Ramesh Karri. 2022. Asleep at the Keyboard? Assessing
the Security of GitHub Copilot's Code Contributions. In \emph{2022 IEEE
Symposium on Security and Privacy (SP)}, 754--768.

{[}30{]} Raymond Reiter. 1980. A logic for default reasoning.
\emph{Artificial Intelligence} 13, 1--2 (1980), 81--132.
\url{https://doi.org/10.1016/0004-3702(80)90014-4}

{[}31{]} Chuyue Sun, Ying Sheng, Oded Padon, and Clark Barrett. 2024.
Clover: Closed-Loop Verifiable Code Generation. In \emph{Proceedings of
the First International Symposium on AI Verification (SAIV 2024)},
Lecture Notes in Computer Science, Vol. 14846, 134--155. Springer.

{[}32{]} Terrance Swift and David S. Warren. 2012. XSB: Extending Prolog
with tabled logic programming. \emph{Theory and Practice of Logic
Programming} 12, 1-2 (2012), 157--187.
https://doi.org/10.1017/S1471068411000500

{[}33{]} Andrew S. Tanenbaum and Herbert Bos. 2014. \emph{Modern
Operating Systems} (4th ed.). Pearson.

{[}34{]} Marina Temkin. 2025. Cursor's Anysphere nabs \$9.9B valuation,
soars past \$500M ARR. \emph{TechCrunch}, June 5, 2025.
\url{https://techcrunch.com/2025/06/05/cursors-anysphere-nabs-9-9b-valuation-soars-past-500m-arr/}

{[}35{]} Allen Van Gelder, Kenneth A. Ross, and John S. Schlipf. 1991.
The well-founded semantics for general logic programs. \emph{Journal of
the ACM} 38, 3 (1991), 620--650. https://doi.org/10.1145/116825.116838

{[}36{]} Hui Wan, Benjamin Grosof, Michael Kifer, Paul Fodor, and Senlin
Liang. 2009. Logic programming with defaults and argumentation theories.
In \emph{Proceedings of the 25th International Conference on Logic
Programming (ICLP 2009)}, Lecture Notes in Computer Science, Vol. 5649,
432--448. Springer. https://doi.org/10.1007/978-3-642-02846-5\_35

{[}37{]} Xingyao Wang, Boxuan Li, Yufan Song, et al.~2025. OpenHands: An
Open Platform for AI Software Developers as Generalist Agents. In
\emph{Proceedings of the Thirteenth International Conference on Learning
Representations (ICLR 2025)}. arXiv:2407.16741.

{[}38{]} Jason Wei, Xuezhi Wang, Dale Schuurmans, Maarten Bosma, Brian
Ichter, Fei Xia, Ed Chi, Quoc V. Le, and Denny Zhou. 2022.
Chain-of-thought prompting elicits reasoning in large language models.
In \emph{Advances in Neural Information Processing Systems (NeurIPS
2022)}.

{[}39{]} Guizhen Yang and Michael Kifer. 2003. Reasoning about anonymous
resources and meta statements on the Semantic Web. In \emph{Journal on
Data Semantics I}, Lecture Notes in Computer Science, Vol. 2800, 69--97.
Springer. https://doi.org/10.1007/978-3-540-39733-5\_4

{[}40{]} Guizhen Yang and Michael Kifer. 2006. Inheritance in rule-based
frame systems: Semantics and inference. In \emph{Journal on Data
Semantics VII}, Lecture Notes in Computer Science, Vol. 4244, 79--135.
Springer. https://doi.org/10.1007/11890591\_4

{[}41{]} John Yang, Carlos E. Jimenez, Alexander Wettig, Kilian Lieret,
Shunyu Yao, Karthik Narasimhan, and Ofir Press. 2024. SWE-agent:
Agent-Computer Interfaces Enable Automated Software Engineering. In
\emph{Advances in Neural Information Processing Systems (NeurIPS 2024)}.

{[}42{]} Shunyu Yao, Dian Yu, Jeffrey Zhao, Izhak Shafran, Thomas L.
Griffiths, Yuan Cao, and Karthik Narasimhan. 2023. Tree of thoughts:
Deliberate problem solving with large language models. In \emph{Advances
in Neural Information Processing Systems (NeurIPS 2023)}.

\clearpage
\appendix

\section{The ErgoAI Knowledge Bases}\label{the-ergoai-knowledge-bases}

\subsection{Files}\label{files}

Table A.1 lists the files of the knowledge bases of Sections 3.5.3, 4
and 7.5 and Figure 7. Lines are non-empty lines without comments; facts,
rules and queries are counted per statement.

\begin{table}[htbp]\label{flt:24}
\small
\begin{tabular}{@{}
  >{\raggedright\arraybackslash}p{(\linewidth - 12\tabcolsep) * \real{0.2700}}
  >{\raggedright\arraybackslash}p{(\linewidth - 12\tabcolsep) * \real{0.2600}}
  >{\raggedright\arraybackslash}p{(\linewidth - 12\tabcolsep) * \real{0.1700}}
  >{\raggedright\arraybackslash}p{(\linewidth - 12\tabcolsep) * \real{0.0700}}
  >{\raggedright\arraybackslash}p{(\linewidth - 12\tabcolsep) * \real{0.0700}}
  >{\raggedright\arraybackslash}p{(\linewidth - 12\tabcolsep) * \real{0.0700}}
  >{\raggedright\arraybackslash}p{(\linewidth - 12\tabcolsep) * \real{0.0900}}@{}}
\toprule\noalign{}
\begin{minipage}[b]{\linewidth}\raggedright
File
\end{minipage} & \begin{minipage}[b]{\linewidth}\raggedright
Content
\end{minipage} & \begin{minipage}[b]{\linewidth}\raggedright
Origin
\end{minipage} & \begin{minipage}[b]{\linewidth}\raggedright
Lines
\end{minipage} & \begin{minipage}[b]{\linewidth}\raggedright
Facts
\end{minipage} & \begin{minipage}[b]{\linewidth}\raggedright
Rules
\end{minipage} & \begin{minipage}[b]{\linewidth}\raggedright
Queries
\end{minipage} \\
\midrule\noalign{}
\texttt{prometheon\_wi\_full.ergo} & TBox and ABox of the WI corpus (one
instance per document) & written; roles reviewed by hand & 490 & 489 & 0
& 0 \\
\texttt{prometheon\_wi\_status.ergo} & status and verification facts per
document & generated from the WI documents & 105 & 105 & 0 & 0 \\
\texttt{prometheon\_governance\_rules.ergo} & governance rules, first
order and HiLog; invariants as data & written & 43 & 4 & 13 & 0 \\
\texttt{prometheon\_meta.ergo} & meta level: definitions (M1) and
two-way tests (M2) of the rules & written & 17 & 13 & 9 & 0 \\
\texttt{prometheon\_governance\_full.ergo} & validation queries over the
corpus & written & 73 & 5 & 0 & 24 \\
\texttt{governance\_rules\_test.ergo} & seeded-violation fixture and
test table & written & 85 & 68 & 7 & 4 \\
\texttt{prometheon\_verdicts.ergo} & defeasible verdict rules,
priorities, reports & written & 49 & 20 & 21 & 5 \\
\texttt{prometheon\_verdict\_authority.ergo} & authority of priorities
from the corpus & written & 3 & 0 & 1 & 0 \\
\texttt{prometheon\_verdict\_facts.ergo} & evidence facts of every
evaluation run & generated from the archived results & 660 & 3,911 & 0 &
0 \\
\texttt{prometheon\_gate.ergo} & pre-execution governance gate G1-G4
(WI-METHOD-0103) & written & 32 & 0 & 14 & 8 \\
\texttt{prometheon\_demo.ergo} & recovery-taxonomy demonstration &
written & 111 & 33 & 4 & 16 \\
\textbf{Total} & & & \textbf{1,668} & \textbf{4,648} & \textbf{69} &
\textbf{57} \\
\bottomrule\noalign{}
\end{tabular}
\par\smallskip
\noindent \emph{Table A.1. Files of the ErgoAI knowledge bases
(\texttt{ergoai/}).}
\end{table}

The facts file of the evaluation is counted in its version for the 660
runs of Section 6: 3,911 evidence facts of 12 predicates, one line per
run. The version of the first analysis covered 595 runs with 3,496
facts, which the 660-run version contains unchanged; the 65 runs of the
Claude Sonnet 4.5 series at \texttt{freeze-4} add 415. Both versions
were counted with the same procedure. Evidence facts are statements
about runs; they are not runs, rules or derived conclusions. The totals
of Table A.1 add up per-statement counts over files of different content
(corpus instances, status facts, invariants, test fixtures, priorities,
evidence facts); they measure the size of the knowledge bases, and the
facts of different files are not quantities of one kind.

The facts about Work Items and about evaluation runs are extracted from
documents and archived results by scripts; the rules, the meta level,
the queries and the tests are written by hand. The listings are
verbatim, except that in comments the names of internal source files,
functions and commits of the implementation are replaced by a
description. The full validation of the corpus, the rule tests and the
verdict computation each run in a few seconds (ErgoAI 3.0, XSB, Windows
x64).

\subsection{The WI Corpus: TBox and an Excerpt of the
ABox}\label{the-wi-corpus-tbox-and-an-excerpt-of-the-abox}

\medskip
\begin{Verbatim}[breaklines,breakanywhere,fontsize=\small]
// ============================================================
// Prometheon WI-METHOD Corpus — Full ABox
// prometheon_wi_full.ergo — ErgoAI 3.0
// status=done (post final-commit corpus), has_verify=true (all)
// depends_on: direct upstream dependencies
// ============================================================

// ── TBox — Class Hierarchy ────────────────────────────────
WorkItem[].
MethodologyWI :: WorkItem.
ToolsWI       :: WorkItem.
RefAppWI      :: WorkItem.

// ── TBox — Typed method signatures ────────────────────────
WorkItem[| role       => \symbol  |].
WorkItem[| status     => \symbol  |].
WorkItem[| has_verify => \boolean |].

// Status and verification evidence are extracted from the WI documents
// by an extraction script (WI-METHOD-0096), not assigned here.
#include prometheon_wi_status.ergo.


// ============================================================
// ABox — 84 WI-METHOD instances
// ============================================================

// WI-METHOD-0001 — Methodology v1 close-out lock (DoD + evidence map + scope boun
wi_method_0001 : MethodologyWI[ role -> governance ].

// WI-METHOD-0002 — RefApp readiness handoff checklist (Methodology v1 in action p
wi_method_0002 : MethodologyWI[ role -> governance ].
wi_method_0002 : MethodologyWI[ depends_on -> wi_method_0001 ].

// WI-METHOD-0003 — External app-development orchestration protocol (CLI frontdoor
wi_method_0003 : MethodologyWI[ role -> artifact_contract ].

// WI-METHOD-0004 — Autonomous CLI↔LLM runtime loop v1 (user-gated execution + tel
wi_method_0004 : MethodologyWI[ role -> execution_model ].

// WI-METHOD-0005 — runtime run-record + state machine skeleton v1 (transport-free
wi_method_0005 : MethodologyWI[ role -> execution_model ].

// WI-METHOD-0006 — runtime controller skeleton v1 (transport-free)
wi_method_0006 : MethodologyWI[ role -> execution_model ].
wi_method_0006 : MethodologyWI[ produces -> src_contextpackager_runtime_models_py ].
wi_method_0006 : MethodologyWI[ produces -> src_contextpackager_runtime_state_machine_py ].
wi_method_0006 : MethodologyWI[ produces -> src_contextpackager_runtime_store_py ].
wi_method_0006 : MethodologyWI[ depends_on -> wi_method_0005 ].

// WI-METHOD-0007 — user-gated checkpoint queue + resume skeleton v1 (transport-fr
wi_method_0007 : MethodologyWI[ role -> execution_model ].
wi_method_0007 : MethodologyWI[ produces -> src_contextpackager_runtime___init___py ].
wi_method_0007 : MethodologyWI[ produces -> src_contextpackager_runtime_controller_py ].
wi_method_0007 : MethodologyWI[ produces -> src_contextpackager_runtime_events_py ].
wi_method_0007 : MethodologyWI[ produces -> src_contextpackager_runtime_models_py ].
wi_method_0007 : MethodologyWI[ produces -> src_contextpackager_runtime_resume_py ].
wi_method_0007 : MethodologyWI[ produces -> src_contextpackager_runtime_state_machine_py ].
wi_method_0007 : MethodologyWI[ produces -> src_contextpackager_runtime_user_actions_py ].
wi_method_0007 : MethodologyWI[ depends_on -> wi_method_0006 ].
// ...
\end{Verbatim}

\emph{Listing A.1. \texttt{prometheon\_wi\_full.ergo}, first lines (TBox
and the first instances).}

\medskip

\medskip
\begin{Verbatim}[breaklines,breakanywhere,fontsize=\small]
// Generated by an extraction script from the WI documents (WI-METHOD-0096).
// Do not edit by hand: status and has_verify are derived from each WI document.

wi_method_0001 : MethodologyWI[ status -> done, has_verify -> \true ].
wi_method_0002 : MethodologyWI[ status -> done, has_verify -> \true ].
wi_method_0003 : MethodologyWI[ status -> done, has_verify -> \true ].
wi_method_0004 : MethodologyWI[ status -> done, has_verify -> \true ].
wi_method_0005 : MethodologyWI[ status -> done, has_verify -> \true ].
wi_method_0006 : MethodologyWI[ status -> done, has_verify -> \true ].
wi_method_0007 : MethodologyWI[ status -> done, has_verify -> \true ].
wi_method_0008 : MethodologyWI[ status -> done, has_verify -> \true ].
wi_method_0009 : MethodologyWI[ status -> done, has_verify -> \true ].
// ...
\end{Verbatim}

\emph{Listing A.2. \texttt{prometheon\_wi\_status.ergo}, first lines
(generated).}

\medskip

\subsection{Governance Rules}\label{governance-rules}

\medskip
\begin{Verbatim}[breaklines,breakanywhere,fontsize=\small]
// ============================================================
// Prometheon WI-METHOD Corpus -- HiLog Governance Rules
// File: prometheon_governance_rules.ergo
// ErgoAI 3.0 (F-logic + HiLog)
//
// Rules only, no facts and no queries. Included by
//   prometheon_governance_full.ergo   (validation of the corpus)
//   governance_rules_test.ergo        (seeded-violation tests, WI-METHOD-0096)
// ============================================================

// Rule 1: wi_complete
// Every DONE WI must have a verify pointer.
wi_complete(?WI) :-
    ?WI : WorkItem[status -> done],
    ?WI : WorkItem[has_verify -> \true].

// Rule 2: chain_gap  (defined here since WI-METHOD-0096; before, the query
// referred to a predicate that was not loaded and could never report a gap)
// WI depends on Dep, but Dep declares no produced artifact.
chain_gap(?WI, ?Dep) :-
    ?WI : WorkItem[depends_on -> ?Dep],
    \naf ?Dep : WorkItem[produces -> ?_].

// Rule 2b: gap_target -- each depended-on WI without declared product, once.
gap_target(?Dep) :-
    chain_gap(?_WI, ?Dep).

// Rule 3: transitive_dep (recursive)
// Transitive closure of depends_on.
transitive_dep(?WI, ?Ancestor) :-
    ?WI : WorkItem[depends_on -> ?Ancestor].
transitive_dep(?WI, ?Ancestor) :-
    ?WI : WorkItem[depends_on -> ?Mid],
    transitive_dep(?Mid, ?Ancestor).

// Rule 4: role_present
// Roles that occur in the corpus.
role_present(?Role) :-
    ?_ : WorkItem[role -> ?Role].

// Rule 5: deep_chain
// DONE WI with at least 10 transitive ancestors.
deep_chain(?WI, ?Depth) :-
    ?WI : WorkItem[status -> done],
    ?Depth = countdistinct{?A | transitive_dep(?WI, ?A), ?A : WorkItem[]},
    ?Depth >= 10.

// Rule 6: role_count
// Number of WIs per role.
role_count(?Role, ?Count) :-
    role_present(?Role),
    ?Count = countdistinct{?WI | ?WI : MethodologyWI[role -> ?Role]}.

// Rule 7: wi_with_role (HiLog, WI-METHOD-0100)
// One parameterized view per role: wi_with_role(governance)(?WI) and so on.
// The predicate name is a term; it replaces one hand-written rule per role.
wi_with_role(?Role)(?WI) :-
    ?WI : WorkItem[role -> ?Role].

// Rule 8: orphan_wi
// DONE WI with no depends_on and no produces.
orphan_wi(?WI) :-
    ?WI : WorkItem[status -> done],
    \naf ?WI : WorkItem[depends_on -> ?_],
    \naf ?WI : WorkItem[produces   -> ?_].

// ---- Invariants as data (HiLog, WI-METHOD-0100) --------------------------
// An invariant names the class it ranges over and the predicate that must
// hold for every member. One generic rule checks all of them: the predicate
// is a variable (?P(?X)). A new invariant is one fact, not a new query.

// Rule 9: deps_declare_products -- every dependency of the WI declares a product
deps_declare_products(?WI) :-
    ?WI : WorkItem,
    \naf chain_gap(?WI, ?_).

// Rule 10: linked -- the WI has a dependency or a product (not an orphan)
linked(?WI) :-
    ?WI : WorkItem,
    \naf orphan_wi(?WI).

invariant(complete_with_evidence,  MethodologyWI, wi_complete).
invariant(dependencies_productive, MethodologyWI, deps_declare_products).
invariant(linked_to_corpus,        MethodologyWI, linked).

// declared exceptions (for example legitimate roots); facts in the including file
exempt(none, none).

// Rule 11: violates (HiLog: the invariant's predicate is applied as ?P(?X))
violates(?Inv, ?X) :-
    invariant(?Inv, ?Class, ?P),
    ?X : ?Class,
    \naf ?P(?X),
    \naf exempt(?Inv, ?X).
\end{Verbatim}

\emph{Listing A.3. \texttt{prometheon\_governance\_rules.ergo},
complete.}

\medskip

\subsection{The Meta Level}\label{the-meta-level}

\medskip
\begin{Verbatim}[breaklines,breakanywhere,fontsize=\small]
// ============================================================
// Prometheon -- meta-level analysis of the governance rule base
// File: prometheon_meta.ergo  (WI-METHOD-0100)
// ErgoAI 3.0 (HiLog, reification, rule introspection)
//
// The knowledge base reasons about its own rules. Included by
//   prometheon_governance_full.ergo  (validation of the corpus)
//   governance_rules_test.ergo       (seeded-violation tests)
//
// M1 every derived predicate that a validation query or an invariant uses
//    has a defining rule (rule introspection, clause{}). This is the check
//    that would have caught the query of WI-METHOD-0096, which referred to a
//    rule that was not loaded and therefore reported "no gaps" for months.
// M2 every governance rule is tested both ways: by at least one seeded
//    expectation that it holds and one that it does not (HiLog unification
//    on the reified goals of the test table).
// ============================================================

// ---- the derived predicates in use: in_use(Key, Name, Arity)
// Name is the predicate name as a HiLog term; a parameterized name such as
// wi_with_role(?_) stands for the whole family. Key is a plain atom, so that
// default negation is applied to ground goals only.
in_use(wi_complete,    wi_complete,    1).   in_use(chain_gap,     chain_gap,      2).
in_use(gap_target,     gap_target,     1).   in_use(transitive_dep, transitive_dep, 2).
in_use(role_present,   role_present,   1).   in_use(deep_chain,    deep_chain,     2).
in_use(role_count,     role_count,     2).   in_use(wi_with_role,  wi_with_role(?_), 1).
in_use(orphan_wi,      orphan_wi,      1).   in_use(deps_declare_products, deps_declare_products, 1).
in_use(linked,         linked,         1).   in_use(violates,      violates,       2).

// ---- M1: a predicate in use is defined by a rule
defined(?P, 1) :- clause{?P(?_), ?_}.
defined(?P, 2) :- clause{?P(?_, ?_), ?_}.
defined_key(?K, ?N)      :- in_use(?K, ?P, ?N), defined(?P, ?N).
undefined_in_use(?K, ?N) :- in_use(?K, ?_, ?N), \naf defined_key(?K, ?N).

// ---- the predicate of a reified test goal (expect(Name, ${Goal}, Expected));
// HiLog unification also yields parameterized names such as wi_with_role(governance)
goal_predicate(?G, ?P, 1) :- ?G = ${?P(?_)}.
goal_predicate(?G, ?P, 2) :- ?G = ${?P(?_, ?_)}.

tested(?K, ?N, ?Polarity) :-
    in_use(?K, ?P, ?N), expect(?_, ?G, ?Polarity), goal_predicate(?G, ?P, ?N).

// ---- M2: a rule in use without a test of each polarity
untested(?K, ?N, holds) :- in_use(?K, ?_, ?N), \naf tested(?K, ?N, \true).
untested(?K, ?N, fails) :- in_use(?K, ?_, ?N), \naf tested(?K, ?N, \false).

// a corpus without a test table has no expectations
expect(none, ${\false}, none).
\end{Verbatim}

\emph{Listing A.4. \texttt{prometheon\_meta.ergo}, complete.}

\medskip

\subsection{Rule Tests}\label{rule-tests}

\medskip
\begin{Verbatim}[breaklines,breakanywhere,fontsize=\small]
// ---- counts, as named goals
n(complete, ?N)   :- ?N = countdistinct{?W | wi_complete(?W)}.
n(gap_target, ?N) :- ?N = countdistinct{?D | gap_target(?D)}.
n(role, ?N)       :- ?N = countdistinct{?R | role_present(?R)}.
n(orphan, ?N)     :- ?N = countdistinct{?W | orphan_wi(?W)}.
n(violation, ?N)  :- ?N = countdistinct{?V | violates(?I, ?X), ?V = v(?I, ?X)}.

// ---- expected answers
// Rule 1: wi_complete -- 15 complete (root, e, a, d1..d12); b and c are not
expect(wi_complete_count,                ${n(complete, 15)},                          \true).
expect(wi_complete_accepts_evidence,     ${wi_complete(t_a)},                         \true).
expect(wi_complete_rejects_missing_verify, ${wi_complete(t_b)},                       \false).
expect(wi_complete_rejects_not_done,     ${wi_complete(t_c)},                         \false).
// Rule 2: chain_gap -- exactly the pair (t_a, t_root)
expect(chain_gap_target_count,           ${n(gap_target, 1)},                         \true).
expect(chain_gap_detects_seeded_gap,     ${chain_gap(t_a, t_root)},                   \true).
expect(chain_gap_ignores_declared_product, ${chain_gap(t_b, t_a)},                    \false).
expect(gap_target_seeded,                ${gap_target(t_root)},                       \true).
expect(gap_target_productive,            ${gap_target(t_a)},                          \false).
// Rule 3: transitive_dep
expect(transitive_dep_closure,           ${transitive_dep(t_c, t_root)},              \true).
expect(transitive_dep_root_has_none,     ${transitive_dep(t_root, ?_)},               \false).
// Rule 4: role_present
expect(role_present_count,               ${n(role, 5)},                               \true).
expect(role_present_governance,          ${role_present(governance)},                 \true).
expect(role_present_absent_role,         ${role_present(documentation)},              \false).
// Rule 5: deep_chain -- d9 (10), d10 (11), d11 (12); d8 (9) is not deep
expect(deep_chain_threshold,             ${deep_chain(t_d9, 10)},                     \true).
expect(deep_chain_depth,                 ${deep_chain(t_d11, 12)},                    \true).
expect(deep_chain_below_threshold,       ${deep_chain(t_d8, ?_)},                     \false).
expect(deep_chain_counts_ancestors_once, ${deep_chain(t_d12, 13)},                    \true).
// Rule 6: role_count
expect(role_count_evaluation,            ${role_count(evaluation, 12)},               \true).
expect(role_count_execution_model,       ${role_count(execution_model, 1)},           \true).
expect(role_count_wrong_count,           ${role_count(evaluation, 3)},                \false).
// Rule 7: wi_with_role (HiLog view)
expect(view_governance,                  ${wi_with_role(governance)(t_root)},         \true).
expect(view_integration,                 ${wi_with_role(integration)(t_c)},           \true).
expect(view_verification,                ${wi_with_role(verification)(t_b)},          \true).
expect(view_other_role,                  ${wi_with_role(governance)(t_a)},            \false).
// Rule 8: orphan_wi -- the root and e
expect(orphan_count,                     ${n(orphan, 2)},                             \true).
expect(orphan_root,                      ${orphan_wi(t_root)},                        \true).
expect(orphan_undeclared,                ${orphan_wi(t_e)},                           \true).
expect(orphan_linked_wi,                 ${orphan_wi(t_a)},                           \false).
// Rules 9-10: invariant predicates
expect(deps_productive,                  ${deps_declare_products(t_b)},               \true).
expect(deps_unproductive,                ${deps_declare_products(t_a)},               \false).
expect(linked_wi,                        ${linked(t_a)},                              \true).
expect(linked_orphan,                    ${linked(t_root)},                           \false).
// Rule 11: violates -- b and c incomplete, a depends on an unproductive WI, e is an
// undeclared orphan; the root is exempt
expect(violation_count,                  ${n(violation, 4)},                          \true).
expect(violates_incomplete,              ${violates(complete_with_evidence, t_b)},    \true).
expect(violates_dependency,              ${violates(dependencies_productive, t_a)},   \true).
expect(violates_none_for_complete,       ${violates(complete_with_evidence, t_a)},    \false).
expect(violates_exempt_root,             ${violates(linked_to_corpus, t_root)},       \false).
expect(violates_undeclared_orphan,       ${violates(linked_to_corpus, t_e)},          \true).
// meta level (prometheon_meta.ergo)
expect(meta_all_predicates_defined,      ${undefined_in_use(?_, ?_)},                 \false).
expect(meta_every_rule_tested_both_ways, ${untested(?_, ?_, ?_)},                     \false).

// ---- one generic check for every expectation
passes(?Name) :- expect(?Name, ?G, \true),  ?G.
passes(?Name) :- expect(?Name, ?G, \false), \naf ?G.

?- expect(?Name, ?_, ?E), ?E != none,
   (\if passes(?Name) \then fmt_write('PASS %S\n', args(?Name))@\io
                      \else fmt_write('FAIL %S\n', args(?Name))@\io),
   \false.
?- undefined_in_use(?P, ?N), fmt_write('UNDEFINED %S\n', args(?P/?N))@\io, \false.
?- untested(?P, ?N, ?Pol), fmt_write('UNTESTED %S %S\n', args(?P/?N, ?Pol))@\io, \false.
?- write('END_OF_RULE_TESTS')@\io, nl@\io.
\end{Verbatim}

\emph{Listing A.5. \texttt{governance\_rules\_test.ergo}, the test table
and the generic check (the fixture of 17 seeded instances precedes it in
the file).}

\medskip

\subsection{Validation of the Corpus}\label{validation-of-the-corpus}

\medskip
\begin{Verbatim}[breaklines,breakanywhere,fontsize=\small]
============================================================
  Prometheon WI-METHOD Corpus — Governance Validation
  ErgoAI 3.0  |  105 WI-METHOD instances
============================================================
--- Q1: wi_complete (DONE + has_verify) ---
  Total wi_complete: 104/105
  [one 'ok: <WI>' line per complete instance omitted]
--- Q2: role_count ---
  verification: 20
  execution_model: 34
  documentation: 9
  artifact_contract: 20
  governance: 13
  integration: 5
  evaluation: 3
  specification: 1
--- role view: wi_with_role(governance) ---
--- role view: wi_with_role(integration) ---
--- role view: wi_with_role(verification) ---
  governance: wi_method_0103
  governance: wi_method_0100
  governance: wi_method_0098
  governance: wi_method_0001
  governance: wi_method_0002
  governance: wi_method_0064
  governance: wi_method_0040
  governance: wi_method_0019
  governance: wi_method_0063
  governance: wi_method_0058
  governance: wi_method_0102
  governance: wi_method_0090
  governance: wi_method_0105
  integration: wi_method_0091
  integration: wi_method_0042
  integration: wi_method_0043
  integration: wi_method_0041
  integration: wi_method_0083
  verification: wi_method_0039
  verification: wi_method_0028
  verification: wi_method_0010
  verification: wi_method_0096
  verification: wi_method_0089
  verification: wi_method_0026
  verification: wi_method_0099
  verification: wi_method_0101
  verification: wi_method_0085
  verification: wi_method_0025
  verification: wi_method_0093
  verification: wi_method_0095
  verification: wi_method_0030
  verification: wi_method_0029
  verification: wi_method_0020
  verification: wi_method_0084
  verification: wi_method_0097
  verification: wi_method_0088
  verification: wi_method_0024
  verification: wi_method_0022
--- Q6: deep_chain (transitive deps >= 10) ---
  depth=13  wi_method_0039
  depth=13  wi_method_0079
  depth=12  wi_method_0078
  depth=29  wi_method_0100
  depth=25  wi_method_0099
  depth=28  wi_method_0098
  depth=14  wi_method_0080
  depth=26  wi_method_0101
  depth=12  wi_method_0037
  depth=23  wi_method_0091
  depth=11  wi_method_0033
  depth=15  wi_method_0081
  depth=30  wi_method_0102
  depth=22  wi_method_0090
  depth=13  wi_method_0035
  depth=26  wi_method_0103
  depth=24  wi_method_0092
  depth=12  wi_method_0036
  depth=10  wi_method_0076
  depth=23  wi_method_0094
  depth=11  wi_method_0077
  depth=26  wi_method_0104
  depth=24  wi_method_0095
  depth=14  wi_method_0040
  depth=16  wi_method_0082
  depth=12  wi_method_0038
  depth=12  wi_method_0034
  depth=25  wi_method_0097
  depth=10  wi_method_0032
  depth=30  wi_method_0105
--- Q7: orphan WIs (no deps, no produces) ---
  orphan: wi_method_0004
  orphan: wi_method_0003
--- Q8: chain_gap (dependency on a WI without declared product) ---
  WIs depended on without declared product: 0
  No chain gaps detected.
--- Q9: invariants (violates(Invariant, WI)) ---
  complete_with_evidence (wi_complete): 1 violation(s)
  dependencies_productive (deps_declare_products): 0 violation(s)
  linked_to_corpus (linked): 0 violation(s)
  violation: complete_with_evidence wi_method_0053
--- Q10: meta level (rule introspection) ---
  derived predicates in use: 12, without a defining rule: 0
============================================================
  Governance validation complete.
============================================================
\end{Verbatim}

\emph{Listing A.6. Printed output of the full validation.}

\medskip

\subsection{Verdicts of the
Evaluation}\label{verdicts-of-the-evaluation}

\medskip
\begin{Verbatim}[breaklines,breakanywhere,fontsize=\small]
// ============================================================
// Prometheon -- Defeasible Verdict Precedence (WI-METHOD-0098)
// ErgoAI 3.0, default argumentation theory (GCLP)
//
// Decides which conclusion about a run holds when the sources of
// evidence disagree. A tagged rule is defeasible: it holds unless an
// opposing rule that overrides it applies. Every rule names its source.
// Evidence facts: prometheon_verdict_facts.ergo (generated by
// an extraction script from the archived evaluation evidence).
// WI-METHOD-0100: priorities are data and hold only on the authority of a
// Work Item that is complete in the WI corpus; the defeater evidence is a
// table applied through a HiLog predicate variable.
// ============================================================

:- use_argumentation_theory.

#include "prometheon_verdict_facts.ergo"

// authorized(?WI): the WI is complete in the corpus (WI-METHOD-0100)
#include "prometheon_verdict_authority.ergo"

// ---- behaves(?R): the delivered program shows the required behaviour

// defaults: the structural acceptance criteria
@{structural_accept}  behaves(?R)      :- structural_pass(?R).
@{proof_valid}        behaves(?R)      :- proof_valid(?R).
@{structural_reject}  \neg behaves(?R) :- structural_fail(?R).

// defeaters: deterministic and behavioural evidence
@{silent_entry}       \neg behaves(?R) :- uninvoked_entry(?R).
@{fails_at_start}     \neg behaves(?R) :- functional_not_runnable(?R).
@{behaviour_fail}     \neg behaves(?R) :- functional_fail(?R).
@{behaviour_pass}     behaves(?R)      :- functional_pass(?R).

// priorities are data; a priority holds only on the authority of a complete
// Work Item (WI-METHOD-0100)
priority(silent_entry,   structural_accept).
priority(silent_entry,   proof_valid).
priority(fails_at_start, structural_accept).
priority(fails_at_start, proof_valid).
priority(behaviour_fail, structural_accept).
priority(behaviour_fail, proof_valid).
priority(behaviour_pass, structural_reject).

// ---- artifacts_sound(?R): the critic's judgement against deterministic evidence

@{critic_ok}          artifacts_sound(?R)      :- critique(?R, ok).
@{defect_evidence}    \neg artifacts_sound(?R) :- uninvoked_entry(?R).
@{defect_evidence}    \neg artifacts_sound(?R) :- functional_fail(?R).
@{defect_evidence}    \neg artifacts_sound(?R) :- functional_not_runnable(?R).

priority(defect_evidence, critic_ok).

\overrides(?A, ?B) :- priority(?A, ?B), authorized_rule(?A).

// ---- provenance of every rule
rule_source(structural_accept, structural_criterion).
rule_source(structural_reject, structural_criterion).
rule_source(proof_valid,       wi_method_0084).
rule_source(silent_entry,      wi_method_0097).
rule_source(fails_at_start,    wi_method_0098).
rule_source(behaviour_fail,    wi_method_0098).
rule_source(behaviour_pass,    wi_method_0098).
rule_source(critic_ok,         critic).
rule_source(defect_evidence,   wi_method_0098).

authorized_rule(?L) :- rule_source(?L, ?WI), authorized(?WI).
unauthorized_priority(?A, ?B) :- priority(?A, ?B), \naf authorized_rule(?A).

// ---- which defeater overturned an accepting default
// (HiLog: the evidence predicate is data and is applied as ?E(?R))
defeater_evidence(silent_entry,   uninvoked_entry).
defeater_evidence(fails_at_start, functional_not_runnable).
defeater_evidence(behaviour_fail, functional_fail).
defeater(?R, ?D) :- defeater_evidence(?D, ?E), ?E(?R).

overturned(?R, ?D) :- (structural_pass(?R) ; proof_valid(?R)), \neg behaves(?R), defeater(?R, ?D).
rescued(?R)        :- structural_fail(?R), functional_pass(?R), behaves(?R).
critic_defeated(?R) :- critique(?R, ok), \neg artifacts_sound(?R).

// ---- verdict per run, as exported for the cross-check
verdict(?R, accepted) :- behaves(?R).
verdict(?R, rejected) :- \neg behaves(?R).
verdict(?R, undecided) :- run(?R), \naf behaves(?R), \naf \neg behaves(?R).

// ---- report (machine-readable lines: KIND|...)
// every line has three fields after the kind ('-' when unused)
?- verdict(?R, ?V), fmt_write('VERDICT|%S|%S|%S\n', args(?R, ?V, '-'))@\io, \false.
?- overturned(?R, ?D), rule_source(?D, ?W), fmt_write('OVERTURNED|%S|%S|%S\n', args(?R, ?D, ?W))@\io, \false.
?- rescued(?R), fmt_write('RESCUED|%S|%S|%S\n', args(?R, '-', '-'))@\io, \false.
?- critic_defeated(?R), fmt_write('CRITIC_DEFEATED|%S|%S|%S\n', args(?R, '-', '-'))@\io, \false.
?- unauthorized_priority(?A, ?B), rule_source(?A, ?W), fmt_write('UNAUTHORIZED|%S|%S|%S\n', args(?A, ?B, ?W))@\io, \false.
\end{Verbatim}

\emph{Listing A.7. \texttt{prometheon\_verdicts.ergo}, complete.}

\medskip

The header comment of the file, written with it, names the theory GCLP.
The theory in use is ErgoAI's default, \texttt{\textbackslash{}gcl},
which is derived from GCLP but differs from it in defeat and rebuttal
(Section 4.2); the file is reproduced unchanged.

\medskip
\begin{Verbatim}[breaklines,breakanywhere,fontsize=\small]
// ============================================================
// Prometheon -- authority of verdict priorities (WI-METHOD-0100)
// File: prometheon_verdict_authority.ergo
//
// A priority among verdict rules holds only if the Work Item that introduced
// the overriding rule is complete, with recorded verification evidence, in
// the WI corpus. The verdicts of the evaluation are thereby governed by the
// same knowledge base that validates the corpus.
// ============================================================

#include prometheon_wi_full.ergo.
#include prometheon_governance_rules.ergo.

authorized(?WI) :- wi_complete(?WI).
\end{Verbatim}

\emph{Listing A.8. \texttt{prometheon\_verdict\_authority.ergo},
complete.}

\medskip

\medskip
\begin{Verbatim}[breaklines,breakanywhere,fontsize=\small]
// Generated by an extraction script (WI-METHOD-0098). Do not edit.

run('gpt_official_x5/rep01/TEST-1'). series('gpt_official_x5/rep01/TEST-1', 'gpt_official_x5'). test('gpt_official_x5/rep01/TEST-1', 'TEST-1'). structural_pass('gpt_official_x5/rep01/TEST-1'). proof_valid('gpt_official_x5/rep01/TEST-1'). critique('gpt_official_x5/rep01/TEST-1', ok). functional_pass('gpt_official_x5/rep01/TEST-1').
run('gpt_official_x5/rep01/TEST-10'). series('gpt_official_x5/rep01/TEST-10', 'gpt_official_x5'). test('gpt_official_x5/rep01/TEST-10', 'TEST-10'). structural_pass('gpt_official_x5/rep01/TEST-10'). proof_valid('gpt_official_x5/rep01/TEST-10'). critique('gpt_official_x5/rep01/TEST-10', ok). uninvoked_entry('gpt_official_x5/rep01/TEST-10').
// ...
\end{Verbatim}

\emph{Listing A.9. \texttt{prometheon\_verdict\_facts.ergo}, first runs
(generated).}

\medskip

The verdict log of the 660 runs contains 660 verdicts: 430 accepted, 229
rejected and 1 undecided, with 132 overturned structural acceptances, 99
rescued structural rejections, 141 defeated critic judgements and 0
unauthorized priorities (Table 7). The log of the first analysis, over
the 595 runs archived before the Claude Sonnet 4.5 series at
\texttt{freeze-4}, contained 123 overturned acceptances, 99 rescued
rejections and 131 defeated critic judgements; the verdicts of these 595
runs are the same in both logs.

\subsection{Pre-Execution Governance
Gate}\label{pre-execution-governance-gate}

\medskip
\begin{Verbatim}[breaklines,breakanywhere,fontsize=\small]
// ── Action contracts (checked by the governance gate, WI-METHOD-0103) ──
// declares_action(?WI, ?Action, ?OutputKind), declares_input(?WI, ?Action, ?InputKind)
// WI-METHOD-0080, section "Initial Development Actions"
declares_action(wi_method_0080, analyze_work_plan, analysis_summary).
declares_input(wi_method_0080, analyze_work_plan, work_plan).
declares_action(wi_method_0080, derive_synthesis_model, synthesis_model).
declares_input(wi_method_0080, derive_synthesis_model, work_plan).
declares_action(wi_method_0080, generate_module_design, module_design).
declares_input(wi_method_0080, generate_module_design, synthesis_model).
declares_action(wi_method_0080, generate_code_fragment, code_fragment).
declares_input(wi_method_0080, generate_code_fragment, module_design).
// The critic action is named in WI-METHOD-0082 (critic supported actions) but
// no Work Item declared its contract; WI-METHOD-0103 declares it from the code
// (construction of the initial interrupt stack, critic-in-the-loop).
declares_action(wi_method_0103, critique_module_design, critique).
declares_input(wi_method_0103, critique_module_design, module_design).
declares_input(wi_method_0103, critique_module_design, analysis_summary).
declares_input(wi_method_0103, critique_module_design, synthesis_model).

// ── Recovery coverage (checked by the governance gate, WI-METHOD-0103) ──
// WI-METHOD-0090 recovery taxonomy, column "Responsible WI"
wi_method_0086 : MethodologyWI[ handles_error -> timeout ].
wi_method_0086 : MethodologyWI[ handles_error -> syntax_error ].
wi_method_0086 : MethodologyWI[ handles_error -> import_error ].
wi_method_0086 : MethodologyWI[ handles_error -> name_error ].
wi_method_0086 : MethodologyWI[ handles_error -> type_error ].
wi_method_0086 : MethodologyWI[ handles_error -> runtime_error ].
wi_method_0088 : MethodologyWI[ handles_error -> structure_mismatch ].
// WI-METHOD-0090 names this class module_design_mismatch; WI-METHOD-0089 and
// the code of the runtime name it
// module_design_structure_mismatch. The class is recorded under the name the
// runtime raises.
wi_method_0089 : MethodologyWI[ handles_error -> module_design_structure_mismatch ].
// WI-METHOD-0097: entry function defined but not invoked
wi_method_0097 : MethodologyWI[ handles_error -> entrypoint_not_invocable ].
// WI-METHOD-0085 defines the fallback class unknown; the WI-METHOD-0090
// taxonomy omits it, and the recovery loop of WI-METHOD-0086 recovers it as
// any other diagnosed failure (runtime, branch of a failed execution proof).
// Declared by WI-METHOD-0103.
wi_method_0086 : MethodologyWI[ handles_error -> unknown ].
\end{Verbatim}

\emph{Listing A.10. \texttt{prometheon\_wi\_full.ergo}, the action
contracts and the recovery coverage checked by the gate
(WI-METHOD-0103).}

\medskip

\medskip
\begin{Verbatim}[breaklines,breakanywhere,fontsize=\small]
// ============================================================
// Prometheon -- Pre-Execution Governance Gate (WI-METHOD-0103)
// File: prometheon_gate.ergo
// ErgoAI 3.0 (F-logic + HiLog)
//
// Checks the frames planned for a run against the WI corpus before the
// first LLM call. The planned frames and the error classes the runtime can
// raise are facts written by the runtime for each run:
//   planned_frame(?Pos, ?Action, ?OutputKind)   execution order 1, 2, ...
//   frame_input(?Pos, ?InputKind)
//   raises_error(?Class)
// The action contracts (declares_action, declares_input) and the recovery
// coverage (handles_error) are facts of the corpus (prometheon_wi_full.ergo).
// ============================================================

#include prometheon_wi_full.ergo.
#include prometheon_governance_rules.ergo.
#include prometheon_gate_facts.ergo.

// a corpus without contracts is checked, not rejected as undefined
declares_action(none, none, none) :- \false.
declares_input(none, none, none) :- \false.

// ---- G1 contract: a Work Item declares the action with the same output
// kind and exactly the same input kinds

extra_input(?P, ?WI) :-
    planned_frame(?P, ?A, ?O), declares_action(?WI, ?A, ?O),
    frame_input(?P, ?I), \naf declares_input(?WI, ?A, ?I).
missing_input(?P, ?WI) :-
    planned_frame(?P, ?A, ?O), declares_action(?WI, ?A, ?O),
    declares_input(?WI, ?A, ?I), \naf frame_input(?P, ?I).
contract_matches(?P, ?WI) :-
    planned_frame(?P, ?A, ?O), declares_action(?WI, ?A, ?O),
    \naf extra_input(?P, ?WI), \naf missing_input(?P, ?WI).
has_contract(?P) :- contract_matches(?P, ?_).

g1_contract(?P, ?A) :- planned_frame(?P, ?A, ?_), \naf has_contract(?P).

// ---- G2 data flow: every input is the work plan or the output of an
// earlier frame

available(?P, work_plan) :- planned_frame(?P, ?_, ?_).
available(?P, ?K) :- planned_frame(?P, ?_, ?_), planned_frame(?Q, ?_, ?K), ?Q < ?P.

g2_dataflow(?P, ?A, ?I) :- planned_frame(?P, ?A, ?_), frame_input(?P, ?I), \naf available(?P, ?I).

// ---- G3 authority: a Work Item that declares the contract is complete

authorized_frame(?P) :- contract_matches(?P, ?WI), wi_complete(?WI).

g3_authority(?P, ?A, ?WI) :- contract_matches(?P, ?WI), planned_frame(?P, ?A, ?_), \naf authorized_frame(?P).

// ---- G4 recovery coverage: every error class the run can raise is handled
// by a complete Work Item

covered(?C) :- ?WI : WorkItem[handles_error -> ?C], wi_complete(?WI).

g4_recovery(?C) :- raises_error(?C), \naf covered(?C).

// ---- report (machine-readable lines: KIND|...; three fields after the kind)
?- ?N = count{?P | planned_frame(?P, ?_, ?_)}, ?E = count{?C | raises_error(?C)},
   fmt_write('CHECKED|%S|%S|%S\n', args(?N, ?E, '-'))@\io.
?- g1_contract(?P, ?A), fmt_write('VIOLATION|G1|%S|%S\n', args(?A, 'no Work Item declares this action with these input and output kinds'))@\io, \false.
?- g2_dataflow(?P, ?A, ?I), fmt_write('VIOLATION|G2|%S|%S\n', args(?A, ?I))@\io, \false.
?- g3_authority(?P, ?A, ?WI), fmt_write('VIOLATION|G3|%S|%S\n', args(?A, ?WI))@\io, \false.
?- g4_recovery(?C), fmt_write('VIOLATION|G4|%S|%S\n', args(?C, 'no complete Work Item handles this error class'))@\io, \false.
?- contract_matches(?P, ?WI), planned_frame(?P, ?A, ?_), fmt_write('GOVERNED|%S|%S|%S\n', args(?P, ?A, ?WI))@\io, \false.
?- covered(?C), raises_error(?C), ?WI : WorkItem[handles_error -> ?C], wi_complete(?WI), fmt_write('COVERED|%S|%S|%S\n', args(?C, ?WI, '-'))@\io, \false.
?- write('DONE|-|-|-')@\io, nl@\io.
\end{Verbatim}

\emph{Listing A.11. \texttt{prometheon\_gate.ergo}, complete. The facts
of a run (\texttt{prometheon\_gate\_facts.ergo}) are written by the
runtime before the first LLM call.}

\medskip

\medskip
\begin{Verbatim}[breaklines,breakanywhere,fontsize=\small]
// planned frames and error classes of one run (WI-METHOD-0103)
planned_frame(1, analyze_work_plan, analysis_summary).
frame_input(1, work_plan).
planned_frame(2, derive_synthesis_model, synthesis_model).
frame_input(2, work_plan).
planned_frame(3, generate_module_design, module_design).
frame_input(3, synthesis_model).
planned_frame(4, critique_module_design, critique).
frame_input(4, module_design).
frame_input(4, analysis_summary).
frame_input(4, synthesis_model).
planned_frame(5, generate_code_fragment, code_fragment).
frame_input(5, module_design).
raises_error(entrypoint_not_invocable).
raises_error(import_error).
raises_error(module_design_structure_mismatch).
raises_error(name_error).
raises_error(runtime_error).
raises_error(structure_mismatch).
raises_error(syntax_error).
raises_error(timeout).
raises_error(type_error).
raises_error(unknown).
planned_frame(0, none, none) :- \false.
frame_input(0, none) :- \false.
raises_error(none) :- \false.
CHECKED|5|10|-
GOVERNED|5|generate_code_fragment|wi_method_0080
GOVERNED|4|critique_module_design|wi_method_0103
GOVERNED|3|generate_module_design|wi_method_0080
GOVERNED|2|derive_synthesis_model|wi_method_0080
GOVERNED|1|analyze_work_plan|wi_method_0080
COVERED|unknown|wi_method_0086|-
COVERED|module_design_structure_mismatch|wi_method_0089|-
COVERED|entrypoint_not_invocable|wi_method_0097|-
COVERED|type_error|wi_method_0086|-
COVERED|timeout|wi_method_0086|-
COVERED|import_error|wi_method_0086|-
COVERED|structure_mismatch|wi_method_0088|-
COVERED|syntax_error|wi_method_0086|-
COVERED|runtime_error|wi_method_0086|-
COVERED|name_error|wi_method_0086|-
DONE|-|-|-
\end{Verbatim}

\emph{Listing A.12. The facts of the initial plan and the printed output
of the gate on the corpus.}

\medskip

\subsection{Recovery-Taxonomy
Demonstration}\label{recovery-taxonomy-demonstration}

\medskip
\begin{Verbatim}[breaklines,breakanywhere,fontsize=\small]
// ============================================================
//  Prometheon WI-METHOD Governance Demo
//  ErgoAI 3.0  |  F-logic ABox + HiLog Governance Queries
//  Appendix A of the Prometheon paper
// ============================================================

// WI-METHOD-0001 - Methodology Governance Charter
wi_method_0001 : WorkItem[
    role       -> governance,
    status     -> done,
    has_verify -> \true
].

// WI-METHOD-0042 - Bootstrap to Autonomous Development Bridge
wi_method_0042 : WorkItem[
    role       -> integration,
    status     -> done,
    has_verify -> \true
].
wi_method_0042 : WorkItem[ depends_on -> wi_method_0001 ].
wi_method_0042 : WorkItem[ produces   -> src_contextpackager_prometheon_cli_py ].

// WI-METHOD-0084 - Execution Proof Layer
wi_method_0084 : WorkItem[
    role       -> verification,
    status     -> done,
    has_verify -> \true
].
wi_method_0084 : WorkItem[ depends_on -> wi_method_0042 ].
wi_method_0084 : WorkItem[ produces   -> execution_proof ].

// Recovery Taxonomy (WI-METHOD-0090 contract)

wi_method_0085 : WorkItem[
    role       -> verification,
    status     -> done,
    has_verify -> \true
].
wi_method_0085 : WorkItem[ depends_on    -> wi_method_0084 ].
wi_method_0085 : WorkItem[ handles_error -> timeout ].
wi_method_0085 : WorkItem[ handles_error -> syntax_error ].
wi_method_0085 : WorkItem[ handles_error -> import_error ].
wi_method_0085 : WorkItem[ handles_error -> runtime_error ].

wi_method_0088 : WorkItem[
    role       -> verification,
    status     -> done,
    has_verify -> \true
].
wi_method_0088 : WorkItem[ depends_on    -> wi_method_0084 ].
wi_method_0088 : WorkItem[ handles_error -> structure_mismatch ].

wi_method_0089 : WorkItem[
    role       -> verification,
    status     -> done,
    has_verify -> \true
].
wi_method_0089 : WorkItem[ depends_on    -> wi_method_0088 ].
wi_method_0089 : WorkItem[ handles_error -> module_design_mismatch ].

wi_method_0097 : WorkItem[
    role       -> verification,
    status     -> done,
    has_verify -> \true
].
wi_method_0097 : WorkItem[ depends_on    -> wi_method_0084 ].
wi_method_0097 : WorkItem[ handles_error -> entrypoint_not_invocable ].

wi_method_0099 : WorkItem[
    role       -> verification,
    status     -> done,
    has_verify -> \true
].
wi_method_0099 : WorkItem[ depends_on    -> wi_method_0095 ].
wi_method_0099 : WorkItem[ handles_error -> environment_not_built ].

// HiLog Rules

wi_complete(?WI) :-
    ?WI : WorkItem[status -> done, has_verify -> \true].

transitive_dep(?WI, ?Ancestor) :-
    ?WI : WorkItem[ depends_on -> ?Ancestor ].
transitive_dep(?WI, ?Ancestor) :-
    ?WI : WorkItem[ depends_on -> ?Mid ],
    transitive_dep(?Mid, ?Ancestor).

error_class_covered(?Class) :-
    ?WI : WorkItem[ role -> verification, status -> done, has_verify -> \true ],
    ?WI : WorkItem[ handles_error -> ?Class ].

required_error_class(timeout).
required_error_class(syntax_error).
required_error_class(import_error).
required_error_class(runtime_error).
required_error_class(structure_mismatch).
required_error_class(module_design_mismatch).
required_error_class(entrypoint_not_invocable).
required_error_class(environment_not_built).

// Q1: Status verification

?- nl@\io,
   write('--- Q1: wi_complete (DONE + has_verify) ---')@\io, nl@\io.

?- wi_complete(wi_method_0001),
   write('  ok: wi_method_0001')@\io, nl@\io.

?- wi_complete(wi_method_0042),
   write('  ok: wi_method_0042')@\io, nl@\io.

?- wi_complete(wi_method_0084),
   write('  ok: wi_method_0084')@\io, nl@\io.

// Q2: Transitive dependency chain

?- nl@\io,
   write('--- Q2: transitive dependency chain ---')@\io, nl@\io.

?- transitive_dep(wi_method_0084, ?Ancestor),
   write('  wi_method_0084 depends_on* ')@\io,
   write(?Ancestor)@\io, nl@\io.

// Q3: Role classification

?- nl@\io,
   write('--- Q3: role classification ---')@\io, nl@\io.

?- wi_method_0001 : WorkItem[ role -> ?R ],
   write('  wi_method_0001 -> role: ')@\io, write(?R)@\io, nl@\io.

?- wi_method_0042 : WorkItem[ role -> ?R ],
   write('  wi_method_0042 -> role: ')@\io, write(?R)@\io, nl@\io.

?- wi_method_0084 : WorkItem[ role -> ?R ],
   write('  wi_method_0084 -> role: ')@\io, write(?R)@\io, nl@\io.

// Q4: Semantic completeness

?- nl@\io,
   write('--- Q4: recovery taxonomy completeness ---')@\io, nl@\io.

?- required_error_class(?Class),
   error_class_covered(?Class),
   write('  COVERED: ')@\io, write(?Class)@\io, nl@\io.

?- required_error_class(?Class),
   \naf error_class_covered(?Class),
   write('  GAP: ')@\io, write(?Class)@\io, nl@\io.

?- \naf (required_error_class(?C), \naf error_class_covered(?C)),
   write('  RESULT: recovery taxonomy is COMPLETE')@\io, nl@\io.

?- nl@\io,
   write('============================================================')@\io, nl@\io,
   write('  Demo complete.')@\io, nl@\io,
   write('============================================================')@\io, nl@\io.

?- halt.
\end{Verbatim}

\emph{Listing A.13. \texttt{prometheon\_demo.ergo}, complete.}

\medskip

\medskip
\begin{Verbatim}[breaklines,breakanywhere,fontsize=\small]
--- Q1: wi_complete (DONE + has_verify) ---
  ok: wi_method_0001
  ok: wi_method_0042
  ok: wi_method_0084
--- Q2: transitive dependency chain ---
  wi_method_0084 depends_on* wi_method_0001
  wi_method_0084 depends_on* wi_method_0042
--- Q3: role classification ---
  wi_method_0001 -> role: governance
  wi_method_0042 -> role: integration
  wi_method_0084 -> role: verification
--- Q4: recovery taxonomy completeness ---
  COVERED: timeout
  COVERED: syntax_error
  COVERED: import_error
  COVERED: runtime_error
  COVERED: structure_mismatch
  COVERED: module_design_mismatch
  COVERED: entrypoint_not_invocable
  COVERED: environment_not_built
  RESULT: recovery taxonomy is COMPLETE
============================================================
  Demo complete.
============================================================
\end{Verbatim}

\emph{Listing A.14. Printed output of the demonstration.}

\medskip

\subsection{Reproduction}\label{reproduction}

The knowledge bases run with ErgoAI 3.0 {[}21{]} from the directory
\texttt{ergoai/}:

\medskip
\begin{Verbatim}[breaklines,breakanywhere,fontsize=\small]
runergo --noprompt --quietload -e "load{prometheon_governance_full}."   // validation of the corpus
runergo --noprompt --quietload -e "load{governance_rules_test}."        // rule tests and meta level
runergo --noprompt --quietload -e "load{prometheon_verdicts}."          // verdicts of the evaluation
runergo --noprompt --quietload -e "load{prometheon_gate}."              // gate, with the facts of a run
runergo --noprompt --quietload -e "load{prometheon_demo}."              // recovery taxonomy
\end{Verbatim}

The generated files (Table A.1) are produced first by two extraction
scripts, from the Work Item documents and from the archived evaluation
results. The same commands run inside the regular test suite of the
implementation, together with the negative controls described in Section
4.2.

The verdicts of the 660 runs (Table 7) were derived with byte-identical
copies of the verdict knowledge base and with the facts file of Table
A.1. The paper distinguishes the verifiability of results, the
repeatability of the analysis and the reproduction of the generation
(Section 7.4.2); which of these files and instruments are published, and
in what form, is stated in Data and Code Availability.

\section{Code Excerpts of Section
6.2}\label{code-excerpts-of-section-6.2}

Each listing is an exact line range of a file generated by GPT-4.1-mini
in one of the repeated runs of Section 6.3 and archived with the
evaluation data. The caption names the series, the repetition, the
request identifier, the archived path below \texttt{generated\_app/src},
the line range, and the functional verdict of that run (Section 6.1.1).
Nothing is shortened or reformatted.

\medskip
\begin{Verbatim}[breaklines,breakanywhere,fontsize=\small]
from typing import List

class PrimeNumberGenerator:
    def __init__(self, count: int):
        self.count = count
        self.primes: List[int] = []

    def generate_primes(self) -> None:
        self.primes = []
        num = 2
        while len(self.primes) < self.count:
            if is_prime(num):
                self.primes.append(num)
            num += 1

def is_prime(n: int) -> bool:
    if n <= 1:
        return False
    if n <= 3:
        return True
    if n % 2 == 0 or n % 3 == 0:
        return False
    i = 5
    while i * i <= n:
        if n % i == 0 or n % (i + 2) == 0:
            return False
        i += 6
    return True
\end{Verbatim}

\emph{Listing B.1. \texttt{prime\_generator.py}, lines 1--28 (Section
6.2.1). TEST-1, GPT-4.1-mini, freeze-4 series, repetition 3, request
\texttt{fc997e04080a}; structural criterion PASS, functional verdict:
pass (first ten primes in order, no further primes). Archived as
\texttt{gpt\_official\_x5\_freeze4/rep03/TEST-1/generated\_app/src/prime\_generator.py}.}

\medskip

\medskip
\begin{Verbatim}[breaklines,breakanywhere,fontsize=\small]
from src.prime_generator import PrimeNumberGenerator

def main() -> None:
    count = 10
    generator = PrimeNumberGenerator(count)
    generator.generate_primes()
    for prime in generator.primes:
        print(prime)

if __name__ == '__main__':
    main()
\end{Verbatim}

\emph{Listing B.2. \texttt{main.py}, lines 1--11 (Section 6.2.1).
TEST-1, GPT-4.1-mini, freeze-4 series, repetition 3, request
\texttt{fc997e04080a}; structural criterion PASS, functional verdict:
pass (first ten primes in order, no further primes). Archived as
\texttt{gpt\_official\_x5\_freeze4/rep03/TEST-1/generated\_app/src/main.py}.}

\medskip

\medskip
\begin{Verbatim}[breaklines,breakanywhere,fontsize=\small]
def init_db() -> None:
    conn = sqlite3.connect(DB_PATH)
    try:
        cursor = conn.cursor()
        cursor.execute('''
            CREATE TABLE IF NOT EXISTS tasks (
                id INTEGER PRIMARY KEY AUTOINCREMENT,
                description TEXT NOT NULL
            )
        ''')
        conn.commit()
    finally:
        conn.close()


def insert_task(description: str) -> None:
    conn = sqlite3.connect(DB_PATH)
    try:
        cursor = conn.cursor()
        cursor.execute('INSERT INTO tasks (description) VALUES (?)', (description,))
        conn.commit()
    finally:
        conn.close()
\end{Verbatim}

\emph{Listing B.3. \texttt{persistence.py}, lines 7--29 (Section 6.2.2).
TEST-2, GPT-4.1-mini, freeze-4 series, repetition 2, request
\texttt{66ea8526fc95}; structural criterion PASS, functional verdict:
pass (dialog: add, list: found). Archived as
\texttt{gpt\_official\_x5\_freeze4/rep02/TEST-2/generated\_app/src/persistence.py}.}

\medskip

\medskip
\begin{Verbatim}[breaklines,breakanywhere,fontsize=\small]
    def _on_refresh(self):
        # Disable button to prevent multiple clicks
        self.refresh_button.config(state='disabled')
        threading.Thread(target=self._refresh_thread, daemon=True).start()

    def _refresh_thread(self):
        try:
            self.on_refresh_callback()
        finally:
            # Re-enable button in main thread
            self.root.after(0, lambda: self.refresh_button.config(state='normal'))
\end{Verbatim}

\emph{Listing B.4. \texttt{ui.py}, lines 19--29 (Section 6.2.3). TEST-7,
GPT-4.1-mini, freeze-4 series, repetition 5, request
\texttt{3ff1e6863f66}; structural criterion PASS, functional verdict:
none (the test has no functional oracle, Table 4). Archived as
\texttt{gpt\_official\_x5\_freeze4/rep05/TEST-7/generated\_app/src/ui.py}.}

\medskip

\medskip
\begin{Verbatim}[breaklines,breakanywhere,fontsize=\small]
def main() -> None:
    init_db()

    ui = UserInterface(on_refresh_callback=lambda: threading.Thread(target=refresh_data, args=(ui,), daemon=True).start())

    # Load cached data initially
    cached = get_cached_data()
    if cached is not None:
        ui.update_display(format_data(cached))
    else:
        # If no cached data, fetch fresh data
        threading.Thread(target=refresh_data, args=(ui,), daemon=True).start()

    ui.run()


def refresh_data(ui: UserInterface) -> None:
    try:
        data = fetch_api_data(API_URL)
        store_api_data(data)
        ui.root.after(0, lambda: ui.update_display(format_data(data)))
    except Exception as e:
        err_msg = f'Error fetching data:\n{traceback.format_exc()}'
        ui.root.after(0, lambda: ui.update_display(err_msg))
\end{Verbatim}

\emph{Listing B.5. \texttt{app.py}, lines 10--33 (Section 6.2.3).
TEST-7, GPT-4.1-mini, freeze-4 series, repetition 5, request
\texttt{3ff1e6863f66}; structural criterion PASS, functional verdict:
none (the test has no functional oracle, Table 4). Archived as
\texttt{gpt\_official\_x5\_freeze4/rep05/TEST-7/generated\_app/src/app.py}.}

\medskip

\medskip
\begin{Verbatim}[breaklines,breakanywhere,fontsize=\small]
from dataclasses import dataclass, field
from datetime import datetime
from typing import Optional

@dataclass
class Note:
    id: Optional[int] = field(default=None)
    title: str = field(default_factory=str)
    content: str = field(default_factory=str)
    created_at: datetime = field(default_factory=datetime.utcnow)
    updated_at: datetime = field(default_factory=datetime.utcnow)

    def __post_init__(self):
        if not self.title or not isinstance(self.title, str):
            raise ValueError("Title must be a non-empty string.")
        if not isinstance(self.content, str):
            raise ValueError("Content must be a string.")
        if not isinstance(self.created_at, datetime):
            raise ValueError("created_at must be a datetime instance.")
        if not isinstance(self.updated_at, datetime):
            raise ValueError("updated_at must be a datetime instance.")
\end{Verbatim}

\emph{Listing B.6. \texttt{models/note.py}, lines 1--21 (Section 6.2.4).
TEST-3, GPT-4.1-mini, freeze-3 series, repetition 3, request
\texttt{bae5c95de674}; structural criterion PASS, functional verdict:
pass (dialog: add (run 1), list (run 2): found). Archived as
\texttt{gpt\_official\_x5\_freeze3/rep03/TEST-3/generated\_app/src/models/note.py}.}

\medskip

\medskip
\begin{Verbatim}[breaklines,breakanywhere,fontsize=\small]
    def update_note(self, note_id: int, title: Optional[str], content: Optional[str]) -> Optional[Note]:
        if note_id <= 0:
            raise ValueError("Note ID must be positive.")
        note = self.db.get_note(note_id)
        if note is None:
            return None
        if title is not None:
            if not title.strip():
                raise ValueError("Title cannot be empty.")
            note.title = title.strip()
        if content is not None:
            note.content = content
        note.updated_at = datetime.utcnow()
        updated = self.db.update_note(note)
        if updated:
            return note
        return None
\end{Verbatim}

\emph{Listing B.7. \texttt{business/note\_service.py}, lines 27--43
(Section 6.2.4). TEST-3, GPT-4.1-mini, freeze-3 series, repetition 3,
request \texttt{bae5c95de674}; structural criterion PASS, functional
verdict: pass (dialog: add (run 1), list (run 2): found). Archived as
\texttt{gpt\_official\_x5\_freeze3/rep03/TEST-3/generated\_app/src/business/note\_service.py}.}

\medskip

\medskip
\begin{Verbatim}[breaklines,breakanywhere,fontsize=\small]
    def is_valid(self) -> bool:
        # Check rows
        for row in range(9):
            if not self._is_unit_valid(self.cells[row]):
                return False
        # Check columns
        for col in range(9):
            column = [self.cells[row][col] for row in range(9)]
            if not self._is_unit_valid(column):
                return False
        # Check 3x3 blocks
        for block_row in range(3):
            for block_col in range(3):
                block = []
                for r in range(block_row * 3, block_row * 3 + 3):
                    for c in range(block_col * 3, block_col * 3 + 3):
                        block.append(self.cells[r][c])
                if not self._is_unit_valid(block):
                    return False
        return True

    def _is_unit_valid(self, unit: List[int]) -> bool:
        nums = [n for n in unit if n != 0]
        return len(nums) == len(set(nums))
\end{Verbatim}

\emph{Listing B.8. \texttt{sudoku\_grid.py}, lines 29--52 (Section
6.2.5). TEST-5, GPT-4.1-mini, freeze-2 series, repetition 4, request
\texttt{a8ac16870569}; structural criterion PASS, functional verdict:
pass (valid solved grid (puzzle on stdin)). Archived as
\texttt{gpt\_official\_x5/rep04/TEST-5/generated\_app/src/sudoku\_grid.py}.}

\medskip

\medskip
\begin{Verbatim}[breaklines,breakanywhere,fontsize=\small]
from typing import List, Set, Tuple
from src.sudoku_grid import SudokuGrid

class Solver:
    def __init__(self, grid: SudokuGrid):
        self.grid = grid

    def solve(self) -> bool:
        """Solve the Sudoku puzzle using deterministic backtracking."""
        empty = self._find_empty()
        if not empty:
            return True  # Puzzle solved
        row, col = empty

        for candidate in self._find_candidates(row, col):
            self.grid.set_cell(row, col, candidate)
            if self.grid.is_valid:
                if self.solve():
                    return True
            self.grid.set_cell(row, col, 0)
        return False

    def _find_empty(self) -> Tuple[int, int] | None:
        for r in range(9):
            for c in range(9):
                if self.grid.get_cell(r, c) == 0:
                    return (r, c)
        return None

    def _find_candidates(self, row: int, col: int) -> Set[int]:
        if self.grid.get_cell(row, col) != 0:
            return set()

        used = set()
        # Row
        used.update(self.grid.cells[row])
        # Column
        used.update(self.grid.cells[r][col] for r in range(9))
        # Block
        block_row = (row // 3) * 3
        block_col = (col // 3) * 3
        for r in range(block_row, block_row + 3):
            for c in range(block_col, block_col + 3):
                used.add(self.grid.get_cell(r, c))

        candidates = set(range(1, 10)) - used
        return candidates

    def is_solved(self) -> bool:
        return self.grid.is_complete and self.grid.is_valid
\end{Verbatim}

\emph{Listing B.9. \texttt{solver.py}, lines 1--50 (Section 6.2.5).
TEST-5, GPT-4.1-mini, freeze-2 series, repetition 4, request
\texttt{a8ac16870569}; structural criterion PASS, functional verdict:
pass (valid solved grid (puzzle on stdin)). Archived as
\texttt{gpt\_official\_x5/rep04/TEST-5/generated\_app/src/solver.py}.}

\medskip

\section{Claims Ledger}\label{claims-ledger}

This appendix condenses the claims ledger of the paper. Each central
claim has a stable identifier, the sections where it is made, its status
in the sense of Section 4 ({[}F{]} formal property from the literature,
{[}D{]} designed, {[}I{]} implemented, {[}R{]} verified by tests or by
replay over archived artifacts, {[}E{]} empirically evaluated, {[}O{]}
open), the kinds of evidence it rests on, and the open obligations that
qualify or limit it. The kinds of evidence are kept apart and are not
interchangeable: \emph{literature} (a formal result of a primary
source), \emph{argument} (a documented semantic or methodological
argument with stated premises), \emph{documentation} (a documented
property of a third-party system or an external fact),
\emph{implementation} (a fact about Prometheon or its knowledge bases),
\emph{verification} (tests, harness checks, the direct query check,
digest checks), \emph{retrospective} (results computed afterwards over
archived artifacts), \emph{empirical} (results of generation series or
of a controlled experiment) and \emph{open}. A claim without a status
label is an interpretation or a limitation; its strength is that of the
evidence and of the claims it rests on. The full ledger records, for
each claim, its exact wording, the evidence records, the denominators
and definitions of its numbers, its scope, assumptions and limitations,
and whether its evidence is independently checkable.

The claims about the logical layer are those of Table 1 (L1--L16,
Section 4.4), with the same statuses; they are not repeated here. Of the
numbers of Table 7, the final verdicts (430 accepted, 229 rejected, 1
undecided) partition the 660 runs, while 132 overturned acceptances, 99
rescued rejections and 141 defeated critic judgements are events: all
three are sets of runs over the same 660 run identifiers. The 132
overturned runs are a subset of the 141 runs whose critic \texttt{ok}
was defeated; the other nine of these are runs that failed the
structural criterion without a valid execution proof and carry defect
evidence, so that their rejection by the structural default stands and
no acceptance was there to overturn. The 99 rescued runs share no run
with either set: in the evidence facts no run with a passed functional
check carries defect evidence. The three events therefore concern 141 +
99 = 240 runs, and the remaining 420 runs keep the conclusion of their
default rules. These are relations between the sets of runs the rules
derive from the archived evidence; they say nothing about causes. The
critic judgements have the 465 runs with a critic as their denominator.

\begin{table}[H]\label{flt:25}
\indent Table C.1 lists the claims about the methodology, its structural
determinism and the artifact chains.
\par\medskip
\small
\begin{tabular}{@{}
  >{\raggedright\arraybackslash}p{(\linewidth - 10\tabcolsep) * \real{0.1039}}
  >{\raggedright\arraybackslash}p{(\linewidth - 10\tabcolsep) * \real{0.3636}}
  >{\raggedright\arraybackslash}p{(\linewidth - 10\tabcolsep) * \real{0.1558}}
  >{\raggedright\arraybackslash}p{(\linewidth - 10\tabcolsep) * \real{0.1039}}
  >{\raggedright\arraybackslash}p{(\linewidth - 10\tabcolsep) * \real{0.1818}}
  >{\raggedright\arraybackslash}p{(\linewidth - 10\tabcolsep) * \real{0.0909}}@{}}
\toprule\noalign{}
\begin{minipage}[b]{\linewidth}\raggedright
Id
\end{minipage} & \begin{minipage}[b]{\linewidth}\raggedright
Claim
\end{minipage} & \begin{minipage}[b]{\linewidth}\raggedright
Sections
\end{minipage} & \begin{minipage}[b]{\linewidth}\raggedright
Status
\end{minipage} & \begin{minipage}[b]{\linewidth}\raggedright
Evidence
\end{minipage} & \begin{minipage}[b]{\linewidth}\raggedright
Open
\end{minipage} \\
\midrule\noalign{}
MET-1 & Each LLM call is a bounded, typed frame; a prescribed frame
sequence yields a persisted artifact chain & Abstract, 1.1, 3.2, 5.1 &
{[}I{]} & implementation & -- \\
MET-2 & Acceptance by deterministic validators and an execution proof;
bounded recovery & Abstract, 1.1, 3.2.2, 5.4 & {[}I{]} {[}E{]} &
implementation, empirical & -- \\
MET-3 & The critic is advisory, not an acceptance gate & 1.1, 6.9, 7.3 &
{[}D{]} {[}I{]} {[}E{]} & implementation, empirical & -- \\
DET-1 & 465 of 465 runs conform to the prescribed frame contract; traces
261 / 169 / 30 / 5, not identical & 1.1, 1.2, 1.3, 6.3, 6.10, 7.1, 8 &
{[}E{]} & empirical & -- \\
DET-2 & Structural pass 92--100\% per pipeline series; sd 0.00--0.04
across repetitions & Abstract, 6.3, Table 5, 6.10 & {[}E{]} & empirical
& -- \\
DET-3 & Functional verdicts differ between repetitions in 32 of 63 cells
& Abstract, 6.3, 7.1 & {[}E{]} & empirical & -- \\
ART-1 & Artifact chains with SHA-256 manifests; integrity is not
correctness & Abstract, 1.1, 5.4.3, 5.4.4, 8 & {[}I{]} {[}R{]} &
implementation, verification & -- \\
ART-2 & HMAC tags: consistency within one domain and key version, not
public verification & 5.4.4, Data and Code Availability & {[}D{]}
{[}I{]} & implementation, literature, open & -- \\
\bottomrule\noalign{}
\end{tabular}
\par\smallskip
\noindent \emph{Table C.1. Methodology, structural determinism and artifact
chains.}
\end{table}

\begin{table}[H]\label{flt:26}
\indent The results of the evaluation over the 660 runs, and the statistics that
qualify them, are summarized in Table C.2.
\par\medskip
\small
\begin{tabular}{@{}
  >{\raggedright\arraybackslash}p{(\linewidth - 10\tabcolsep) * \real{0.1039}}
  >{\raggedright\arraybackslash}p{(\linewidth - 10\tabcolsep) * \real{0.3636}}
  >{\raggedright\arraybackslash}p{(\linewidth - 10\tabcolsep) * \real{0.1558}}
  >{\raggedright\arraybackslash}p{(\linewidth - 10\tabcolsep) * \real{0.1039}}
  >{\raggedright\arraybackslash}p{(\linewidth - 10\tabcolsep) * \real{0.1818}}
  >{\raggedright\arraybackslash}p{(\linewidth - 10\tabcolsep) * \real{0.0909}}@{}}
\toprule\noalign{}
\begin{minipage}[b]{\linewidth}\raggedright
Id
\end{minipage} & \begin{minipage}[b]{\linewidth}\raggedright
Claim
\end{minipage} & \begin{minipage}[b]{\linewidth}\raggedright
Sections
\end{minipage} & \begin{minipage}[b]{\linewidth}\raggedright
Status
\end{minipage} & \begin{minipage}[b]{\linewidth}\raggedright
Evidence
\end{minipage} & \begin{minipage}[b]{\linewidth}\raggedright
Open
\end{minipage} \\
\midrule\noalign{}
EVA-1 & Functional pass 34--76\% of checkable pipeline runs & Abstract,
6.3, Table 5, 6.10 & {[}E{]} & empirical & -- \\
EVA-2 & Structural pass is not behaviour (TEST-8: 33/35 structural, 2
functional) & 6.3, 6.2.6, 7.1 & {[}E{]} & empirical & -- \\
EVA-3 & Pipeline detects up to about half of functional defects; none in
the two Claude freeze-4 series & 6.5, Table 8, 6.10, 7.4.1 & {[}E{]} &
empirical & -- \\
EVA-4 & Baseline: functional 75--95\% at a fifth to a seventh of the
cost (ratio 5.3--6.9) & Abstract, 1.3, 6.7, Table 9, 8 & {[}E{]} &
empirical & -- \\
EVA-5 & Bounds for not\_drivable runs: baseline advantage holds for GPT
and Sonnet; Haiku f4 overlaps & 6.7, Table 10, 7.4.2 & {[}E{]} &
empirical & -- \\
STA-1 & Holm over 18 tests: four significant differences;
non-significance is not equivalence & 6.7, 7.4.2, 6.10 & {[}E{]} &
empirical & -- \\
\bottomrule\noalign{}
\end{tabular}
\par\smallskip
\noindent \emph{Table C.2. Evaluation results and statistics.}
\end{table}

\begin{table}[H]\label{flt:27}
\indent Table C.3 lists the claims about the critic, the Work Items that arose
from the evaluation and the bootstrap re-validation; the critic
evaluation, the adversarial probes and the bootstrap executions are not
among the 660 runs.
\par\medskip
\small
\begin{tabular}{@{}
  >{\raggedright\arraybackslash}p{(\linewidth - 10\tabcolsep) * \real{0.1039}}
  >{\raggedright\arraybackslash}p{(\linewidth - 10\tabcolsep) * \real{0.3636}}
  >{\raggedright\arraybackslash}p{(\linewidth - 10\tabcolsep) * \real{0.1558}}
  >{\raggedright\arraybackslash}p{(\linewidth - 10\tabcolsep) * \real{0.1039}}
  >{\raggedright\arraybackslash}p{(\linewidth - 10\tabcolsep) * \real{0.1818}}
  >{\raggedright\arraybackslash}p{(\linewidth - 10\tabcolsep) * \real{0.0909}}@{}}
\toprule\noalign{}
\begin{minipage}[b]{\linewidth}\raggedright
Id
\end{minipage} & \begin{minipage}[b]{\linewidth}\raggedright
Claim
\end{minipage} & \begin{minipage}[b]{\linewidth}\raggedright
Sections
\end{minipage} & \begin{minipage}[b]{\linewidth}\raggedright
Status
\end{minipage} & \begin{minipage}[b]{\linewidth}\raggedright
Evidence
\end{minipage} & \begin{minipage}[b]{\linewidth}\raggedright
Open
\end{minipage} \\
\midrule\noalign{}
CRI-1 & Seeded defects: no false alarm, every missing dependency
flagged, omissions missed & 6.9, Table 12 & {[}E{]} & empirical & -- \\
CRI-2 & Critic over 465 runs: ok 460, warn 4, fail 0, none 1 & 7.3 &
{[}E{]} & empirical & -- \\
ADV-1 & Adversarial builder: critic warns, structural criteria still
pass & 7.3, Listing 8 & {[}E{]} & empirical & -- \\
WIE-1 & WI-METHOD-0097: silent GPT-4.1-mini programs from 45\% to 18\%
and 15\% & 6.6, 6.10, Figure 11 & {[}I{]} {[}E{]} & implementation,
empirical & -- \\
WIE-2 & WI-METHOD-0099: deferred proofs; exit 0 from 69\% to 85\% for
Claude Haiku 4.5 (not significant) & 6.5, 6.6 & {[}I{]} {[}E{]} &
implementation, empirical & -- \\
WIE-3 & Thirteen Work Items from the evaluation; five corrected the
measurement or governance & Abstract, 1.1, 6.6, 6.10, Figure 11 &
{[}I{]} & implementation & -- \\
BS-1 & BS-4: raw 5/27, corrected 27/27 (29/29 with the live checks on
F); 79\% of F unchanged from G & 1.1, 5.6.2, Tables 2, 3 & {[}I{]}
{[}R{]} & verification, empirical, open & OB-07 \\
BS-2 & BS-4 exposed two pipeline defects (WI-METHOD-0093, 0094) & 5.6.2
& {[}I{]} {[}R{]} & implementation, verification & -- \\
\bottomrule\noalign{}
\end{tabular}
\par\smallskip
\noindent \emph{Table C.3. Critic, Work Items and bootstrap re-validation.}
\end{table}

\begin{table}[H]\label{flt:28}
\indent Table C.4 lists the claims about the logical layer that Table 1 does not
state, and the interpretation that joins the results.
\par\medskip
\small
\begin{tabular}{@{}
  >{\raggedright\arraybackslash}p{(\linewidth - 10\tabcolsep) * \real{0.1039}}
  >{\raggedright\arraybackslash}p{(\linewidth - 10\tabcolsep) * \real{0.3636}}
  >{\raggedright\arraybackslash}p{(\linewidth - 10\tabcolsep) * \real{0.1558}}
  >{\raggedright\arraybackslash}p{(\linewidth - 10\tabcolsep) * \real{0.1039}}
  >{\raggedright\arraybackslash}p{(\linewidth - 10\tabcolsep) * \real{0.1818}}
  >{\raggedright\arraybackslash}p{(\linewidth - 10\tabcolsep) * \real{0.0909}}@{}}
\toprule\noalign{}
\begin{minipage}[b]{\linewidth}\raggedright
Id
\end{minipage} & \begin{minipage}[b]{\linewidth}\raggedright
Claim
\end{minipage} & \begin{minipage}[b]{\linewidth}\raggedright
Sections
\end{minipage} & \begin{minipage}[b]{\linewidth}\raggedright
Status
\end{minipage} & \begin{minipage}[b]{\linewidth}\raggedright
Evidence
\end{minipage} & \begin{minipage}[b]{\linewidth}\raggedright
Open
\end{minipage} \\
\midrule\noalign{}
LOG-1 & Methodological knowledge as an object of representation, with
one definition of completeness & Abstract, 1, 1.1, 4.1, 8 & {[}I{]} &
implementation & -- \\
LOG-2 & Formalization exposed seven defects of the corpus and its rules
& 1.1, 4.6, 8 & {[}I{]} {[}R{]} & implementation, verification & -- \\
LOG-3 & Logs do not distinguish undefined from true; count counts
undefined members & 4.2 & {[}R{]} & verification, documentation & -- \\
LOG-4 & Undecided run: gap in precedence, not WFS undefined & Abstract,
4.5, 6.4, 8 & {[}R{]} & verification, argument & -- \\
LOG-5 & Novelty = function and integration of established formalisms &
Abstract, 1, 2.6, 8 & -- & argument, literature & -- \\
CON-1 & Structural determinism, integrity, execution proof, functional
correctness and logical grounding are distinct & Abstract, 7.1, 8 & -- &
argument, empirical & -- \\
\bottomrule\noalign{}
\end{tabular}
\par\smallskip
\noindent \emph{Table C.4. Logical layer beyond Table 1, and synthesis.}
\end{table}

\begin{table}[H]\label{flt:29}
\indent Table C.5 lists the claims about the corpus, reproducibility and the
threats to validity.
\par\medskip
\small
\begin{tabular}{@{}
  >{\raggedright\arraybackslash}p{(\linewidth - 10\tabcolsep) * \real{0.1039}}
  >{\raggedright\arraybackslash}p{(\linewidth - 10\tabcolsep) * \real{0.3636}}
  >{\raggedright\arraybackslash}p{(\linewidth - 10\tabcolsep) * \real{0.1558}}
  >{\raggedright\arraybackslash}p{(\linewidth - 10\tabcolsep) * \real{0.1039}}
  >{\raggedright\arraybackslash}p{(\linewidth - 10\tabcolsep) * \real{0.1818}}
  >{\raggedright\arraybackslash}p{(\linewidth - 10\tabcolsep) * \real{0.0909}}@{}}
\toprule\noalign{}
\begin{minipage}[b]{\linewidth}\raggedright
Id
\end{minipage} & \begin{minipage}[b]{\linewidth}\raggedright
Claim
\end{minipage} & \begin{minipage}[b]{\linewidth}\raggedright
Sections
\end{minipage} & \begin{minipage}[b]{\linewidth}\raggedright
Status
\end{minipage} & \begin{minipage}[b]{\linewidth}\raggedright
Evidence
\end{minipage} & \begin{minipage}[b]{\linewidth}\raggedright
Open
\end{minipage} \\
\midrule\noalign{}
REP-1 & Three levels: verifiability, repeatability, reproduction (not
claimed) & 1.3, 7.4.2, Data and Code Availability, A.10 & {[}D{]}
{[}I{]} & implementation, open & -- \\
REP-2 & Corpus = 660 runs; registry = 767 entities & 1.3, 6.1, Data and
Code Availability, Appendix D & {[}I{]} {[}R{]} & implementation,
verification & -- \\
REP-3 & Requested model ids only; Claude Sonnet 4.5 retired from the
Claude API & Abstract, 7.4.2, Data and Code Availability & {[}I{]} &
implementation, documentation & -- \\
THR-1 & Instrument accuracy 34 of 40 (595-run scope; single rater) &
7.4.2, 6.1.1 & {[}E{]} & empirical & -- \\
THR-2 & Limits of external validity; proof not isolated from the home
directory & 7.4.2 & -- & argument & -- \\
\bottomrule\noalign{}
\end{tabular}
\par\smallskip
\noindent \emph{Table C.5. Reproducibility and threats to validity.}
\end{table}

\begin{table}[H]\label{flt:30}
\indent The open obligations are listed in Table C.6. A claim that depends on
one of them is not reported as verified; where an obligation only
qualifies a claim, the claim holds within the scope stated.
\par\medskip
\small
\begin{tabular}{@{}
  >{\raggedright\arraybackslash}p{(\linewidth - 4\tabcolsep) * \real{0.0909}}
  >{\raggedright\arraybackslash}p{(\linewidth - 4\tabcolsep) * \real{0.7273}}
  >{\raggedright\arraybackslash}p{(\linewidth - 4\tabcolsep) * \real{0.1818}}@{}}
\toprule\noalign{}
\begin{minipage}[b]{\linewidth}\raggedright
Id
\end{minipage} & \begin{minipage}[b]{\linewidth}\raggedright
Open obligation
\end{minipage} & \begin{minipage}[b]{\linewidth}\raggedright
Claims
\end{minipage} \\
\midrule\noalign{}
OB-06 & Generation under an active runtime gate & L11, L12, L14 \\
OB-07 & BS-4 timeout criterion (5) & BS-1 \\
OB-08 & Premises of the frame sub-goal argument & L5 \\
OB-09 & Totality of the whole knowledge base & L6 \\
OB-12 & Runtime consultation of the reasoner and priorities from runtime
evidence & L15, L16 \\
\bottomrule\noalign{}
\end{tabular}
\par\smallskip
\noindent \emph{Table C.6. Open obligations.}
\end{table}

\section{Publication Labels and Experimental
Series}\label{publication-labels-and-experimental-series}

The pipelines of the evaluation were frozen at five commits of the
implementation's repository. The paper refers to them by neutral labels.
Table D.1 maps each label to its commit, and Table D.2 lists the series
of the 660 runs.

\begin{table}[htbp]\label{flt:31}
\small
\begin{tabular}{@{}
  >{\raggedright\arraybackslash}p{(\linewidth - 4\tabcolsep) * \real{0.1613}}
  >{\raggedright\arraybackslash}p{(\linewidth - 4\tabcolsep) * \real{0.1613}}
  >{\raggedright\arraybackslash}p{(\linewidth - 4\tabcolsep) * \real{0.6774}}@{}}
\toprule\noalign{}
\begin{minipage}[b]{\linewidth}\raggedright
Label
\end{minipage} & \begin{minipage}[b]{\linewidth}\raggedright
Commit
\end{minipage} & \begin{minipage}[b]{\linewidth}\raggedright
Added to the pipeline
\end{minipage} \\
\midrule\noalign{}
\texttt{freeze-2} & \texttt{4a04857} & pipeline of the first series of
the extended evaluation \\
\texttt{freeze-3} & \texttt{66f83ab} & WI-METHOD-0097, entry-point
invocation check \\
\texttt{freeze-4} & \texttt{bcd54d4} & WI-METHOD-0099, environment-aware
execution proof \\
\texttt{freeze-5} & \texttt{951e5e6} & WI-METHOD-0101 and 0102; no
series \\
\texttt{freeze-6} & \texttt{34effbe} & WI-METHOD-0103 and 0104; no
series \\
\bottomrule\noalign{}
\end{tabular}
\par\smallskip
\noindent \emph{Table D.1. Publication labels of the frozen pipelines (abbreviated
commit identifiers).}
\end{table}

Each series of Table D.2 ran on one frozen pipeline; the commit recorded
with its runs is given beside it.

\begin{table}[htbp]\label{flt:32}
\small
\begin{tabular}{@{}
  >{\raggedright\arraybackslash}p{(\linewidth - 8\tabcolsep) * \real{0.3947}}
  >{\raggedright\arraybackslash}p{(\linewidth - 8\tabcolsep) * \real{0.0658}}
  >{\raggedright\arraybackslash}p{(\linewidth - 8\tabcolsep) * \real{0.1316}}
  >{\raggedright\arraybackslash}p{(\linewidth - 8\tabcolsep) * \real{0.2368}}
  >{\raggedright\arraybackslash}p{(\linewidth - 8\tabcolsep) * \real{0.1711}}@{}}
\toprule\noalign{}
\begin{minipage}[b]{\linewidth}\raggedright
Series
\end{minipage} & \begin{minipage}[b]{\linewidth}\raggedright
Runs
\end{minipage} & \begin{minipage}[b]{\linewidth}\raggedright
Pipeline
\end{minipage} & \begin{minipage}[b]{\linewidth}\raggedright
Recorded commit
\end{minipage} & \begin{minipage}[b]{\linewidth}\raggedright
Date (UTC)
\end{minipage} \\
\midrule\noalign{}
GPT-4.1-mini, freeze-2 & 65 & \texttt{freeze-2} & \texttt{9485b64} & 8
Oct 2026 \\
GPT-4.1-mini, freeze-3 & 65 & \texttt{freeze-3} & \texttt{66f83ab},
\texttt{4e7d124} & 9 Oct 2026 \\
GPT-4.1-mini, freeze-4 & 65 & \texttt{freeze-4} & \texttt{bcd54d4} & 9
Oct 2026 \\
Claude Sonnet 4.5, freeze-2 & 65 & \texttt{freeze-2} & \texttt{687aeb0},
\texttt{d314015} & 8 Oct 2026 \\
Claude Sonnet 4.5, freeze-4 & 65 & \texttt{freeze-4} & \texttt{bcd54d4}
& 30 Oct 2026 \\
Claude Haiku 4.5, freeze-2 & 65 & \texttt{freeze-2} & \texttt{687aeb0} &
8 Oct 2026 \\
Claude Haiku 4.5, freeze-4 & 65 & \texttt{freeze-4} & \texttt{01086ab} &
9 Oct 2026 \\
TEST-4 stdlib, Claude Sonnet 4.5 & 5 & \texttt{freeze-2} &
\texttt{687aeb0} & 8 Oct 2026 \\
TEST-4 stdlib, Claude Haiku 4.5 & 5 & \texttt{freeze-2} &
\texttt{687aeb0} & 8 Oct 2026 \\
Baseline GPT-4.1-mini & 65 & -- & not recorded & 8 Oct 2026 \\
Baseline Claude Sonnet 4.5 & 65 & -- & not recorded & 8 Oct 2026 \\
Baseline Claude Haiku 4.5 & 65 & -- & not recorded & 8 Oct 2026 \\
Total & 660 & & & \\
\bottomrule\noalign{}
\end{tabular}
\par\smallskip
\noindent \emph{Table D.2. The series of the 660 runs.}
\end{table}

Recorded commit: the \texttt{git\_head} stored with the runs of the
series. Where it differs from the freeze commit, it is a descendant of
that commit that changes nothing in the source of the pipeline, its
tooling or the one Work Item document the code reads; the differences
are evaluation tools, documentation, ErgoAI evaluation files and Work
Item documents. The baseline harness records no commit. Models are
identified by the names the requests gave, \texttt{gpt-4.1-mini},
\texttt{claude-sonnet-4-5} and \texttt{claude-haiku-4-5}; the dated
version the provider served was not recorded (Section 6.1.1). The critic
of every pipeline series and of the ablation is \texttt{gpt-4.1-mini}.
Run identifiers (Listing A.9) carry the internal series labels:
\texttt{gpt\_official\_x5}, \texttt{gpt\_official\_x5\_freeze3} (with
\texttt{gpt\_official\_x5\_freeze3\_rep5}),
\texttt{gpt\_official\_x5\_freeze4}, \texttt{sonnet\_official\_x5} (with
\texttt{sonnet\_official\_rep5} and
\texttt{sonnet\_official\_rep4\_TEST13}),
\texttt{sonnet\_official\_x5\_freeze4}, \texttt{haiku\_official\_x5},
\texttt{haiku\_official\_x5\_freeze4},
\texttt{ablation\_T4\_stdlib\_sonnet\_x5},
\texttt{ablation\_T4\_stdlib\_haiku\_x5}, \texttt{baseline\_gpt\_x5},
\texttt{baseline\_sonnet\_x5} and \texttt{baseline\_haiku\_x5}.
Bootstrap executions, critic evaluations, adversarial probes,
development runs and excluded runs are recorded in the run registry and
are not among the 660 runs.

\end{document}